\pdfoutput=1
\documentclass[aps,pra,twocolumn,superscriptaddress,nofootinbib,floatfix]{revtex4-2}
\usepackage{etoolbox}
\makeatletter
\patchcmd{\check@deferlist@stuck}{\ltxgrid@warn{Deferred float stuck during \string\clearpage\space processing}}{}{}{\PackageWarningNoLine{main}{Could not silence the revtex float-stuck warning}}
\makeatother
\usepackage[T1]{fontenc}
\usepackage{lmodern}
\usepackage[english]{babel}
\babelprovide[import=en]{en} %
\usepackage{amsmath,amssymb,amsthm,bm}
\usepackage{graphicx,booktabs,array}
\graphicspath{{./}}   %
\usepackage{xcolor}
\usepackage{xspace}
\usepackage{tikz}
\usetikzlibrary{arrows.meta,positioning,calc,decorations.pathreplacing}
\usepackage[colorlinks=true,linkcolor=blue!60!black,citecolor=green!40!black,urlcolor=blue!60!black]{hyperref}
\usepackage{orcidlink}
\expandafter\def\csname res@appC.inesta.max_det.gain_vs_opt_pct@0\endcsname{5}
\expandafter\def\csname res@appC.inesta.max_det.gain_vs_opt_pct@1\endcsname{5.2}
\expandafter\def\csname res@appC.inesta.max_det.gain_vs_opt_pct@2\endcsname{5.25}
\expandafter\def\csname res@appC.inesta.max_det.gain_vs_opt_pct@3\endcsname{5.248}
\expandafter\def\csname res@appC.inesta.max_det.gain_vs_opt_pct@4\endcsname{5.2477}
\expandafter\def\csname res@appC.inesta.max_det.gain_vs_opt_pct@5\endcsname{5.24773}
\expandafter\def\csname res@appC.inesta.max_det.gain_vs_opt_pct@6\endcsname{5.247730}
\expandafter\def\csname res@appC.inesta.max_det.gain_vs_opt_pct@int\endcsname{5}
\expandafter\def\csname res@appC.inesta.max_det.gain_vs_opt_pct@full\endcsname{5.247729711487614}
\expandafter\def\csname res@appC.inesta.max_det.gain_vs_opt_pct@\endcsname{5.25}
\expandafter\def\csname res@appC.inesta.max_prob.gain_vs_opt_pct@0\endcsname{13}
\expandafter\def\csname res@appC.inesta.max_prob.gain_vs_opt_pct@1\endcsname{13.2}
\expandafter\def\csname res@appC.inesta.max_prob.gain_vs_opt_pct@2\endcsname{13.17}
\expandafter\def\csname res@appC.inesta.max_prob.gain_vs_opt_pct@3\endcsname{13.168}
\expandafter\def\csname res@appC.inesta.max_prob.gain_vs_opt_pct@4\endcsname{13.1685}
\expandafter\def\csname res@appC.inesta.max_prob.gain_vs_opt_pct@5\endcsname{13.16846}
\expandafter\def\csname res@appC.inesta.max_prob.gain_vs_opt_pct@6\endcsname{13.168462}
\expandafter\def\csname res@appC.inesta.max_prob.gain_vs_opt_pct@int\endcsname{13}
\expandafter\def\csname res@appC.inesta.max_prob.gain_vs_opt_pct@full\endcsname{13.168461726980942}
\expandafter\def\csname res@appC.inesta.max_prob.gain_vs_opt_pct@\endcsname{13.17}
\expandafter\def\csname res@appC.inesta.pair.asap@0\endcsname{9}
\expandafter\def\csname res@appC.inesta.pair.asap@1\endcsname{9.3}
\expandafter\def\csname res@appC.inesta.pair.asap@2\endcsname{9.35}
\expandafter\def\csname res@appC.inesta.pair.asap@3\endcsname{9.347}
\expandafter\def\csname res@appC.inesta.pair.asap@4\endcsname{9.3469}
\expandafter\def\csname res@appC.inesta.pair.asap@5\endcsname{9.34690}
\expandafter\def\csname res@appC.inesta.pair.asap@6\endcsname{9.346905}
\expandafter\def\csname res@appC.inesta.pair.asap@int\endcsname{9}
\expandafter\def\csname res@appC.inesta.pair.asap@full\endcsname{9.346904637593878}
\expandafter\def\csname res@appC.inesta.pair.asap@\endcsname{9.346905}
\expandafter\def\csname res@appC.inesta.pair.nested@0\endcsname{8}
\expandafter\def\csname res@appC.inesta.pair.nested@1\endcsname{8.3}
\expandafter\def\csname res@appC.inesta.pair.nested@2\endcsname{8.34}
\expandafter\def\csname res@appC.inesta.pair.nested@3\endcsname{8.344}
\expandafter\def\csname res@appC.inesta.pair.nested@4\endcsname{8.3438}
\expandafter\def\csname res@appC.inesta.pair.nested@5\endcsname{8.34378}
\expandafter\def\csname res@appC.inesta.pair.nested@6\endcsname{8.343781}
\expandafter\def\csname res@appC.inesta.pair.nested@int\endcsname{8}
\expandafter\def\csname res@appC.inesta.pair.nested@full\endcsname{8.343781179136585}
\expandafter\def\csname res@appC.inesta.pair.nested@\endcsname{8.343781}
\expandafter\def\csname res@certificates.5.width@0\endcsname{0}
\expandafter\def\csname res@certificates.5.width@1\endcsname{0.0}
\expandafter\def\csname res@certificates.5.width@2\endcsname{0.00}
\expandafter\def\csname res@certificates.5.width@3\endcsname{0.000}
\expandafter\def\csname res@certificates.5.width@4\endcsname{0.0000}
\expandafter\def\csname res@certificates.5.width@5\endcsname{0.00000}
\expandafter\def\csname res@certificates.5.width@6\endcsname{0.000000}
\expandafter\def\csname res@certificates.5.width@int\endcsname{0}
\expandafter\def\csname res@certificates.5.width@full\endcsname{2.571279720764809e-14}
\expandafter\def\csname res@certificates.5.width@\endcsname{2.57\times10^{-14}}
\expandafter\def\csname res@certificates.7.width@0\endcsname{0}
\expandafter\def\csname res@certificates.7.width@1\endcsname{0.0}
\expandafter\def\csname res@certificates.7.width@2\endcsname{0.00}
\expandafter\def\csname res@certificates.7.width@3\endcsname{0.000}
\expandafter\def\csname res@certificates.7.width@4\endcsname{0.0000}
\expandafter\def\csname res@certificates.7.width@5\endcsname{0.00000}
\expandafter\def\csname res@certificates.7.width@6\endcsname{0.000000}
\expandafter\def\csname res@certificates.7.width@int\endcsname{0}
\expandafter\def\csname res@certificates.7.width@full\endcsname{1.608458554732402e-13}
\expandafter\def\csname res@certificates.7.width@\endcsname{1.61\times10^{-13}}
\expandafter\def\csname res@ch05.closure.4.P@\endcsname{165}
\expandafter\def\csname res@ch05.closure.4.P@plain\endcsname{165}
\expandafter\def\csname res@ch05.closure.4.X@\endcsname{264}
\expandafter\def\csname res@ch05.closure.4.X@plain\endcsname{264}
\expandafter\def\csname res@ch05.closure.4.Y@\endcsname{276}
\expandafter\def\csname res@ch05.closure.4.Y@plain\endcsname{276}
\expandafter\def\csname res@ch05.closure.5.P@\endcsname{1{,}041}
\expandafter\def\csname res@ch05.closure.5.P@plain\endcsname{1041}
\expandafter\def\csname res@ch05.closure.5.X@\endcsname{1{,}912}
\expandafter\def\csname res@ch05.closure.5.X@plain\endcsname{1912}
\expandafter\def\csname res@ch05.closure.5.Y@\endcsname{2{,}041}
\expandafter\def\csname res@ch05.closure.5.Y@plain\endcsname{2041}
\expandafter\def\csname res@ch05.closure.6.P@\endcsname{6{,}575}
\expandafter\def\csname res@ch05.closure.6.P@plain\endcsname{6575}
\expandafter\def\csname res@ch05.closure.6.X@\endcsname{13{,}888}
\expandafter\def\csname res@ch05.closure.6.X@plain\endcsname{13888}
\expandafter\def\csname res@ch05.closure.6.Y@\endcsname{15{,}144}
\expandafter\def\csname res@ch05.closure.6.Y@plain\endcsname{15144}
\expandafter\def\csname res@ch08.param_map.dbl.ps02.end_pct.0@0\endcsname{73}
\expandafter\def\csname res@ch08.param_map.dbl.ps02.end_pct.0@1\endcsname{72.8}
\expandafter\def\csname res@ch08.param_map.dbl.ps02.end_pct.0@2\endcsname{72.76}
\expandafter\def\csname res@ch08.param_map.dbl.ps02.end_pct.0@3\endcsname{72.756}
\expandafter\def\csname res@ch08.param_map.dbl.ps02.end_pct.0@4\endcsname{72.7564}
\expandafter\def\csname res@ch08.param_map.dbl.ps02.end_pct.0@5\endcsname{72.75641}
\expandafter\def\csname res@ch08.param_map.dbl.ps02.end_pct.0@6\endcsname{72.756410}
\expandafter\def\csname res@ch08.param_map.dbl.ps02.end_pct.0@int\endcsname{73}
\expandafter\def\csname res@ch08.param_map.dbl.ps02.end_pct.0@full\endcsname{72.75641025641093}
\expandafter\def\csname res@ch08.param_map.dbl.ps02.end_pct.0@\endcsname{72.756410}
\expandafter\def\csname res@ch08.param_map.det.max_cost_pct@0\endcsname{1}
\expandafter\def\csname res@ch08.param_map.det.max_cost_pct@1\endcsname{1.3}
\expandafter\def\csname res@ch08.param_map.det.max_cost_pct@2\endcsname{1.27}
\expandafter\def\csname res@ch08.param_map.det.max_cost_pct@3\endcsname{1.265}
\expandafter\def\csname res@ch08.param_map.det.max_cost_pct@4\endcsname{1.2652}
\expandafter\def\csname res@ch08.param_map.det.max_cost_pct@5\endcsname{1.26524}
\expandafter\def\csname res@ch08.param_map.det.max_cost_pct@6\endcsname{1.265241}
\expandafter\def\csname res@ch08.param_map.det.max_cost_pct@int\endcsname{1}
\expandafter\def\csname res@ch08.param_map.det.max_cost_pct@full\endcsname{1.2652410682487742}
\expandafter\def\csname res@ch08.param_map.det.max_cost_pct@\endcsname{1.27}
\expandafter\def\csname res@ch08.param_map.det.max_nd_cost_pct@0\endcsname{18}
\expandafter\def\csname res@ch08.param_map.det.max_nd_cost_pct@1\endcsname{17.9}
\expandafter\def\csname res@ch08.param_map.det.max_nd_cost_pct@2\endcsname{17.91}
\expandafter\def\csname res@ch08.param_map.det.max_nd_cost_pct@3\endcsname{17.907}
\expandafter\def\csname res@ch08.param_map.det.max_nd_cost_pct@4\endcsname{17.9066}
\expandafter\def\csname res@ch08.param_map.det.max_nd_cost_pct@5\endcsname{17.90661}
\expandafter\def\csname res@ch08.param_map.det.max_nd_cost_pct@6\endcsname{17.906615}
\expandafter\def\csname res@ch08.param_map.det.max_nd_cost_pct@int\endcsname{18}
\expandafter\def\csname res@ch08.param_map.det.max_nd_cost_pct@full\endcsname{17.90661496726127}
\expandafter\def\csname res@ch08.param_map.det.max_nd_cost_pct@\endcsname{17.91}
\expandafter\def\csname res@ch08.param_map.gain_peak_x_max@0\endcsname{1}
\expandafter\def\csname res@ch08.param_map.gain_peak_x_max@1\endcsname{1.4}
\expandafter\def\csname res@ch08.param_map.gain_peak_x_max@2\endcsname{1.40}
\expandafter\def\csname res@ch08.param_map.gain_peak_x_max@3\endcsname{1.400}
\expandafter\def\csname res@ch08.param_map.gain_peak_x_max@4\endcsname{1.4000}
\expandafter\def\csname res@ch08.param_map.gain_peak_x_max@5\endcsname{1.40000}
\expandafter\def\csname res@ch08.param_map.gain_peak_x_max@6\endcsname{1.400000}
\expandafter\def\csname res@ch08.param_map.gain_peak_x_max@int\endcsname{1}
\expandafter\def\csname res@ch08.param_map.gain_peak_x_max@full\endcsname{1.4000000000000001}
\expandafter\def\csname res@ch08.param_map.gain_peak_x_max@\endcsname{1.400000}
\expandafter\def\csname res@ch08.param_map.gain_peak_x_min@0\endcsname{1}
\expandafter\def\csname res@ch08.param_map.gain_peak_x_min@1\endcsname{0.7}
\expandafter\def\csname res@ch08.param_map.gain_peak_x_min@2\endcsname{0.70}
\expandafter\def\csname res@ch08.param_map.gain_peak_x_min@3\endcsname{0.700}
\expandafter\def\csname res@ch08.param_map.gain_peak_x_min@4\endcsname{0.7000}
\expandafter\def\csname res@ch08.param_map.gain_peak_x_min@5\endcsname{0.70000}
\expandafter\def\csname res@ch08.param_map.gain_peak_x_min@6\endcsname{0.700000}
\expandafter\def\csname res@ch08.param_map.gain_peak_x_min@int\endcsname{1}
\expandafter\def\csname res@ch08.param_map.gain_peak_x_min@full\endcsname{0.7}
\expandafter\def\csname res@ch08.param_map.gain_peak_x_min@\endcsname{0.700000}
\expandafter\def\csname res@ch08.param_map.low_ps.max_cost_pct@0\endcsname{275}
\expandafter\def\csname res@ch08.param_map.low_ps.max_cost_pct@1\endcsname{274.7}
\expandafter\def\csname res@ch08.param_map.low_ps.max_cost_pct@2\endcsname{274.67}
\expandafter\def\csname res@ch08.param_map.low_ps.max_cost_pct@3\endcsname{274.672}
\expandafter\def\csname res@ch08.param_map.low_ps.max_cost_pct@4\endcsname{274.6723}
\expandafter\def\csname res@ch08.param_map.low_ps.max_cost_pct@5\endcsname{274.67228}
\expandafter\def\csname res@ch08.param_map.low_ps.max_cost_pct@6\endcsname{274.672285}
\expandafter\def\csname res@ch08.param_map.low_ps.max_cost_pct@int\endcsname{275}
\expandafter\def\csname res@ch08.param_map.low_ps.max_cost_pct@full\endcsname{274.6722848369825}
\expandafter\def\csname res@ch08.param_map.low_ps.max_cost_pct@\endcsname{274.67}
\expandafter\def\csname res@ch08.param_map.low_ps.max_nd_cost_c@\endcsname{3}
\expandafter\def\csname res@ch08.param_map.low_ps.max_nd_cost_c@plain\endcsname{3}
\expandafter\def\csname res@ch08.param_map.low_ps.max_nd_cost_pct@0\endcsname{29}
\expandafter\def\csname res@ch08.param_map.low_ps.max_nd_cost_pct@1\endcsname{28.5}
\expandafter\def\csname res@ch08.param_map.low_ps.max_nd_cost_pct@2\endcsname{28.53}
\expandafter\def\csname res@ch08.param_map.low_ps.max_nd_cost_pct@3\endcsname{28.531}
\expandafter\def\csname res@ch08.param_map.low_ps.max_nd_cost_pct@4\endcsname{28.5310}
\expandafter\def\csname res@ch08.param_map.low_ps.max_nd_cost_pct@5\endcsname{28.53104}
\expandafter\def\csname res@ch08.param_map.low_ps.max_nd_cost_pct@6\endcsname{28.531044}
\expandafter\def\csname res@ch08.param_map.low_ps.max_nd_cost_pct@int\endcsname{29}
\expandafter\def\csname res@ch08.param_map.low_ps.max_nd_cost_pct@full\endcsname{28.531044261268285}
\expandafter\def\csname res@ch08.param_map.low_ps.max_nd_cost_pct@\endcsname{28.53}
\expandafter\def\csname res@ch08.param_map.low_ps.max_nd_cost_pe@0\endcsname{1}
\expandafter\def\csname res@ch08.param_map.low_ps.max_nd_cost_pe@1\endcsname{0.6}
\expandafter\def\csname res@ch08.param_map.low_ps.max_nd_cost_pe@2\endcsname{0.60}
\expandafter\def\csname res@ch08.param_map.low_ps.max_nd_cost_pe@3\endcsname{0.600}
\expandafter\def\csname res@ch08.param_map.low_ps.max_nd_cost_pe@4\endcsname{0.6000}
\expandafter\def\csname res@ch08.param_map.low_ps.max_nd_cost_pe@5\endcsname{0.60000}
\expandafter\def\csname res@ch08.param_map.low_ps.max_nd_cost_pe@6\endcsname{0.600000}
\expandafter\def\csname res@ch08.param_map.low_ps.max_nd_cost_pe@int\endcsname{1}
\expandafter\def\csname res@ch08.param_map.low_ps.max_nd_cost_pe@full\endcsname{0.6}
\expandafter\def\csname res@ch08.param_map.low_ps.max_nd_cost_pe@\endcsname{0.600000}
\expandafter\def\csname res@ch08.param_map.low_ps.min_cost_pct@0\endcsname{4}
\expandafter\def\csname res@ch08.param_map.low_ps.min_cost_pct@1\endcsname{4.0}
\expandafter\def\csname res@ch08.param_map.low_ps.min_cost_pct@2\endcsname{3.99}
\expandafter\def\csname res@ch08.param_map.low_ps.min_cost_pct@3\endcsname{3.991}
\expandafter\def\csname res@ch08.param_map.low_ps.min_cost_pct@4\endcsname{3.9912}
\expandafter\def\csname res@ch08.param_map.low_ps.min_cost_pct@5\endcsname{3.99120}
\expandafter\def\csname res@ch08.param_map.low_ps.min_cost_pct@6\endcsname{3.991195}
\expandafter\def\csname res@ch08.param_map.low_ps.min_cost_pct@int\endcsname{4}
\expandafter\def\csname res@ch08.param_map.low_ps.min_cost_pct@full\endcsname{3.991195037214373}
\expandafter\def\csname res@ch08.param_map.low_ps.min_cost_pct@\endcsname{3.99}
\expandafter\def\csname res@ch08.param_map.low_ps.min_nd_cost_pct@0\endcsname{2}
\expandafter\def\csname res@ch08.param_map.low_ps.min_nd_cost_pct@1\endcsname{2.3}
\expandafter\def\csname res@ch08.param_map.low_ps.min_nd_cost_pct@2\endcsname{2.33}
\expandafter\def\csname res@ch08.param_map.low_ps.min_nd_cost_pct@3\endcsname{2.327}
\expandafter\def\csname res@ch08.param_map.low_ps.min_nd_cost_pct@4\endcsname{2.3265}
\expandafter\def\csname res@ch08.param_map.low_ps.min_nd_cost_pct@5\endcsname{2.32650}
\expandafter\def\csname res@ch08.param_map.low_ps.min_nd_cost_pct@6\endcsname{2.326501}
\expandafter\def\csname res@ch08.param_map.low_ps.min_nd_cost_pct@int\endcsname{2}
\expandafter\def\csname res@ch08.param_map.low_ps.min_nd_cost_pct@full\endcsname{2.326500828626127}
\expandafter\def\csname res@ch08.param_map.low_ps.min_nd_cost_pct@\endcsname{2.33}
\expandafter\def\csname res@ch08.param_map.prob.max_cost_pct@0\endcsname{13}
\expandafter\def\csname res@ch08.param_map.prob.max_cost_pct@1\endcsname{13.2}
\expandafter\def\csname res@ch08.param_map.prob.max_cost_pct@2\endcsname{13.17}
\expandafter\def\csname res@ch08.param_map.prob.max_cost_pct@3\endcsname{13.168}
\expandafter\def\csname res@ch08.param_map.prob.max_cost_pct@4\endcsname{13.1675}
\expandafter\def\csname res@ch08.param_map.prob.max_cost_pct@5\endcsname{13.16752}
\expandafter\def\csname res@ch08.param_map.prob.max_cost_pct@6\endcsname{13.167525}
\expandafter\def\csname res@ch08.param_map.prob.max_cost_pct@int\endcsname{13}
\expandafter\def\csname res@ch08.param_map.prob.max_cost_pct@full\endcsname{13.167524569779076}
\expandafter\def\csname res@ch08.param_map.prob.max_cost_pct@\endcsname{13.17}
\expandafter\def\csname res@ch08.param_map.prob.max_nd_cost_pct@0\endcsname{22}
\expandafter\def\csname res@ch08.param_map.prob.max_nd_cost_pct@1\endcsname{21.7}
\expandafter\def\csname res@ch08.param_map.prob.max_nd_cost_pct@2\endcsname{21.69}
\expandafter\def\csname res@ch08.param_map.prob.max_nd_cost_pct@3\endcsname{21.691}
\expandafter\def\csname res@ch08.param_map.prob.max_nd_cost_pct@4\endcsname{21.6912}
\expandafter\def\csname res@ch08.param_map.prob.max_nd_cost_pct@5\endcsname{21.69116}
\expandafter\def\csname res@ch08.param_map.prob.max_nd_cost_pct@6\endcsname{21.691163}
\expandafter\def\csname res@ch08.param_map.prob.max_nd_cost_pct@int\endcsname{22}
\expandafter\def\csname res@ch08.param_map.prob.max_nd_cost_pct@full\endcsname{21.691162849075912}
\expandafter\def\csname res@ch08.param_map.prob.max_nd_cost_pct@\endcsname{21.69}
\expandafter\def\csname res@ch08.param_map.ps07.max_cost_pct@0\endcsname{1}
\expandafter\def\csname res@ch08.param_map.ps07.max_cost_pct@1\endcsname{1.4}
\expandafter\def\csname res@ch08.param_map.ps07.max_cost_pct@2\endcsname{1.45}
\expandafter\def\csname res@ch08.param_map.ps07.max_cost_pct@3\endcsname{1.449}
\expandafter\def\csname res@ch08.param_map.ps07.max_cost_pct@4\endcsname{1.4493}
\expandafter\def\csname res@ch08.param_map.ps07.max_cost_pct@5\endcsname{1.44929}
\expandafter\def\csname res@ch08.param_map.ps07.max_cost_pct@6\endcsname{1.449293}
\expandafter\def\csname res@ch08.param_map.ps07.max_cost_pct@int\endcsname{1}
\expandafter\def\csname res@ch08.param_map.ps07.max_cost_pct@full\endcsname{1.4492928097808102}
\expandafter\def\csname res@ch08.param_map.ps07.max_cost_pct@\endcsname{1.45}
\expandafter\def\csname res@ch08.pi.lookaheads.2.options.0.V@\endcsname{519425721/96937172}
\expandafter\def\csname res@ch08.pi.lookaheads.2.options.0.V@frac\endcsname{\frac{519425721}{96937172}}
\expandafter\def\csname res@ch08.pi.lookaheads.2.options.0.V_float@0\endcsname{5}
\expandafter\def\csname res@ch08.pi.lookaheads.2.options.0.V_float@1\endcsname{5.4}
\expandafter\def\csname res@ch08.pi.lookaheads.2.options.0.V_float@2\endcsname{5.36}
\expandafter\def\csname res@ch08.pi.lookaheads.2.options.0.V_float@3\endcsname{5.358}
\expandafter\def\csname res@ch08.pi.lookaheads.2.options.0.V_float@4\endcsname{5.3584}
\expandafter\def\csname res@ch08.pi.lookaheads.2.options.0.V_float@5\endcsname{5.35838}
\expandafter\def\csname res@ch08.pi.lookaheads.2.options.0.V_float@6\endcsname{5.358375}
\expandafter\def\csname res@ch08.pi.lookaheads.2.options.0.V_float@int\endcsname{5}
\expandafter\def\csname res@ch08.pi.lookaheads.2.options.0.V_float@full\endcsname{5.358375020472023}
\expandafter\def\csname res@ch08.pi.lookaheads.2.options.0.V_float@\endcsname{5.358375}
\expandafter\def\csname res@ch08.pi.lookaheads.2.options.1.V@\endcsname{495474465/96937172}
\expandafter\def\csname res@ch08.pi.lookaheads.2.options.1.V@frac\endcsname{\frac{495474465}{96937172}}
\expandafter\def\csname res@ch08.pi.lookaheads.2.options.1.V_float@0\endcsname{5}
\expandafter\def\csname res@ch08.pi.lookaheads.2.options.1.V_float@1\endcsname{5.1}
\expandafter\def\csname res@ch08.pi.lookaheads.2.options.1.V_float@2\endcsname{5.11}
\expandafter\def\csname res@ch08.pi.lookaheads.2.options.1.V_float@3\endcsname{5.111}
\expandafter\def\csname res@ch08.pi.lookaheads.2.options.1.V_float@4\endcsname{5.1113}
\expandafter\def\csname res@ch08.pi.lookaheads.2.options.1.V_float@5\endcsname{5.11129}
\expandafter\def\csname res@ch08.pi.lookaheads.2.options.1.V_float@6\endcsname{5.111295}
\expandafter\def\csname res@ch08.pi.lookaheads.2.options.1.V_float@int\endcsname{5}
\expandafter\def\csname res@ch08.pi.lookaheads.2.options.1.V_float@full\endcsname{5.111294818875055}
\expandafter\def\csname res@ch08.pi.lookaheads.2.options.1.V_float@\endcsname{5.111295}
\expandafter\def\csname res@ch08.scaling.7.P@\endcsname{41{,}723}
\expandafter\def\csname res@ch08.scaling.7.P@plain\endcsname{41723}
\expandafter\def\csname res@ch08.scaling.7.X@\endcsname{101{,}400}
\expandafter\def\csname res@ch08.scaling.7.X@plain\endcsname{101400}
\expandafter\def\csname res@ch08.scaling.7.Y@\endcsname{113{,}000}
\expandafter\def\csname res@ch08.scaling.7.Y@plain\endcsname{113000}
\expandafter\def\csname res@derived.cross41_n6_ps02_lo@0\endcsname{2}
\expandafter\def\csname res@derived.cross41_n6_ps02_lo@1\endcsname{2.2}
\expandafter\def\csname res@derived.cross41_n6_ps02_lo@2\endcsname{2.25}
\expandafter\def\csname res@derived.cross41_n6_ps02_lo@3\endcsname{2.250}
\expandafter\def\csname res@derived.cross41_n6_ps02_lo@4\endcsname{2.2500}
\expandafter\def\csname res@derived.cross41_n6_ps02_lo@5\endcsname{2.25000}
\expandafter\def\csname res@derived.cross41_n6_ps02_lo@6\endcsname{2.250000}
\expandafter\def\csname res@derived.cross41_n6_ps02_lo@int\endcsname{2}
\expandafter\def\csname res@derived.cross41_n6_ps02_lo@full\endcsname{2.25}
\expandafter\def\csname res@derived.cross41_n6_ps02_lo@\endcsname{2.250000}
\expandafter\def\csname res@derived.cross41_n6_ps05_lo@0\endcsname{3}
\expandafter\def\csname res@derived.cross41_n6_ps05_lo@1\endcsname{3.0}
\expandafter\def\csname res@derived.cross41_n6_ps05_lo@2\endcsname{3.00}
\expandafter\def\csname res@derived.cross41_n6_ps05_lo@3\endcsname{3.000}
\expandafter\def\csname res@derived.cross41_n6_ps05_lo@4\endcsname{3.0000}
\expandafter\def\csname res@derived.cross41_n6_ps05_lo@5\endcsname{3.00000}
\expandafter\def\csname res@derived.cross41_n6_ps05_lo@6\endcsname{3.000000}
\expandafter\def\csname res@derived.cross41_n6_ps05_lo@int\endcsname{3}
\expandafter\def\csname res@derived.cross41_n6_ps05_lo@full\endcsname{3.0}
\expandafter\def\csname res@derived.cross41_n6_ps05_lo@\endcsname{3.000000}
\expandafter\def\csname res@derived.cross41_n8_ps02_hi@0\endcsname{3}
\expandafter\def\csname res@derived.cross41_n8_ps02_hi@1\endcsname{3.0}
\expandafter\def\csname res@derived.cross41_n8_ps02_hi@2\endcsname{3.00}
\expandafter\def\csname res@derived.cross41_n8_ps02_hi@3\endcsname{3.000}
\expandafter\def\csname res@derived.cross41_n8_ps02_hi@4\endcsname{3.0000}
\expandafter\def\csname res@derived.cross41_n8_ps02_hi@5\endcsname{3.00000}
\expandafter\def\csname res@derived.cross41_n8_ps02_hi@6\endcsname{3.000000}
\expandafter\def\csname res@derived.cross41_n8_ps02_hi@int\endcsname{3}
\expandafter\def\csname res@derived.cross41_n8_ps02_hi@full\endcsname{3.0}
\expandafter\def\csname res@derived.cross41_n8_ps02_hi@\endcsname{3.000000}
\expandafter\def\csname res@derived.cross41_n8_ps05_hi@0\endcsname{4}
\expandafter\def\csname res@derived.cross41_n8_ps05_hi@1\endcsname{3.5}
\expandafter\def\csname res@derived.cross41_n8_ps05_hi@2\endcsname{3.50}
\expandafter\def\csname res@derived.cross41_n8_ps05_hi@3\endcsname{3.500}
\expandafter\def\csname res@derived.cross41_n8_ps05_hi@4\endcsname{3.5000}
\expandafter\def\csname res@derived.cross41_n8_ps05_hi@5\endcsname{3.50000}
\expandafter\def\csname res@derived.cross41_n8_ps05_hi@6\endcsname{3.500000}
\expandafter\def\csname res@derived.cross41_n8_ps05_hi@int\endcsname{4}
\expandafter\def\csname res@derived.cross41_n8_ps05_hi@full\endcsname{3.5}
\expandafter\def\csname res@derived.cross41_n8_ps05_hi@\endcsname{3.500000}
\expandafter\def\csname res@derived.fig8_prob_max_gain_c@\endcsname{4}
\expandafter\def\csname res@derived.fig8_prob_max_gain_c@plain\endcsname{4}
\expandafter\def\csname res@derived.fig8_prob_max_gain_pct@0\endcsname{8}
\expandafter\def\csname res@derived.fig8_prob_max_gain_pct@1\endcsname{8.4}
\expandafter\def\csname res@derived.fig8_prob_max_gain_pct@2\endcsname{8.35}
\expandafter\def\csname res@derived.fig8_prob_max_gain_pct@3\endcsname{8.351}
\expandafter\def\csname res@derived.fig8_prob_max_gain_pct@4\endcsname{8.3511}
\expandafter\def\csname res@derived.fig8_prob_max_gain_pct@5\endcsname{8.35111}
\expandafter\def\csname res@derived.fig8_prob_max_gain_pct@6\endcsname{8.351113}
\expandafter\def\csname res@derived.fig8_prob_max_gain_pct@int\endcsname{8}
\expandafter\def\csname res@derived.fig8_prob_max_gain_pct@full\endcsname{8.3511130001979}
\expandafter\def\csname res@derived.fig8_prob_max_gain_pct@\endcsname{8.35}
\expandafter\def\csname res@derived.fig8_prob_max_gain_pe@0\endcsname{1}
\expandafter\def\csname res@derived.fig8_prob_max_gain_pe@1\endcsname{0.7}
\expandafter\def\csname res@derived.fig8_prob_max_gain_pe@2\endcsname{0.70}
\expandafter\def\csname res@derived.fig8_prob_max_gain_pe@3\endcsname{0.700}
\expandafter\def\csname res@derived.fig8_prob_max_gain_pe@4\endcsname{0.7000}
\expandafter\def\csname res@derived.fig8_prob_max_gain_pe@5\endcsname{0.70000}
\expandafter\def\csname res@derived.fig8_prob_max_gain_pe@6\endcsname{0.700000}
\expandafter\def\csname res@derived.fig8_prob_max_gain_pe@int\endcsname{1}
\expandafter\def\csname res@derived.fig8_prob_max_gain_pe@full\endcsname{0.7}
\expandafter\def\csname res@derived.fig8_prob_max_gain_pe@\endcsname{0.700000}
\expandafter\def\csname res@derived.fig8_ps005_max_gain_c@\endcsname{3}
\expandafter\def\csname res@derived.fig8_ps005_max_gain_c@plain\endcsname{3}
\expandafter\def\csname res@derived.fig8_ps005_max_gain_pct@0\endcsname{23}
\expandafter\def\csname res@derived.fig8_ps005_max_gain_pct@1\endcsname{22.5}
\expandafter\def\csname res@derived.fig8_ps005_max_gain_pct@2\endcsname{22.53}
\expandafter\def\csname res@derived.fig8_ps005_max_gain_pct@3\endcsname{22.533}
\expandafter\def\csname res@derived.fig8_ps005_max_gain_pct@4\endcsname{22.5328}
\expandafter\def\csname res@derived.fig8_ps005_max_gain_pct@5\endcsname{22.53284}
\expandafter\def\csname res@derived.fig8_ps005_max_gain_pct@6\endcsname{22.532839}
\expandafter\def\csname res@derived.fig8_ps005_max_gain_pct@int\endcsname{23}
\expandafter\def\csname res@derived.fig8_ps005_max_gain_pct@full\endcsname{22.532839482558074}
\expandafter\def\csname res@derived.fig8_ps005_max_gain_pct@\endcsname{22.53}
\expandafter\def\csname res@derived.fig8_ps005_max_gain_pe@0\endcsname{1}
\expandafter\def\csname res@derived.fig8_ps005_max_gain_pe@1\endcsname{0.7}
\expandafter\def\csname res@derived.fig8_ps005_max_gain_pe@2\endcsname{0.70}
\expandafter\def\csname res@derived.fig8_ps005_max_gain_pe@3\endcsname{0.700}
\expandafter\def\csname res@derived.fig8_ps005_max_gain_pe@4\endcsname{0.7000}
\expandafter\def\csname res@derived.fig8_ps005_max_gain_pe@5\endcsname{0.70000}
\expandafter\def\csname res@derived.fig8_ps005_max_gain_pe@6\endcsname{0.700000}
\expandafter\def\csname res@derived.fig8_ps005_max_gain_pe@int\endcsname{1}
\expandafter\def\csname res@derived.fig8_ps005_max_gain_pe@full\endcsname{0.7}
\expandafter\def\csname res@derived.fig8_ps005_max_gain_pe@\endcsname{0.700000}
\expandafter\def\csname res@derived.fig8_ps02_max_gain_c@\endcsname{3}
\expandafter\def\csname res@derived.fig8_ps02_max_gain_c@plain\endcsname{3}
\expandafter\def\csname res@derived.fig8_ps02_max_gain_pct@0\endcsname{18}
\expandafter\def\csname res@derived.fig8_ps02_max_gain_pct@1\endcsname{18.2}
\expandafter\def\csname res@derived.fig8_ps02_max_gain_pct@2\endcsname{18.24}
\expandafter\def\csname res@derived.fig8_ps02_max_gain_pct@3\endcsname{18.237}
\expandafter\def\csname res@derived.fig8_ps02_max_gain_pct@4\endcsname{18.2367}
\expandafter\def\csname res@derived.fig8_ps02_max_gain_pct@5\endcsname{18.23672}
\expandafter\def\csname res@derived.fig8_ps02_max_gain_pct@6\endcsname{18.236721}
\expandafter\def\csname res@derived.fig8_ps02_max_gain_pct@int\endcsname{18}
\expandafter\def\csname res@derived.fig8_ps02_max_gain_pct@full\endcsname{18.236721381335617}
\expandafter\def\csname res@derived.fig8_ps02_max_gain_pct@\endcsname{18.24}
\expandafter\def\csname res@derived.fig8_ps02_max_gain_pe@0\endcsname{1}
\expandafter\def\csname res@derived.fig8_ps02_max_gain_pe@1\endcsname{0.7}
\expandafter\def\csname res@derived.fig8_ps02_max_gain_pe@2\endcsname{0.70}
\expandafter\def\csname res@derived.fig8_ps02_max_gain_pe@3\endcsname{0.700}
\expandafter\def\csname res@derived.fig8_ps02_max_gain_pe@4\endcsname{0.7000}
\expandafter\def\csname res@derived.fig8_ps02_max_gain_pe@5\endcsname{0.70000}
\expandafter\def\csname res@derived.fig8_ps02_max_gain_pe@6\endcsname{0.700000}
\expandafter\def\csname res@derived.fig8_ps02_max_gain_pe@int\endcsname{1}
\expandafter\def\csname res@derived.fig8_ps02_max_gain_pe@full\endcsname{0.7}
\expandafter\def\csname res@derived.fig8_ps02_max_gain_pe@\endcsname{0.700000}
\expandafter\def\csname res@gain_sizes.n5_ps1.peak_max_pct@0\endcsname{22}
\expandafter\def\csname res@gain_sizes.n5_ps1.peak_max_pct@1\endcsname{22.4}
\expandafter\def\csname res@gain_sizes.n5_ps1.peak_max_pct@2\endcsname{22.39}
\expandafter\def\csname res@gain_sizes.n5_ps1.peak_max_pct@3\endcsname{22.388}
\expandafter\def\csname res@gain_sizes.n5_ps1.peak_max_pct@4\endcsname{22.3878}
\expandafter\def\csname res@gain_sizes.n5_ps1.peak_max_pct@5\endcsname{22.38781}
\expandafter\def\csname res@gain_sizes.n5_ps1.peak_max_pct@6\endcsname{22.387805}
\expandafter\def\csname res@gain_sizes.n5_ps1.peak_max_pct@int\endcsname{22}
\expandafter\def\csname res@gain_sizes.n5_ps1.peak_max_pct@full\endcsname{22.38780517914918}
\expandafter\def\csname res@gain_sizes.n5_ps1.peak_max_pct@\endcsname{22.39}
\expandafter\def\csname res@gain_sizes.n8_ps1.peak_max_pct@0\endcsname{64}
\expandafter\def\csname res@gain_sizes.n8_ps1.peak_max_pct@1\endcsname{64.1}
\expandafter\def\csname res@gain_sizes.n8_ps1.peak_max_pct@2\endcsname{64.15}
\expandafter\def\csname res@gain_sizes.n8_ps1.peak_max_pct@3\endcsname{64.146}
\expandafter\def\csname res@gain_sizes.n8_ps1.peak_max_pct@4\endcsname{64.1458}
\expandafter\def\csname res@gain_sizes.n8_ps1.peak_max_pct@5\endcsname{64.14583}
\expandafter\def\csname res@gain_sizes.n8_ps1.peak_max_pct@6\endcsname{64.145832}
\expandafter\def\csname res@gain_sizes.n8_ps1.peak_max_pct@int\endcsname{64}
\expandafter\def\csname res@gain_sizes.n8_ps1.peak_max_pct@full\endcsname{64.14583197909948}
\expandafter\def\csname res@gain_sizes.n8_ps1.peak_max_pct@\endcsname{64.15}
\expandafter\def\csname res@gain_sizes.n8_ps1.peak_min_pct@0\endcsname{61}
\expandafter\def\csname res@gain_sizes.n8_ps1.peak_min_pct@1\endcsname{61.4}
\expandafter\def\csname res@gain_sizes.n8_ps1.peak_min_pct@2\endcsname{61.45}
\expandafter\def\csname res@gain_sizes.n8_ps1.peak_min_pct@3\endcsname{61.448}
\expandafter\def\csname res@gain_sizes.n8_ps1.peak_min_pct@4\endcsname{61.4476}
\expandafter\def\csname res@gain_sizes.n8_ps1.peak_min_pct@5\endcsname{61.44761}
\expandafter\def\csname res@gain_sizes.n8_ps1.peak_min_pct@6\endcsname{61.447606}
\expandafter\def\csname res@gain_sizes.n8_ps1.peak_min_pct@int\endcsname{61}
\expandafter\def\csname res@gain_sizes.n8_ps1.peak_min_pct@full\endcsname{61.447605801291026}
\expandafter\def\csname res@gain_sizes.n8_ps1.peak_min_pct@\endcsname{61.45}
\expandafter\def\csname res@large_n.vstar.8.P@\endcsname{265{,}919}
\expandafter\def\csname res@large_n.vstar.8.P@plain\endcsname{265919}
\expandafter\def\csname res@large_n.vstar.8.X@\endcsname{743{,}880}
\expandafter\def\csname res@large_n.vstar.8.X@plain\endcsname{743880}
\expandafter\def\csname res@large_n.vstar.8.Y@\endcsname{847{,}437}
\expandafter\def\csname res@large_n.vstar.8.Y@plain\endcsname{847437}
\expandafter\def\csname res@large_n.vstar.9.P@\endcsname{1{,}700{,}865}
\expandafter\def\csname res@large_n.vstar.9.P@plain\endcsname{1700865}
\expandafter\def\csname res@large_n.vstar.9.X@\endcsname{5{,}478{,}732}
\expandafter\def\csname res@large_n.vstar.9.X@plain\endcsname{5478732}
\expandafter\def\csname res@large_n.vstar.9.Y@\endcsname{6{,}381{,}648}
\expandafter\def\csname res@large_n.vstar.9.Y@plain\endcsname{6381648}
\expandafter\def\csname res@policy_distances.grid5_cells.6_0.9_0.5.fs.D@0\endcsname{0}
\expandafter\def\csname res@policy_distances.grid5_cells.6_0.9_0.5.fs.D@1\endcsname{0.1}
\expandafter\def\csname res@policy_distances.grid5_cells.6_0.9_0.5.fs.D@2\endcsname{0.09}
\expandafter\def\csname res@policy_distances.grid5_cells.6_0.9_0.5.fs.D@3\endcsname{0.087}
\expandafter\def\csname res@policy_distances.grid5_cells.6_0.9_0.5.fs.D@4\endcsname{0.0870}
\expandafter\def\csname res@policy_distances.grid5_cells.6_0.9_0.5.fs.D@5\endcsname{0.08699}
\expandafter\def\csname res@policy_distances.grid5_cells.6_0.9_0.5.fs.D@6\endcsname{0.086993}
\expandafter\def\csname res@policy_distances.grid5_cells.6_0.9_0.5.fs.D@int\endcsname{0}
\expandafter\def\csname res@policy_distances.grid5_cells.6_0.9_0.5.fs.D@full\endcsname{0.08699328123231402}
\expandafter\def\csname res@policy_distances.grid5_cells.6_0.9_0.5.fs.D@\endcsname{0.086993}
\expandafter\def\csname res@policy_distances.grid5_cells.6_0.9_0.5.fs.dV_pct@0\endcsname{43}
\expandafter\def\csname res@policy_distances.grid5_cells.6_0.9_0.5.fs.dV_pct@1\endcsname{43.1}
\expandafter\def\csname res@policy_distances.grid5_cells.6_0.9_0.5.fs.dV_pct@2\endcsname{43.14}
\expandafter\def\csname res@policy_distances.grid5_cells.6_0.9_0.5.fs.dV_pct@3\endcsname{43.137}
\expandafter\def\csname res@policy_distances.grid5_cells.6_0.9_0.5.fs.dV_pct@4\endcsname{43.1366}
\expandafter\def\csname res@policy_distances.grid5_cells.6_0.9_0.5.fs.dV_pct@5\endcsname{43.13659}
\expandafter\def\csname res@policy_distances.grid5_cells.6_0.9_0.5.fs.dV_pct@6\endcsname{43.136591}
\expandafter\def\csname res@policy_distances.grid5_cells.6_0.9_0.5.fs.dV_pct@int\endcsname{43}
\expandafter\def\csname res@policy_distances.grid5_cells.6_0.9_0.5.fs.dV_pct@full\endcsname{43.13659131842564}
\expandafter\def\csname res@policy_distances.grid5_cells.6_0.9_0.5.fs.dV_pct@\endcsname{43.14}

\expandafter\def\csname res@derived.fig41_N7@\endcsname{7}
\expandafter\def\csname res@derived.fig41_N7@plain\endcsname{7}
\expandafter\def\csname res@derived.fig41_N8@\endcsname{8}
\expandafter\def\csname res@derived.fig41_N8@plain\endcsname{8}
\expandafter\def\csname res@derived.fig41_c@\endcsname{5}
\expandafter\def\csname res@derived.fig41_c@plain\endcsname{5}
\expandafter\def\csname res@derived.fig41_main_N@\endcsname{6}
\expandafter\def\csname res@derived.fig41_main_N@plain\endcsname{6}
\expandafter\def\csname res@derived.fig41_ps_det@0\endcsname{1}
\expandafter\def\csname res@derived.fig41_ps_det@1\endcsname{1.0}
\expandafter\def\csname res@derived.fig41_ps_det@2\endcsname{1.00}
\expandafter\def\csname res@derived.fig41_ps_det@3\endcsname{1.000}
\expandafter\def\csname res@derived.fig41_ps_det@4\endcsname{1.0000}
\expandafter\def\csname res@derived.fig41_ps_det@5\endcsname{1.00000}
\expandafter\def\csname res@derived.fig41_ps_det@6\endcsname{1.000000}
\expandafter\def\csname res@derived.fig41_ps_det@int\endcsname{1}
\expandafter\def\csname res@derived.fig41_ps_det@full\endcsname{1.0}
\expandafter\def\csname res@derived.fig41_ps_det@\endcsname{1.000000}
\expandafter\def\csname res@derived.fig41_ps_low@0\endcsname{0}
\expandafter\def\csname res@derived.fig41_ps_low@1\endcsname{0.2}
\expandafter\def\csname res@derived.fig41_ps_low@2\endcsname{0.20}
\expandafter\def\csname res@derived.fig41_ps_low@3\endcsname{0.200}
\expandafter\def\csname res@derived.fig41_ps_low@4\endcsname{0.2000}
\expandafter\def\csname res@derived.fig41_ps_low@5\endcsname{0.20000}
\expandafter\def\csname res@derived.fig41_ps_low@6\endcsname{0.200000}
\expandafter\def\csname res@derived.fig41_ps_low@int\endcsname{0}
\expandafter\def\csname res@derived.fig41_ps_low@full\endcsname{0.2}
\expandafter\def\csname res@derived.fig41_ps_low@\endcsname{0.200000}
\expandafter\def\csname res@derived.fig41_ps_prob@0\endcsname{0}
\expandafter\def\csname res@derived.fig41_ps_prob@1\endcsname{0.5}
\expandafter\def\csname res@derived.fig41_ps_prob@2\endcsname{0.50}
\expandafter\def\csname res@derived.fig41_ps_prob@3\endcsname{0.500}
\expandafter\def\csname res@derived.fig41_ps_prob@4\endcsname{0.5000}
\expandafter\def\csname res@derived.fig41_ps_prob@5\endcsname{0.50000}
\expandafter\def\csname res@derived.fig41_ps_prob@6\endcsname{0.500000}
\expandafter\def\csname res@derived.fig41_ps_prob@int\endcsname{0}
\expandafter\def\csname res@derived.fig41_ps_prob@full\endcsname{0.5}
\expandafter\def\csname res@derived.fig41_ps_prob@\endcsname{0.500000}
\expandafter\def\csname res@derived.fig41_slow_fs_pe1_ps02_max_pct@0\endcsname{935}
\expandafter\def\csname res@derived.fig41_slow_fs_pe1_ps02_max_pct@1\endcsname{935.2}
\expandafter\def\csname res@derived.fig41_slow_fs_pe1_ps02_max_pct@2\endcsname{935.23}
\expandafter\def\csname res@derived.fig41_slow_fs_pe1_ps02_max_pct@3\endcsname{935.231}
\expandafter\def\csname res@derived.fig41_slow_fs_pe1_ps02_max_pct@4\endcsname{935.2306}
\expandafter\def\csname res@derived.fig41_slow_fs_pe1_ps02_max_pct@5\endcsname{935.23061}
\expandafter\def\csname res@derived.fig41_slow_fs_pe1_ps02_max_pct@6\endcsname{935.230607}
\expandafter\def\csname res@derived.fig41_slow_fs_pe1_ps02_max_pct@int\endcsname{935}
\expandafter\def\csname res@derived.fig41_slow_fs_pe1_ps02_max_pct@full\endcsname{935.2306067477698}
\expandafter\def\csname res@derived.fig41_slow_fs_pe1_ps02_max_pct@\endcsname{935.23}
\expandafter\def\csname res@derived.fig41_slow_fs_pe1_ps05_hi_pct@0\endcsname{206}
\expandafter\def\csname res@derived.fig41_slow_fs_pe1_ps05_hi_pct@1\endcsname{206.0}
\expandafter\def\csname res@derived.fig41_slow_fs_pe1_ps05_hi_pct@2\endcsname{206.00}
\expandafter\def\csname res@derived.fig41_slow_fs_pe1_ps05_hi_pct@3\endcsname{205.995}
\expandafter\def\csname res@derived.fig41_slow_fs_pe1_ps05_hi_pct@4\endcsname{205.9953}
\expandafter\def\csname res@derived.fig41_slow_fs_pe1_ps05_hi_pct@5\endcsname{205.99534}
\expandafter\def\csname res@derived.fig41_slow_fs_pe1_ps05_hi_pct@6\endcsname{205.995342}
\expandafter\def\csname res@derived.fig41_slow_fs_pe1_ps05_hi_pct@int\endcsname{206}
\expandafter\def\csname res@derived.fig41_slow_fs_pe1_ps05_hi_pct@full\endcsname{205.99534218386148}
\expandafter\def\csname res@derived.fig41_slow_fs_pe1_ps05_hi_pct@\endcsname{206.00}
\expandafter\def\csname res@derived.fig41_slow_fs_pe1_ps05_lo_pct@0\endcsname{57}
\expandafter\def\csname res@derived.fig41_slow_fs_pe1_ps05_lo_pct@1\endcsname{56.8}
\expandafter\def\csname res@derived.fig41_slow_fs_pe1_ps05_lo_pct@2\endcsname{56.76}
\expandafter\def\csname res@derived.fig41_slow_fs_pe1_ps05_lo_pct@3\endcsname{56.757}
\expandafter\def\csname res@derived.fig41_slow_fs_pe1_ps05_lo_pct@4\endcsname{56.7568}
\expandafter\def\csname res@derived.fig41_slow_fs_pe1_ps05_lo_pct@5\endcsname{56.75676}
\expandafter\def\csname res@derived.fig41_slow_fs_pe1_ps05_lo_pct@6\endcsname{56.756757}
\expandafter\def\csname res@derived.fig41_slow_fs_pe1_ps05_lo_pct@int\endcsname{57}
\expandafter\def\csname res@derived.fig41_slow_fs_pe1_ps05_lo_pct@full\endcsname{56.75675675675676}
\expandafter\def\csname res@derived.fig41_slow_fs_pe1_ps05_lo_pct@\endcsname{56.76}
\expandafter\def\csname res@derived.fig41_slow_nd_pe1_prob_max_pct@0\endcsname{4}
\expandafter\def\csname res@derived.fig41_slow_nd_pe1_prob_max_pct@1\endcsname{3.6}
\expandafter\def\csname res@derived.fig41_slow_nd_pe1_prob_max_pct@2\endcsname{3.60}
\expandafter\def\csname res@derived.fig41_slow_nd_pe1_prob_max_pct@3\endcsname{3.595}
\expandafter\def\csname res@derived.fig41_slow_nd_pe1_prob_max_pct@4\endcsname{3.5952}
\expandafter\def\csname res@derived.fig41_slow_nd_pe1_prob_max_pct@5\endcsname{3.59516}
\expandafter\def\csname res@derived.fig41_slow_nd_pe1_prob_max_pct@6\endcsname{3.595156}
\expandafter\def\csname res@derived.fig41_slow_nd_pe1_prob_max_pct@int\endcsname{4}
\expandafter\def\csname res@derived.fig41_slow_nd_pe1_prob_max_pct@full\endcsname{3.59515606208769}
\expandafter\def\csname res@derived.fig41_slow_nd_pe1_prob_max_pct@\endcsname{3.60}
\expandafter\def\csname res@derived.cross08_no_handoff_ps_min@0\endcsname{1}
\expandafter\def\csname res@derived.cross08_no_handoff_ps_min@1\endcsname{0.7}
\expandafter\def\csname res@derived.cross08_no_handoff_ps_min@2\endcsname{0.70}
\expandafter\def\csname res@derived.cross08_no_handoff_ps_min@3\endcsname{0.700}
\expandafter\def\csname res@derived.cross08_no_handoff_ps_min@4\endcsname{0.7000}
\expandafter\def\csname res@derived.cross08_no_handoff_ps_min@5\endcsname{0.70000}
\expandafter\def\csname res@derived.cross08_no_handoff_ps_min@6\endcsname{0.700000}
\expandafter\def\csname res@derived.cross08_no_handoff_ps_min@int\endcsname{1}
\expandafter\def\csname res@derived.cross08_no_handoff_ps_min@full\endcsname{0.7}
\expandafter\def\csname res@derived.cross08_no_handoff_ps_min@\endcsname{0.700000}
\expandafter\def\csname res@derived.cross08_ps05_c3_cpe_tex@\endcsname{2.1\text{--}2.4}
\expandafter\def\csname res@derived.cross08_ps05_c7_cpe_tex@\endcsname{3.0\text{--}3.5}
\expandafter\def\csname res@derived.audit_vi_maxrel@0\endcsname{0}
\expandafter\def\csname res@derived.audit_vi_maxrel@1\endcsname{0.0}
\expandafter\def\csname res@derived.audit_vi_maxrel@2\endcsname{0.00}
\expandafter\def\csname res@derived.audit_vi_maxrel@3\endcsname{0.000}
\expandafter\def\csname res@derived.audit_vi_maxrel@4\endcsname{0.0000}
\expandafter\def\csname res@derived.audit_vi_maxrel@5\endcsname{0.00000}
\expandafter\def\csname res@derived.audit_vi_maxrel@6\endcsname{0.000000}
\expandafter\def\csname res@derived.audit_vi_maxrel@int\endcsname{0}
\expandafter\def\csname res@derived.audit_vi_maxrel@full\endcsname{1.8401367096790913e-08}
\expandafter\def\csname res@derived.audit_vi_maxrel@\endcsname{1.84\times10^{-8}}
\expandafter\def\csname res@derived.audit_guard@\endcsname{10^{10}}
\expandafter\def\csname res@derived.audit_pi_tol@\endcsname{10^{-12}}
\expandafter\def\csname res@ch06.mc.asap_n6.exact@0\endcsname{11}
\expandafter\def\csname res@ch06.mc.asap_n6.exact@1\endcsname{11.4}
\expandafter\def\csname res@ch06.mc.asap_n6.exact@2\endcsname{11.40}
\expandafter\def\csname res@ch06.mc.asap_n6.exact@3\endcsname{11.395}
\expandafter\def\csname res@ch06.mc.asap_n6.exact@4\endcsname{11.3954}
\expandafter\def\csname res@ch06.mc.asap_n6.exact@5\endcsname{11.39537}
\expandafter\def\csname res@ch06.mc.asap_n6.exact@6\endcsname{11.395368}
\expandafter\def\csname res@ch06.mc.asap_n6.exact@int\endcsname{11}
\expandafter\def\csname res@ch06.mc.asap_n6.exact@full\endcsname{11.395367784747641}
\expandafter\def\csname res@ch06.mc.asap_n6.exact@\endcsname{11.395368}
\expandafter\def\csname res@ch06.mc.asap_n6.mean@0\endcsname{11}
\expandafter\def\csname res@ch06.mc.asap_n6.mean@1\endcsname{11.3}
\expandafter\def\csname res@ch06.mc.asap_n6.mean@2\endcsname{11.26}
\expandafter\def\csname res@ch06.mc.asap_n6.mean@3\endcsname{11.265}
\expandafter\def\csname res@ch06.mc.asap_n6.mean@4\endcsname{11.2647}
\expandafter\def\csname res@ch06.mc.asap_n6.mean@5\endcsname{11.26475}
\expandafter\def\csname res@ch06.mc.asap_n6.mean@6\endcsname{11.264750}
\expandafter\def\csname res@ch06.mc.asap_n6.mean@int\endcsname{11}
\expandafter\def\csname res@ch06.mc.asap_n6.mean@full\endcsname{11.26475}
\expandafter\def\csname res@ch06.mc.asap_n6.mean@\endcsname{11.264750}
\expandafter\def\csname res@ch06.mc.asap_n6.se@0\endcsname{0}
\expandafter\def\csname res@ch06.mc.asap_n6.se@1\endcsname{0.1}
\expandafter\def\csname res@ch06.mc.asap_n6.se@2\endcsname{0.07}
\expandafter\def\csname res@ch06.mc.asap_n6.se@3\endcsname{0.073}
\expandafter\def\csname res@ch06.mc.asap_n6.se@4\endcsname{0.0727}
\expandafter\def\csname res@ch06.mc.asap_n6.se@5\endcsname{0.07273}
\expandafter\def\csname res@ch06.mc.asap_n6.se@6\endcsname{0.072731}
\expandafter\def\csname res@ch06.mc.asap_n6.se@int\endcsname{0}
\expandafter\def\csname res@ch06.mc.asap_n6.se@full\endcsname{0.07273068375515916}
\expandafter\def\csname res@ch06.mc.asap_n6.se@\endcsname{0.072731}
\expandafter\def\csname res@ch06.mc.balanced_n4.exact@0\endcsname{26}
\expandafter\def\csname res@ch06.mc.balanced_n4.exact@1\endcsname{26.3}
\expandafter\def\csname res@ch06.mc.balanced_n4.exact@2\endcsname{26.30}
\expandafter\def\csname res@ch06.mc.balanced_n4.exact@3\endcsname{26.300}
\expandafter\def\csname res@ch06.mc.balanced_n4.exact@4\endcsname{26.2999}
\expandafter\def\csname res@ch06.mc.balanced_n4.exact@5\endcsname{26.29993}
\expandafter\def\csname res@ch06.mc.balanced_n4.exact@6\endcsname{26.299935}
\expandafter\def\csname res@ch06.mc.balanced_n4.exact@int\endcsname{26}
\expandafter\def\csname res@ch06.mc.balanced_n4.exact@full\endcsname{26.299934709621965}
\expandafter\def\csname res@ch06.mc.balanced_n4.exact@\endcsname{26.299935}
\expandafter\def\csname res@ch06.mc.balanced_n4.mean@0\endcsname{26}
\expandafter\def\csname res@ch06.mc.balanced_n4.mean@1\endcsname{26.1}
\expandafter\def\csname res@ch06.mc.balanced_n4.mean@2\endcsname{26.06}
\expandafter\def\csname res@ch06.mc.balanced_n4.mean@3\endcsname{26.063}
\expandafter\def\csname res@ch06.mc.balanced_n4.mean@4\endcsname{26.0627}
\expandafter\def\csname res@ch06.mc.balanced_n4.mean@5\endcsname{26.06270}
\expandafter\def\csname res@ch06.mc.balanced_n4.mean@6\endcsname{26.062700}
\expandafter\def\csname res@ch06.mc.balanced_n4.mean@int\endcsname{26}
\expandafter\def\csname res@ch06.mc.balanced_n4.mean@full\endcsname{26.0627}
\expandafter\def\csname res@ch06.mc.balanced_n4.mean@\endcsname{26.062700}
\expandafter\def\csname res@ch06.mc.balanced_n4.se@0\endcsname{0}
\expandafter\def\csname res@ch06.mc.balanced_n4.se@1\endcsname{0.2}
\expandafter\def\csname res@ch06.mc.balanced_n4.se@2\endcsname{0.23}
\expandafter\def\csname res@ch06.mc.balanced_n4.se@3\endcsname{0.234}
\expandafter\def\csname res@ch06.mc.balanced_n4.se@4\endcsname{0.2341}
\expandafter\def\csname res@ch06.mc.balanced_n4.se@5\endcsname{0.23412}
\expandafter\def\csname res@ch06.mc.balanced_n4.se@6\endcsname{0.234117}
\expandafter\def\csname res@ch06.mc.balanced_n4.se@int\endcsname{0}
\expandafter\def\csname res@ch06.mc.balanced_n4.se@full\endcsname{0.23411669946193145}
\expandafter\def\csname res@ch06.mc.balanced_n4.se@\endcsname{0.234117}
\expandafter\def\csname res@derived.audit_et_cells@\endcsname{9}
\expandafter\def\csname res@derived.audit_et_cells@plain\endcsname{9}
\expandafter\def\csname res@derived.audit_gain_cells@\endcsname{6}
\expandafter\def\csname res@derived.audit_gain_cells@plain\endcsname{6}
\expandafter\def\csname res@derived.audit_gain_maxdiff_pp@0\endcsname{0}
\expandafter\def\csname res@derived.audit_gain_maxdiff_pp@1\endcsname{0.0}
\expandafter\def\csname res@derived.audit_gain_maxdiff_pp@2\endcsname{0.00}
\expandafter\def\csname res@derived.audit_gain_maxdiff_pp@3\endcsname{0.000}
\expandafter\def\csname res@derived.audit_gain_maxdiff_pp@4\endcsname{0.0000}
\expandafter\def\csname res@derived.audit_gain_maxdiff_pp@5\endcsname{0.00000}
\expandafter\def\csname res@derived.audit_gain_maxdiff_pp@6\endcsname{0.000000}
\expandafter\def\csname res@derived.audit_gain_maxdiff_pp@int\endcsname{0}
\expandafter\def\csname res@derived.audit_gain_maxdiff_pp@full\endcsname{3.1984425441500264e-08}
\expandafter\def\csname res@derived.audit_gain_maxdiff_pp@\endcsname{3.20\times10^{-8}}
\expandafter\def\csname res@derived.rcert_width_max_fs_ub_tex@\endcsname{4.35\times10^{-5}}
\expandafter\def\csname res@derived.rcert_width_max_nd_rest_ub_tex@\endcsname{1.44\times10^{-4}}
\expandafter\def\csname res@derived.rcert_width_max_nd_ub_tex@\endcsname{3.36\times10^{-3}}
\expandafter\def\csname res@derived.hw_delft21_cut_cpe_4dp_tex@\endcsname{0.0230}
\expandafter\def\csname res@derived.hw_delft21_tau_cpe_4dp_tex@\endcsname{0.0470}
\expandafter\def\csname res@derived.hw_delft22_cut_cpe_4dp_tex@\endcsname{0.0455}
\expandafter\def\csname res@derived.hw_delft22_tau_cpe_4dp_tex@\endcsname{0.1206}
\expandafter\def\csname res@derived.closure_growth_hi@0\endcsname{6}
\expandafter\def\csname res@derived.closure_growth_hi@1\endcsname{6.4}
\expandafter\def\csname res@derived.closure_growth_hi@2\endcsname{6.40}
\expandafter\def\csname res@derived.closure_growth_hi@3\endcsname{6.396}
\expandafter\def\csname res@derived.closure_growth_hi@4\endcsname{6.3962}
\expandafter\def\csname res@derived.closure_growth_hi@5\endcsname{6.39618}
\expandafter\def\csname res@derived.closure_growth_hi@6\endcsname{6.396177}
\expandafter\def\csname res@derived.closure_growth_hi@int\endcsname{6}
\expandafter\def\csname res@derived.closure_growth_hi@full\endcsname{6.396177031351653}
\expandafter\def\csname res@derived.closure_growth_hi@\endcsname{6.396177}
\expandafter\def\csname res@derived.closure_growth_lo@0\endcsname{6}
\expandafter\def\csname res@derived.closure_growth_lo@1\endcsname{6.3}
\expandafter\def\csname res@derived.closure_growth_lo@2\endcsname{6.31}
\expandafter\def\csname res@derived.closure_growth_lo@3\endcsname{6.309}
\expandafter\def\csname res@derived.closure_growth_lo@4\endcsname{6.3091}
\expandafter\def\csname res@derived.closure_growth_lo@5\endcsname{6.30909}
\expandafter\def\csname res@derived.closure_growth_lo@6\endcsname{6.309091}
\expandafter\def\csname res@derived.closure_growth_lo@int\endcsname{6}
\expandafter\def\csname res@derived.closure_growth_lo@full\endcsname{6.3090909090909095}
\expandafter\def\csname res@derived.closure_growth_lo@\endcsname{6.309091}
\expandafter\def\csname res@derived.cross_band_cpe_hi@0\endcsname{4}
\expandafter\def\csname res@derived.cross_band_cpe_hi@1\endcsname{3.5}
\expandafter\def\csname res@derived.cross_band_cpe_hi@2\endcsname{3.50}
\expandafter\def\csname res@derived.cross_band_cpe_hi@3\endcsname{3.500}
\expandafter\def\csname res@derived.cross_band_cpe_hi@4\endcsname{3.5000}
\expandafter\def\csname res@derived.cross_band_cpe_hi@5\endcsname{3.50000}
\expandafter\def\csname res@derived.cross_band_cpe_hi@6\endcsname{3.500000}
\expandafter\def\csname res@derived.cross_band_cpe_hi@int\endcsname{4}
\expandafter\def\csname res@derived.cross_band_cpe_hi@full\endcsname{3.5}
\expandafter\def\csname res@derived.cross_band_cpe_hi@\endcsname{3.500000}
\expandafter\def\csname res@derived.cross_band_cpe_lo@0\endcsname{2}
\expandafter\def\csname res@derived.cross_band_cpe_lo@1\endcsname{2.0}
\expandafter\def\csname res@derived.cross_band_cpe_lo@2\endcsname{2.00}
\expandafter\def\csname res@derived.cross_band_cpe_lo@3\endcsname{2.000}
\expandafter\def\csname res@derived.cross_band_cpe_lo@4\endcsname{2.0000}
\expandafter\def\csname res@derived.cross_band_cpe_lo@5\endcsname{2.00000}
\expandafter\def\csname res@derived.cross_band_cpe_lo@6\endcsname{2.000000}
\expandafter\def\csname res@derived.cross_band_cpe_lo@int\endcsname{2}
\expandafter\def\csname res@derived.cross_band_cpe_lo@full\endcsname{2.0}
\expandafter\def\csname res@derived.cross_band_cpe_lo@\endcsname{2.000000}
\expandafter\def\csname res@derived.fs_gap_n9_pct@0\endcsname{3}
\expandafter\def\csname res@derived.fs_gap_n9_pct@1\endcsname{3.0}
\expandafter\def\csname res@derived.fs_gap_n9_pct@2\endcsname{2.97}
\expandafter\def\csname res@derived.fs_gap_n9_pct@3\endcsname{2.972}
\expandafter\def\csname res@derived.fs_gap_n9_pct@4\endcsname{2.9723}
\expandafter\def\csname res@derived.fs_gap_n9_pct@5\endcsname{2.97230}
\expandafter\def\csname res@derived.fs_gap_n9_pct@6\endcsname{2.972305}
\expandafter\def\csname res@derived.fs_gap_n9_pct@int\endcsname{3}
\expandafter\def\csname res@derived.fs_gap_n9_pct@full\endcsname{2.9723045082311383}
\expandafter\def\csname res@derived.fs_gap_n9_pct@\endcsname{2.97}
\expandafter\def\csname res@derived.near_opt_eps_pct@0\endcsname{5}
\expandafter\def\csname res@derived.near_opt_eps_pct@1\endcsname{5.0}
\expandafter\def\csname res@derived.near_opt_eps_pct@2\endcsname{5.00}
\expandafter\def\csname res@derived.near_opt_eps_pct@3\endcsname{5.000}
\expandafter\def\csname res@derived.near_opt_eps_pct@4\endcsname{5.0000}
\expandafter\def\csname res@derived.near_opt_eps_pct@5\endcsname{5.00000}
\expandafter\def\csname res@derived.near_opt_eps_pct@6\endcsname{5.000000}
\expandafter\def\csname res@derived.near_opt_eps_pct@int\endcsname{5}
\expandafter\def\csname res@derived.near_opt_eps_pct@full\endcsname{5.0}
\expandafter\def\csname res@derived.near_opt_eps_pct@\endcsname{5.00}
\expandafter\def\csname res@derived.vstar_mem_growth_n9@0\endcsname{10}
\expandafter\def\csname res@derived.vstar_mem_growth_n9@1\endcsname{10.3}
\expandafter\def\csname res@derived.vstar_mem_growth_n9@2\endcsname{10.26}
\expandafter\def\csname res@derived.vstar_mem_growth_n9@3\endcsname{10.263}
\expandafter\def\csname res@derived.vstar_mem_growth_n9@4\endcsname{10.2628}
\expandafter\def\csname res@derived.vstar_mem_growth_n9@5\endcsname{10.26279}
\expandafter\def\csname res@derived.vstar_mem_growth_n9@6\endcsname{10.262795}
\expandafter\def\csname res@derived.vstar_mem_growth_n9@int\endcsname{10}
\expandafter\def\csname res@derived.vstar_mem_growth_n9@full\endcsname{10.262794682617292}
\expandafter\def\csname res@derived.vstar_mem_growth_n9@\endcsname{10.262795}
\expandafter\def\csname res@derived.fs_gap_low_ub_pct@0\endcsname{4}
\expandafter\def\csname res@derived.fs_gap_low_ub_pct@1\endcsname{4.4}
\expandafter\def\csname res@derived.fs_gap_low_ub_pct@2\endcsname{4.44}
\expandafter\def\csname res@derived.fs_gap_low_ub_pct@3\endcsname{4.440}
\expandafter\def\csname res@derived.fs_gap_low_ub_pct@4\endcsname{4.4400}
\expandafter\def\csname res@derived.fs_gap_low_ub_pct@5\endcsname{4.44000}
\expandafter\def\csname res@derived.fs_gap_low_ub_pct@6\endcsname{4.440000}
\expandafter\def\csname res@derived.fs_gap_low_ub_pct@int\endcsname{4}
\expandafter\def\csname res@derived.fs_gap_low_ub_pct@full\endcsname{4.44}
\expandafter\def\csname res@derived.fs_gap_low_ub_pct@\endcsname{4.44}
\expandafter\def\csname res@derived.rcert_plot_excess_ub_tex@\endcsname{2.5\times10^{-12}}
\expandafter\def\csname res@derived.rcert_plot_outside_count@\endcsname{3}
\expandafter\def\csname res@derived.rcert_plot_outside_count@plain\endcsname{3}
\expandafter\def\csname res@derived.rcert_total_cells@\endcsname{312}
\expandafter\def\csname res@derived.rcert_total_cells@plain\endcsname{312}
\expandafter\def\csname res@derived.audit_dense_width_ub_tex@\endcsname{1.14\times10^{-13}}
\expandafter\def\csname res@derived.audit_sparse_width_ub_tex@\endcsname{2.80\times10^{-4}}
\expandafter\def\csname res@derived.asap_fixed_point_rel_tol@\endcsname{10^{-14}}
\expandafter\def\csname res@delivered_age.N@\endcsname{6}
\expandafter\def\csname res@delivered_age.N@plain\endcsname{6}
\expandafter\def\csname res@delivered_age.c@\endcsname{5}
\expandafter\def\csname res@delivered_age.c@plain\endcsname{5}
\expandafter\def\csname res@delivered_age.fs_younger_max@0\endcsname{0}
\expandafter\def\csname res@delivered_age.fs_younger_max@1\endcsname{0.1}
\expandafter\def\csname res@delivered_age.fs_younger_max@2\endcsname{0.10}
\expandafter\def\csname res@delivered_age.fs_younger_max@3\endcsname{0.097}
\expandafter\def\csname res@delivered_age.fs_younger_max@4\endcsname{0.0973}
\expandafter\def\csname res@delivered_age.fs_younger_max@5\endcsname{0.09734}
\expandafter\def\csname res@delivered_age.fs_younger_max@6\endcsname{0.097344}
\expandafter\def\csname res@delivered_age.fs_younger_max@int\endcsname{0}
\expandafter\def\csname res@delivered_age.fs_younger_max@full\endcsname{0.09734387698128222}
\expandafter\def\csname res@delivered_age.fs_younger_max@\endcsname{0.097344}
\expandafter\def\csname res@delivered_age.nd_older_hi@0\endcsname{3}
\expandafter\def\csname res@delivered_age.nd_older_hi@1\endcsname{3.1}
\expandafter\def\csname res@delivered_age.nd_older_hi@2\endcsname{3.12}
\expandafter\def\csname res@delivered_age.nd_older_hi@3\endcsname{3.115}
\expandafter\def\csname res@delivered_age.nd_older_hi@4\endcsname{3.1154}
\expandafter\def\csname res@delivered_age.nd_older_hi@5\endcsname{3.11538}
\expandafter\def\csname res@delivered_age.nd_older_hi@6\endcsname{3.115376}
\expandafter\def\csname res@delivered_age.nd_older_hi@int\endcsname{3}
\expandafter\def\csname res@delivered_age.nd_older_hi@full\endcsname{3.115376347632771}
\expandafter\def\csname res@delivered_age.nd_older_hi@\endcsname{3.115376}
\expandafter\def\csname res@delivered_age.nd_older_lo@0\endcsname{1}
\expandafter\def\csname res@delivered_age.nd_older_lo@1\endcsname{0.8}
\expandafter\def\csname res@delivered_age.nd_older_lo@2\endcsname{0.78}
\expandafter\def\csname res@delivered_age.nd_older_lo@3\endcsname{0.781}
\expandafter\def\csname res@delivered_age.nd_older_lo@4\endcsname{0.7811}
\expandafter\def\csname res@delivered_age.nd_older_lo@5\endcsname{0.78109}
\expandafter\def\csname res@delivered_age.nd_older_lo@6\endcsname{0.781085}
\expandafter\def\csname res@delivered_age.nd_older_lo@int\endcsname{1}
\expandafter\def\csname res@delivered_age.nd_older_lo@full\endcsname{0.7810851352518213}
\expandafter\def\csname res@delivered_age.nd_older_lo@\endcsname{0.781085}
\expandafter\def\csname res@derived.tuned_asap_help_cpe_min@0\endcsname{2}
\expandafter\def\csname res@derived.tuned_asap_help_cpe_min@1\endcsname{1.8}
\expandafter\def\csname res@derived.tuned_asap_help_cpe_min@2\endcsname{1.80}
\expandafter\def\csname res@derived.tuned_asap_help_cpe_min@3\endcsname{1.800}
\expandafter\def\csname res@derived.tuned_asap_help_cpe_min@4\endcsname{1.8000}
\expandafter\def\csname res@derived.tuned_asap_help_cpe_min@5\endcsname{1.80000}
\expandafter\def\csname res@derived.tuned_asap_help_cpe_min@6\endcsname{1.800000}
\expandafter\def\csname res@derived.tuned_asap_help_cpe_min@int\endcsname{2}
\expandafter\def\csname res@derived.tuned_asap_help_cpe_min@full\endcsname{1.8}
\expandafter\def\csname res@derived.tuned_asap_help_cpe_min@\endcsname{1.800000}
\expandafter\def\csname res@derived.tuned_asap_max_speedup_pct@0\endcsname{3}
\expandafter\def\csname res@derived.tuned_asap_max_speedup_pct@1\endcsname{2.5}
\expandafter\def\csname res@derived.tuned_asap_max_speedup_pct@2\endcsname{2.51}
\expandafter\def\csname res@derived.tuned_asap_max_speedup_pct@3\endcsname{2.510}
\expandafter\def\csname res@derived.tuned_asap_max_speedup_pct@4\endcsname{2.5101}
\expandafter\def\csname res@derived.tuned_asap_max_speedup_pct@5\endcsname{2.51007}
\expandafter\def\csname res@derived.tuned_asap_max_speedup_pct@6\endcsname{2.510066}
\expandafter\def\csname res@derived.tuned_asap_max_speedup_pct@int\endcsname{3}
\expandafter\def\csname res@derived.tuned_asap_max_speedup_pct@full\endcsname{2.5100656330310342}
\expandafter\def\csname res@derived.tuned_asap_max_speedup_pct@\endcsname{2.51}

\NewDocumentCommand{\res}{O{} m}{\ifcsname res@#2@#1\endcsname\csname res@#2@#1\endcsname
  \else\errmessage{undefined result #2 [#1]}\fi}

\newsavebox{\fitbox}
\newcommand{\fitwidth}[1]{\sbox{\fitbox}{#1}\ifdim\wd\fitbox>\linewidth\resizebox{\linewidth}{!}{\usebox{\fitbox}}\else
  \usebox{\fitbox}\fi}
\newcommand{\vdashsep}{\tikz[baseline]\draw[dash pattern=on 2pt off 1.5pt,line width=0.4pt]
  (0,-\dp\strutbox) -- (0,\ht\strutbox);}

\newtheorem{theorem}{Theorem}
\newtheorem{lemma}[theorem]{Lemma}
\theoremstyle{definition}
\newtheorem{definition}[theorem]{Definition}

\newcommand{\E}{\mathbb{E}}
\newcommand{\Vstar}{V^{*}}
\newcommand{\asap}{swap-ASAP\xspace}
\newcommand{\Vnd}{V^{*}_{\mathrm{nd}}}
\newcommand{\Vfs}{V^{*}_{\mathrm{fs}}}
\newcommand{\one}{\mathbf{1}}

\tikzset{
  absorbing/.style={draw,double,rounded corners=3pt,minimum height=8mm,minimum width=10mm,inner sep=2pt,font=\small},
}
\definecolor{okblue}{HTML}{0072B2}
\definecolor{okorange}{HTML}{E69F00}
\definecolor{okgreen}{HTML}{009E73}
\definecolor{okvermilion}{HTML}{D55E00}
\colorlet{phaseS}{gray!10}        %
\colorlet{phaseX}{gray!10}        %
\colorlet{phaseY}{gray!10}        %
\tikzset{
  mininode/.style={circle,draw,fill=white,minimum size=2.2mm,inner sep=0pt,line width=0.5pt},
  miniarc/.style={line width=0.7pt},
  agelabel/.style={font=\scriptsize,inner sep=0.6pt,above},
  phasebox/.style={rounded corners=2pt,inner sep=2.5pt,line width=0.4pt},
  phasestep/.style={-{Stealth[length=1.6mm]},line width=0.5pt},
  prob/.style={font=\scriptsize,fill=white,inner sep=0.8pt},
  header/.style={font=\footnotesize,anchor=base},
  block/.style={draw,rounded corners=2pt,fill=gray!10,align=center,font=\scriptsize,inner sep=2.5pt,line width=0.4pt},
  note/.style={font=\scriptsize,align=left},
}
\newcommand{\minichainN}[4]{%
  \pgfmathtruncatemacro{\last}{#1 - 1}%
  \foreach \i in {0,...,\last} {\node[mininode] (#2-\i) at ($(#3) + (\i*4.2mm, 0)$) {};}%
  \foreach \a/\b/\m in {#4} {%
    \ifx\a\empty\else
      \draw[miniarc] (#2-\a.north) to[out=65,in=115] node[agelabel] {$\m$} (#2-\b.north);%
    \fi}%
}

\definecolor{makoK}{HTML}{30203E}
\definecolor{makoB}{HTML}{366CA0}
\definecolor{makoT}{HTML}{3EB4AD}
\definecolor{makoL}{HTML}{A9E1BD}
\tikzset{
  pnode/.style={circle,draw,line width=0.7pt,fill=white,minimum size=4.2mm,inner sep=0pt,font=\small},
  pnum/.style={font=\footnotesize,anchor=north,inner sep=1pt,text=black!75},
  pact/.style={pnode,fill=makoB,draw=makoB,text=white},
  pweak/.style={pnode,draw=okvermilion,line width=1.4pt},
  plink/.style={line width=1.5pt,makoK},
  pyoung/.style={plink,makoT},
  pold/.style={plink,okvermilion},
  pgone/.style={line width=1.1pt,gray!55,dash pattern=on 2pt off 1.5pt},
  page/.style={font=\footnotesize,inner sep=1pt,above},
  plab/.style={font=\small,anchor=east,align=right},
  pnote/.style={font=\footnotesize,anchor=west,align=left},
  pstep/.style={-{Stealth[length=2.2mm]},line width=0.8pt},
  pcross/.style={okvermilion,line width=1.3pt},
}
\newcommand{\pcut}[1]{\draw[pcross] ($#1 + (-1.1mm,-1.1mm)$) -- ($#1 + (1.1mm,1.1mm)$)
  ($#1 + (-1.1mm,1.1mm)$) -- ($#1 + (1.1mm,-1.1mm)$);}

\makeatletter
\providecommand\captionof[1]{\def\@captype{#1}\caption} %
\makeatother
\newcommand{\ket}[1]{\lvert #1\rangle}
\newcommand{\bra}[1]{\langle #1\rvert}
  
\begin{document}
\title{Optimal Discarding and Swapping Policies in Quantum Repeater Chains}
\author{Christos Chalkias \orcidlink{0009-0003-7164-4970}}
\affiliation{Applied Quantum Algorithms (aQa), Leiden University, Leiden, The Netherlands}
\author{Jan A. Krzywda \orcidlink{0000-0001-6449-1396}}
\affiliation{Applied Quantum Algorithms (aQa), Leiden University, Leiden, The Netherlands}
\affiliation{SURF B.V., Utrecht, The Netherlands}
\author{Evert van Nieuwenburg\orcidlink{0000-0003-0323-0031}}
\affiliation{Applied Quantum Algorithms (aQa), Leiden University, Leiden, The Netherlands}
\affiliation{Instituut-Lorentz, Leiden University, Leiden, The Netherlands}
\begin{abstract}
The quality and speed of establishing long-range entanglement in a quantum repeater chain are ultimately limited by hardware imperfections. 
How close a chain gets to that hardware limit is decided by its control policy: when to swap stored links and when to discard the old ones. 
Optimizing the joint control of swapping and discarding for multi-repeater networks is crucial for practical implementation.
We examine hardware-optimal policies in homogeneous chains of $N = 4$ to $9$ nodes and compare them with \asap, the standard policy in practice. 
We find three regimes that are distinguished by the swap probability $p_s$ and the product of the cutoff time $c$ and the entanglement generation probability $p_e$. 
When swaps are deterministic ($p_s=1$) or memory is short ($c\,p_e \le 1$), always swapping and optimizing only the discards is within $\res[0]{derived.near_opt_eps_pct}\%$ of the optimal end-to-end delivery time. 
If swaps are unreliable ($p_s \le 0.5$) and memories are long-lived ($c\,p_e > \res[1]{derived.cross_band_cpe_hi}$), swap scheduling alone can recover most of the gain over \asap. 
In between ($c\,p_e = \res[1]{derived.cross_band_cpe_lo}$--$\res[1]{derived.cross_band_cpe_hi}$), controlling only one of the two is more than $\res[0]{derived.near_opt_eps_pct}\%$ slower than the optimum in most cases, and swaps and discards must be optimized jointly. 
\end{abstract}
\maketitle
\section{Introduction}\label{sec:intro}

\begin{figure*}[t]
\centering
\begin{tikzpicture}[x=1mm,y=1mm]
  \def\rk#1{\csname res@#1@full\endcsname}
  \colorlet{lvD}{okblue}        %
  \colorlet{lvS}{okvermilion}   %
  \definecolor{pteal}{HTML}{49C1AD}   %
  \newcommand{\taperrule}[3]{\fill[black!80] (#1 - #3,#2) .. controls (#1 - #3/3,#2 + 0.26) and (#1 + #3/3,#2 + 0.26) .. (#1 + #3,#2)
    .. controls (#1 + #3/3,#2 - 0.26) and (#1 - #3/3,#2 - 0.26) .. cycle;}
  \tikzset{
    panel/.style={draw=pteal,fill=white,line width=1pt,rounded corners=4pt},
    ptitle/.style={font=\footnotesize\bfseries,anchor=base,inner sep=0pt},
    cnode/.style={mininode,minimum size=3mm},
    rblk/.style={block,minimum height=5mm,inner sep=1.4pt},
    pblk/.style={block,font=\small,minimum width=11mm,minimum height=6.5mm,inner sep=1pt,inner xsep=2.4pt},
    rstep/.style={draw,line width=0.5pt,minimum width=40mm,minimum height=5.6mm,inner sep=0pt},
    tiny6/.style={font=\fontsize{6}{7}\selectfont},
    tick/.style={font=\scriptsize,inner sep=1pt},
    lab/.style={font=\scriptsize,align=center,inner sep=1pt},
    gnode/.style={circle,draw,fill=white,minimum size=1.6mm,inner sep=0pt,line width=0.4pt},
    glink/.style={line width=0.6pt},
    declare function={cx(\v)=125 + (log10(\v) + 1)*(44/log10(200)); py(\v)=(\v - 0.1)/0.9*28;},
  }
  \filldraw[panel] (0.5,-21.2) rectangle (52,43);
  \filldraw[panel] (55,-21.2) rectangle (113,43);
  \filldraw[panel] (116,-21.2) rectangle (177.5,43);

  \node[ptitle] at (26.25,38.3) {(a) Repeater chain};
  \taperrule{26.25}{36.4}{20}
  \foreach \i in {0,...,4} {\node[cnode] (n\i) at (6 + \i*10, 27) {}; \node[tick,below=0.4mm of n\i] {$\i$};}
  \foreach \e in {n0,n4} {   %
    \begin{scope}[shift={($(\e) + (0,0.45)$)}]
      \fill[black!65,rounded corners=0.25pt] (-1.55,2.55) rectangle (1.55,4.85);   %
      \fill[white] (-1.2,2.9) rectangle (1.2,4.5);                                %
      \fill[black!65] (-0.22,2.05) rectangle (0.22,2.6) (-0.85,1.8) rectangle (0.85,2.1);   %
    \end{scope}}
  \draw[miniarc] (n0.north east) to[out=60,in=120] node[agelabel] {$2$} (n1.north west);
  \draw[miniarc] (n1.north east) to[out=60,in=120] node[agelabel] {$0$} (n2.north west);
  \draw[miniarc,lvD] (n3.north east) to[out=60,in=120] node[agelabel,text=lvD] {$4$} (n4.north west);
  \node[cnode,draw=lvS,line width=0.9pt] at (n1) {};
  \node[lab,text=lvS,font=\scriptsize\bfseries] at ($(n1) + (0,-6.5)$) {swap?};
  \node[lab,text=lvD,font=\scriptsize\bfseries] at ($(n3)!0.5!(n4) + (0,-6.5)$) {discard?};
  \draw[black!30,line width=0.4pt] (3,16.8) -- (49.5,16.8);
  \foreach \k/\t/\c [count=\j] in {g/{generate\enspace($p_e$)}/okgreen,s/{swap\enspace($p_s$)}/lvS,x/discard/lvD,a/{age\enspace(drop if $M\ge c$)}/gray} {
    \node[rstep,draw=\c,fill=\c!22] (r\k) at (26.25, 13.6 - \j*5.6) {};
    \node[font=\scriptsize,anchor=west,inner sep=0pt,text height=1.3ex,text depth=0.3ex] at ($(r\k.west) + (2,0)$) {\t};}
  \node[gnode] (ga) at ($(rg) + (6,0)$) {}; \node[gnode] (gb) at ($(rg) + (14,0)$) {};
  \draw[glink,densely dashed] (ga) -- (gb);
  \node[gnode] (sa) at ($(rs) + (5,0)$) {}; \node[gnode,fill=lvS,draw=lvS] (sb) at ($(rs) + (10,0)$) {};
  \node[gnode] (sc) at ($(rs) + (15,0)$) {};
  \draw[glink] (sa) -- (sb) -- (sc);
  \node[gnode,fill=lvD,draw=lvD] (xa) at ($(rx) + (6,0)$) {}; \node[gnode] (xb) at ($(rx) + (14,0)$) {};
  \draw[glink,lvD] (xa) -- (xb);
  \begin{scope}[shift={($(xa)!0.5!(xb) + (0.2,0.15)$)},rotate=-40,black!80,line width=0.45pt]   %
    \draw (-0.45,-0.75) -- (0.3,1.05) (0.45,-0.75) -- (-0.3,1.05);
    \draw (-0.5,1.5) circle[radius=0.42] (0.5,1.5) circle[radius=0.42];
  \end{scope}
  \node[gnode] (aa) at ($(ra) + (10.8,-0.5)$) {}; \node[gnode] (ab) at ($(ra) + (16.8,-0.5)$) {};
  \draw[glink] (aa) -- node[above,tiny6,inner sep=0.3pt] {$+1$} (ab);
  \draw[phasestep] (ra.east) -- ++(2.4,0) |- (rg.east);
  \foreach \k in {s,x} {\draw[black,line width=1.1pt] (r\k.south west) rectangle (r\k.north east);}
  \draw[line width=1pt] (rs.west) to[out=180,in=180,looseness=0.45] (rx.west);
  \node[font=\small,inner sep=0.5pt,anchor=east] at ($(rs.west)!0.5!(rx.west) + (-2.1,0)$) {$\bm{\pi}$};
  \node[font=\footnotesize,inner sep=0pt] at (26.25,-17.5) {Objective: $\displaystyle \min_{\pi} \E_\pi[T]$};

  \node[ptitle] at (84,38.3) {(b) Exact control};
  \taperrule{84}{36.4}{22}
  \node[rblk,inner xsep=3pt] (mdp) at (84,31) {MDP on the full chain state};
  \node[lab,font=\fontsize{6}{7}\selectfont] (bell) at (84,23) {$\Vstar(s) = 1 + \min\limits_a \sum_{s'} P(s' \mid s, a)\, \Vstar(s')$};
  \draw[phasestep] (mdp) -- (bell);
  \draw[black!30,line width=0.4pt] (58,18) -- (110,18);
  \node[pblk,line width=1.2pt] (sd) at (84,12) {$\Pi_\mathrm{sd}$};
  \node[pblk,draw=lvS,line width=1.2pt] (nd) at (66,5) {\shortstack{$\Pi_\mathrm{nd}$\\[-0.3ex]\fontsize{6}{7}\selectfont never discard}};
  \node[pblk,draw=lvD,line width=1.2pt] (fs) at (102,5) {\shortstack{$\Pi_\mathrm{fs}$\\[-0.3ex]\fontsize{6}{7}\selectfont forced swaps}};
  \node[rblk,draw=black!55,line width=1.2pt,inner xsep=2.4pt] (asap) at (84,-2) {\asap};
  \draw[phasestep,shorten <=0.8mm,shorten >=0.8mm] (sd.west) -| (nd.north); \draw[phasestep,shorten <=0.8mm,shorten >=0.8mm] (sd.east) -| (fs.north);   %
  \draw[phasestep,shorten <=0.8mm,shorten >=0.8mm] (nd.south) |- (asap.west); \draw[phasestep,shorten <=0.8mm,shorten >=0.8mm] (fs.south) |- (asap.east);   %
  \draw[line width=0.6pt] (58.5,-15.1) -- (58.5,-12.9);   %
  \draw[->,line width=0.5pt] (58.5,-14.0) -- (106.8,-14.0) node[right,tiny6,inner sep=0.5pt] {$\E[T]$};
  \foreach \x/\l/\c/\f/\side in {62/{\Vstar}/black/black/above,75/{\min(\Vnd, \Vfs)}/black/white/below,
      89/{\max(\Vnd, \Vfs)}/black/white/above,101.5/{V_{\text{\asap}}}/black!55/black!55/below} {   %
    \node[tiny6,\side=2.1mm,inner sep=0.3pt] (lb) at (\x,-14.0) {$\l$};
    \draw[\c,line width=0.4pt] (\x,-14.0) -- (lb);                  %
    \filldraw[draw=\c,fill=\f,line width=0.5pt] (\x,-14.0) circle[radius=0.85mm];}

  \node[ptitle] at (146.75,38.3) {(c) Mechanism of improvement};
  \taperrule{146.75}{36.4}{23}
  \pgfmathsetmacro{\xL}{cx(0.1)} \pgfmathsetmacro{\xR}{cx(20)} \pgfmathsetmacro{\xone}{cx(1)}
  \pgfmathsetmacro{\xlo}{cx(\rk{derived.cross_band_cpe_lo}/1.15)} \pgfmathsetmacro{\xhi}{cx(\rk{derived.cross_band_cpe_hi}*1.15)}
  \pgfmathsetmacro{\yB}{py(0.1)} \pgfmathsetmacro{\yT}{py(1)}
  \pgfmathsetmacro{\um}{log10(sqrt(\rk{derived.cross_band_cpe_lo}*\rk{derived.cross_band_cpe_hi}))}
  \pgfmathsetmacro{\uz}{log10(sqrt(\rk{ch08.param_map.gain_peak_x_min}*\rk{ch08.param_map.gain_peak_x_max}))}
  \pgfmathsetmacro{\uR}{log10(20)}
  \pgfmathsetmacro{\Kd}{(\uR + 1)/50} \pgfmathsetmacro{\inv}{1/(\uR - \um)}
  \edef\levermapdecl{\noexpand\pgfdeclarefunctionalshading{levermap}{\noexpand\pgfpoint{-50bp}{-50bp}}{\noexpand\pgfpoint{50bp}{50bp}}{}{
    25 add 0.018 mul 0.1 add exch 25 add \Kd\space mul -1 add
    1 index 0.72 sub 25 mul 2.71828 exch exp 1 add 1 exch div
    1 index 3 index dup dup mul 0.45 mul exch 0.12 mul add 0.38 add sub -11.1111 mul 2.71828 exch exp 1 add 1 exch div mul
    1 index \uz\space sub dup 0 lt {0.6 mul} {1.81818 mul} ifelse dup mul neg 2.71828 exch exp 0.5 mul 0.18 add
    2 index \um\space sub \inv\space mul dup 0 lt {pop 0} if dup 1 gt {pop 1} if 0.12 mul 0.45 add
    4 index 0.72 exch sub 1.6129 mul dup 0 lt {pop 0} if dup 1 gt {pop 1} if 0.43 mul add
    2 index mul exch 2 index 1 exch sub mul
    1 index 0.165 mul 1 index add 1 exch sub
    2 index 0.631 mul 2 index 0.553 mul add 1 exch sub
    3 index 3 index 0.302 mul add 1 exch sub
    8 3 roll pop pop pop pop pop}}
  \levermapdecl
  \shade[shading=levermap] (\xL,\yB) rectangle (\xR,\yT);
  \draw[densely dashed,line width=0.4pt,black!50] (\xone,\yB) -- (\xone,\yT);
  \def\archpath{({cx(1.1)},\yB) .. controls ({cx(1.35)},{py(0.52)}) and ({cx(2.1)},{py(0.70)}) .. ({cx(3.5)},{py(0.70)}) .. controls ({cx(5.1)},{py(0.70)}) and ({cx(5.5)},{py(0.42)}) .. ({cx(6.2)},\yB)}   %
  \begin{scope}
    \clip \archpath -- cycle;
    \foreach \t in {-30,-28.4,...,30} {\draw[black!60,line width=0.3pt] (\xlo + \t,\yB) -- ++(45:40);}
  \end{scope}
  \draw[black!75,line width=0.5pt,densely dashed] \archpath;
  \draw[line width=0.5pt] (\xL,\yB) rectangle (\xR,\yT);   %
  \node[tick,anchor=west] at (\xR + 0.8,\yB) {$c\,p_e$};   %
  \node[tick,anchor=south] at (\xL,\yT + 0.8) {$p_s$};
  \foreach \v/\l in {0.1/0.1,1/1,10/10} {\draw ({cx(\v)},\yB) -- ++(0,-1) node[below,tick] {$\l$};}
  \foreach \v in {0.2,0.5,1} {\draw (\xL,{py(\v)}) -- ++(-1,0) node[left,tick] {$\v$};}
  \begin{scope}
    \clip (\xL,\yB) rectangle (\xR,\yT);
    \foreach \k in {1,...,80} {\pgfmathsetmacro{\op}{0.085*(1 - \k/81)^2}\fill[black!70,opacity=\op] (\xR,\yT) circle[x radius=17*\k/80,y radius=14*\k/80];}
  \end{scope}
  \draw[line width=0.5pt] (\xL,\yB) rectangle (\xR,\yT);
  \foreach \c/\t/\y in {lvD!75/{discarding: $\Vfs < \Vnd$}/-7.4,lvS!80/{swap scheduling: $\Vnd < \Vfs$}/-10.9,
      black!65/{none: $\Vstar\approx V_{\text{\asap}} $}/-17.9} {
    \fill[\c] (122,\y - 0.85) rectangle ++(5,1.7);
    \node[lab,font=\footnotesize,anchor=west,inner sep=0pt] at (128,\y) {\strut\t};}
  \begin{scope}
    \clip (122,-14.4 - 0.85) rectangle ++(5,1.7);
    \foreach \t in {-3,-1.4,...,5} {\draw[black!60,line width=0.3pt] (122 + \t,-14.4 - 0.85) -- ++(45:4);}
  \end{scope}
  \draw[black!75,line width=0.5pt,densely dashed] (122,-14.4 - 0.85) rectangle ++(5,1.7);
  \node[lab,font=\footnotesize,anchor=west,inner sep=0pt] at (128,-14.4) {\strut both: $\mathrm{min}(\Vfs, \Vnd)>(1 +\varepsilon)\Vstar$};
\end{tikzpicture}
\caption{Overview: \textbf{(a)} The model: a linear chain of quantum repeaters with two qubits each. The system follows an ordering of operations with the \emph{policy} controlling when a node should swap two stored links and when to discard an aging one. \textbf{(b)} The exact method as a Markov decision process. We also consider two restricted classes: one with only the swap decisions and one with only the discard decisions. We optimize swaps and discards jointly and in isolation and report their expected delivery times compared to \asap. \textbf{(c)} The improvement over \asap (schematic). Discarding carries the optimum's advantage in the region where $c\,p_e\lesssim1$, decreasing as $c$ and $p_e$ get larger. Swap optimization adds little on top of optimal discarding except when both $p_s$ is very low and $c\,p_e$ is very large, the regime where doubling or nested swapping is used in practice. A region in between, around $p_s \le 0.5$ and $c\,p_e = \res[1]{derived.cross_band_cpe_lo}$--$\res[1]{derived.cross_band_cpe_hi}$, needs joint optimization of both swaps and discards to achieve the minimum expected time allowed by the hardware. Panel (c) is a sketch interpolated between the computed settings, mainly $N = 6$ to $8$ at $c = 5$ (Figs.~\ref{fig:gain-split-main} and~\ref{fig:gain-split-sizes}), not a computed map. 
The exact position of the boundaries shifts for different $N$ and $c$, with the band widening as $p_s$ decreases.}
\label{fig:overview}
\end{figure*}
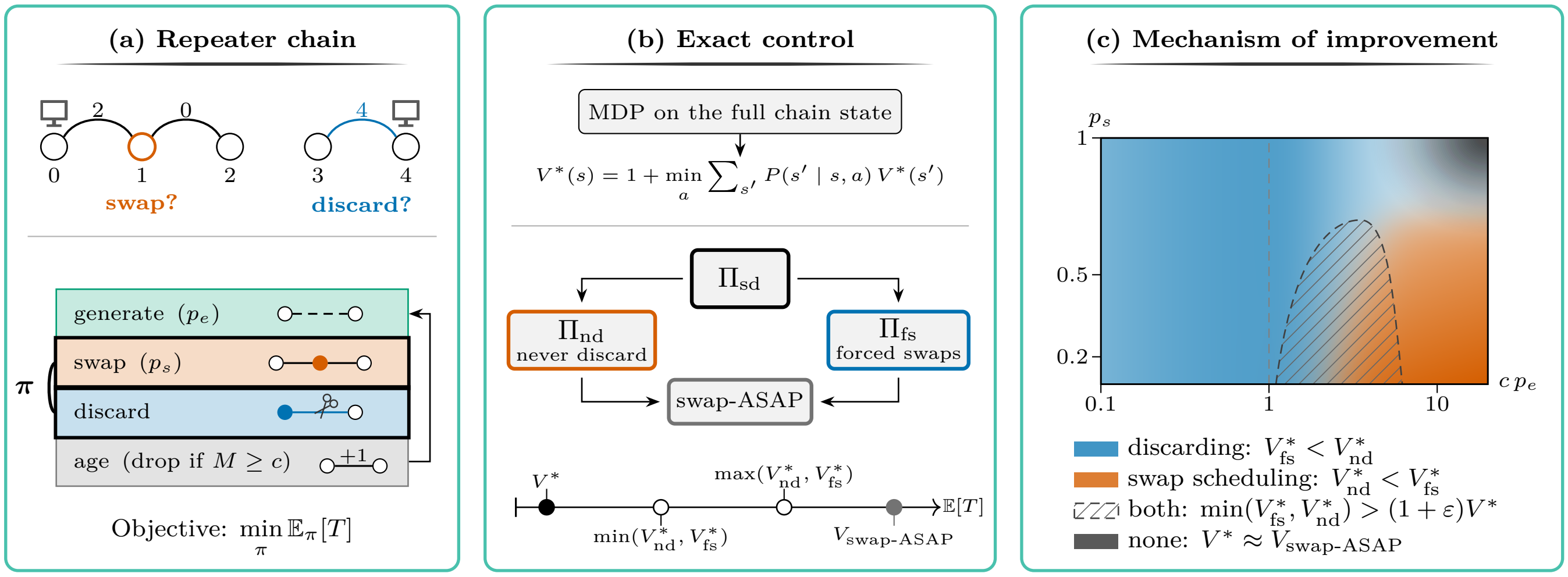

\nocite{shchukin2019waiting,shchukin2022optimal,inesta2023optimal,haldar2024fast,swap-asap,goodenough_noise_2024}

Connecting distant quantum devices requires a quantum network capable of distributing entanglement from node to node. 
Because direct photon transmission suffers from exponential loss, such networks rely on chains of quantum repeater nodes to distribute entanglement over distances that no single generation attempt can reach~\cite{briegel1998quantum, azuma2023quantum}. 
In a repeater chain, adjacent nodes generate short-range elementary links, which are then joined into longer links via entanglement swapping~\cite{teleportation-1993, Event-ready-detectors-1993, briegel1998quantum, durQuantumRepeatersBased1999}. 
While quantum error correction~\cite{shor1995scheme, steane1996error, jiang2009quantum, muralidharan2016optimal} and entanglement purification~\cite{bennett1996purification, deutsch1996quantum, durQuantumRepeatersBased1999} can counter memory decoherence in later-generation architectures, near-term first-generation repeaters without purification~\cite{muralidharan2016optimal} instead rely on a memory cutoff~\cite{collins2007multiplexed, rozpedek2018parameter} that discards stored links once they age past a fixed threshold.

The speed and fidelity with which end-to-end entanglement can be delivered are ultimately limited by two factors: the underlying hardware and the control policy governing how links are generated, swapped, and discarded. 
In a first-generation repeater chain, nodes repeatedly face two coupled decisions. 
The first is about timing: whether to swap two stored links \emph{now}, joining them into a longer link at the risk of losing both, or to wait for a better opportunity. 
The second is about memory management: whether to keep an aging link or to voluntarily discard it to free the memory for a fresh one. 
Unlike in classical networks, discarding an established link can be beneficial because stored links decohere and entanglement swapping passes the noise of both parent links on to the child link. 
Historically, fixed policies have served as the main benchmarks for these decisions, including the symmetric ``doubling protocol''~\cite{briegel1998quantum} and the widely studied \asap policy, which swaps any two links as soon as they meet at a repeater and discards links only upon reaching the cutoff age.

\paragraph{Prior work.}
Both swapping and discarding decisions have been studied extensively, though mostly in isolation. 
For fixed swapping schemes, waiting-time distributions and bounds have been derived for prescribed protocols such as doubling~\cite{shchukin2019waiting}, nested swapping~\cite{brand2020efficient, coopmans2022improved}, deterministic swaps including \asap~\cite{swap-asap}, and global-cutoff chains~\cite{goodenough_noise_2024}. 
Other works tune the parameters of fixed schemes, such as per-level buffer times~\cite{santra2019quantum}, doubling cutoffs~\cite{li2021efficient}, or heuristic combinations of swapping and distillation~\cite{goodenough2021optimizing}. 
Moving beyond fixed schedules, dynamic programming and Markov decision processes (MDPs) have been used to optimize swap schedules for unlimited-lifetime memories~\cite{jiang2007optimal, shchukin2022optimal} and for cutoff-limited memories without voluntary discarding~\cite{inesta2023optimal}.

On the memory-management side, cutoffs originated in early repeater models~\cite{collins2007multiplexed} and were later analyzed for near-term hardware~\cite{rozpedek2018parameter, khatri2019practical}. 
For a single elementary link, exact MDP solutions characterize when to keep or voluntarily discard a stored link~\cite{khatri2021policies, khatri2022design}, and buffered links under decoherence and purification have been analyzed similarly~\cite{davies2024entanglement}. 
Taken together, these studies show that state-informed swapping and discarding each improve delivery time and fidelity over fixed policies.

Combining both decisions in multi-repeater chains, however, has so far relied largely on machine learning. 
Reinforcement learning has been used to design protocols with purification and swapping~\cite{wallnofer2020machine}, to learn joint swap-and-discard policies via Q-learning (alongside exact evaluation formulas for fixed policies)~\cite{haldar2024fast}, to learn discards on top of \asap for secret-key rates~\cite{reiss2023deep}, and to handle classical communication delays~\cite{JanLi24}. 
Although exact MDP evaluation and optimization are classical tools~\cite{bellman1957, howard1960}, the only exact joint optimization over swaps and voluntary discards known to date is a linear program for a three-node chain~\cite{khatri2022design}. 
For longer chains, the exact joint optimum, and the share of the gain attributable to swapping versus discarding, have not been computed.

\paragraph{Our contribution.}
In this work, we introduce an exact dynamic control framework that jointly optimizes swapping and voluntary discarding based on the full state of the network, and we benchmark its performance against \asap. 
For repeater chains of $N = 4$ to $9$ nodes, we compute optimal policies via Bellman's equation, evaluate every policy as an absorbing Markov chain~\cite{kemeny1960finite} using direct sparse LU decomposition, or fixed-point iteration for \asap at $N \ge 9$, and certify the optimum with two-sided bounds in exact arithmetic up to $N = 7$. 
By isolating swap-only and discard-only optima, we characterize how much advantage each control lever provides across hardware regimes.
In particular, we study the advantage as a function of the figure of merit $c\,p_e$ (the product of the memory cutoff $c$ and elementary link generation probability $p_e$). 
Our main findings are as follows:
\begin{itemize}
    \item When elementary links are hard to generate and short-lived ($c\,p_e \le 1$), voluntary discarding accounts for almost all of the optimal gain over \asap, while declining swaps adds little on top of optimal discarding. In this regime, \asap supplemented with optimal discarding is nearly optimal, lying within $\res[0]{derived.near_opt_eps_pct}\%$ of the joint optimum across all sampled settings (Sec.~\ref{sec:levers}).
    \item In contrast, when swaps are unreliable ($p_s \le 0.5$) and memories are long-lived ($c\,p_e > \res[1]{derived.cross_band_cpe_hi}$), dynamic swap scheduling accounts for most of the improvement over \asap.
    \item In the intermediate regime where both decisions matter, the joint optimum outperforms optimizing either swapping or discarding alone, demonstrating that both levers must be controlled simultaneously to achieve the minimum expected delivery time permitted by the hardware.
\end{itemize}

The rest of this paper is organized as follows. In Sec.~\ref{sec:model}, we define the repeater-chain model and MDP formulation. In Sec.~\ref{sec:methods}, we detail our exact policy-evaluation and optimization methods, including the certified bounds. Section~\ref{sec:levers} presents our numerical results and analyzes the relative impact of swapping and discarding across hardware regimes. Finally, we summarize our conclusions and discuss open directions in Sec.~\ref{sec:discussion}.

\section{Model and exact methods}\label{sec:model}
~
We consider a quantum repeater chain with heralded generation and entanglement swapping, i.e.,
the first generation of Ref.~\cite{muralidharan2016optimal} without its purification step. 
An array of quantum repeaters is placed in a line, and each repeater holds two qubits (except for the end-points, each holding one qubit). 
The goal of this system is to deliver an entangled state 
between the two qubits of the end nodes. 
Our target end-to-end entangled state is the Bell state $|\Phi^+\rangle = \tfrac{1}{\sqrt{2}}(|00\rangle + |11\rangle)$.
We model decoherence with the Werner state,
~
\begin{equation}\label{eq:Werner}
\rho(\lambda)=\lambda\,\ket{\Phi^+}\!\bra{\Phi^+}+\tfrac{1-\lambda}{4}\,\mathbb{I}_4,
\end{equation}
~
where $\lambda$ is the Werner parameter related to decoherence, with which we can also express the fidelity to the Bell state $\ket{\Phi^+}$ as $F=\tfrac{1}{4}(3\lambda+1)$.
Interaction with the environment makes $\lambda$ decrease with time, and, under a uniform Pauli noise model (Appendix~\ref{app:noise}), 
the fidelity to the Bell state falls exponentially.
We use the discrete-time approximation, where the dynamics of fidelity read: 
$F(M) =\tfrac{1}{4}(1 + 3e^{-M/\tau_\mathrm{c}})$ for discrete time $M$ and hardware-dependent decay time $\tau_\mathrm{c}$. 
The age at which $\lambda$ falls to $1/e$, the \emph{link coherence time}, is determined by the hardware. 
Both qubits of a link decohere, so for memories with single-qubit $1/e$ coherence time $T$ we have $\tau_\mathrm{c} = T/2$ (Lemma~\ref{lem:noise}). 
By convention, we drop links at age $c = \tau_\mathrm{c}$, which bounds the fidelity from below by $F(\tau_\mathrm{c}) = \tfrac{1}{4}(1+\tfrac{3}{e})\approx0.526$. 
This ties the age to both the fidelity and the link coherence time, ensuring that every link present expresses a non-separable state while also eliminating the need to keep track of one extra parameter. 
Decoherence enters the dynamics only through the cutoff, so the results depend only on $(c, p_e, p_s, N)$ and hold for any cutoff $c \le \tau_\mathrm{c}$. 
The cutoff can be set to $c = 1+\tau_\mathrm{c}\ln[3/(4F_\mathrm{target} - 1)]$, rounded down to an integer number of rounds to accommodate any target fidelity $F_\mathrm{target}$.
Thus, a complete description of the state is the set of all links connecting node $i$ with node $j$ with a link of age $M$,
~
\begin{equation}
    s = \{(i,j;M)\}.
\end{equation}
\subsection{The setup}
\begin{figure}[!htb]
\centering
\resizebox{0.8\linewidth}{!}{\begin{tikzpicture}[x=1mm,y=1mm,pnode/.append style={minimum size=3.36mm}]
  \newcommand{\pchain}[4]{%
    \pgfmathtruncatemacro{\last}{#1 - 1}%
    \foreach \i in {0,...,\last} {\node[pnode] (#2-\i) at ($(#3) + (\i*7, 0)$) {};}%
    \foreach \a/\b/\m in {#4} {%
      \ifx\a\empty\else
        \pgfmathtruncatemacro{\pspan}{\b - \a}%
        \ifnum\pspan>1 \def\pout{30}\def\pin{150}\else\def\pout{45}\def\pin{135}\fi
        \draw[plink] (#2-\a.north) to[out=\pout,in=\pin] node[page] {$\m$} (#2-\b.north);%
      \fi}}
  \newcommand{\pbranch}[5]{%
    \draw[pstep] ($(#1) + (1,1)$) -- node[above,sloped,font=\footnotesize] {#4} ($(#2-0.west) + (-1,0)$);
    \draw[pstep] ($(#1) + (1,-1)$) -- node[below,sloped,font=\footnotesize] {#5} ($(#3-0.west) + (-1,0)$);}

  \node[plab] at (-4,0) {(a) Elementary\\link generation};
  \pchain{2}{g}{0,0}{}
  \pchain{2}{g1}{31,3.5}{0/1/0}
  \pchain{2}{g0}{31,-3.5}{}
  \pbranch{g-1.east}{g1}{g0}{$p_e$}{$1 - p_e$}

  \node[plab] at (-4,-21) {(b) Swap};
  \pchain{3}{w}{0,-21}{0/1/M_1,1/2/M_2}
  \node[pact,fill=okvermilion,draw=okvermilion] at (w-1) {};
  \pchain{3}{w1}{31,-17}{0/2/M_1 + M_2}
  \pchain{3}{w0}{31,-25}{}
  \foreach \r in {w,w1} {\foreach \i/\lab in {0/a,1/v,2/b} {\node[pnum,text height=1.6ex,text depth=0.3ex] at (\r-\i.south) {$\lab$};}}
  \pbranch{w-2.east}{w1}{w0}{$p_s$}{$1 - p_s$}

  \node[plab] at (-4,-41) {(c) Discard};
  \pchain{2}{d}{0,-41}{0/1/M < c}
  \node[pact] at (d-0) {};
  \pchain{2}{d0}{31,-41}{}
  \draw[pstep] ($(d-1.east) + (1,0)$) -- ($(d0-0.west) + (-1,0)$);

  \node[plab] at (-4,-61) {(d) Aging};
  \pchain{2}{c}{0,-61}{0/1/M}
  \pchain{2}{c1}{31,-56.5}{0/1/M + 1}
  \pchain{2}{c0}{31,-65.5}{}
  \pbranch{c-1.east}{c1}{c0}{$M + 1 < c$}{$M + 1 \ge c$}
\end{tikzpicture}}
\caption{The physical ingredients of the model. 
(a) A segment makes an elementary link with probability $p_e$, determined by the hardware, per round. 
(b) A node $v$ (vermilion) holding a link to each side may swap them, which succeeds with probability $p_s$, determined by the hardware. Upon success, they become one link $(a, b)$ whose age is the sum of the ages of the two constituent links; otherwise both are lost. 
(c) A node (blue) may discard a link of age $M < c$, which frees the memories at both ends.
(d) Every round increases the discrete age of every link by one, and a link whose age reaches the cutoff $c$ is discarded.}
\label{fig:5.physics}
\end{figure}
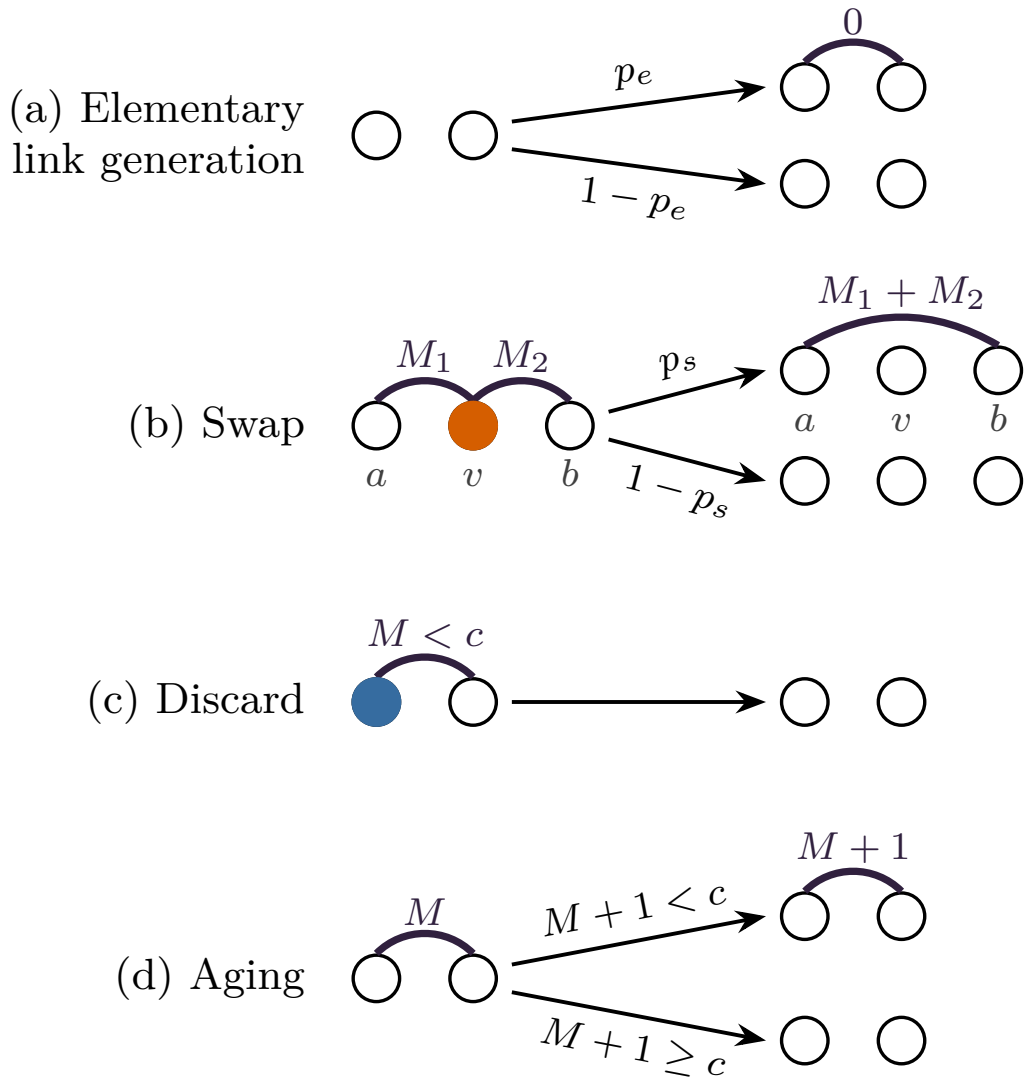
~
The process of achieving end-to-end entanglement is divided into several 
\emph{rounds}.
Each round follows a strict order of operations allowed on the network.
At the beginning of a round, entanglement generation is attempted between all neighboring repeater pairs that hold free opposite-facing qubits. 
This is followed by a swapping phase where each node $v$, given a state of the global network $x$, evaluates a function $g_s(v, x)$ the sign of which decides if a swap is attempted on that node or not. 
This is followed by a check on whether end-to-end entanglement has been achieved, and, if not, a step of discarding old links (the decision of which depends on the evaluation of another function $g_d(v, y)$, where $y$ is the state after the swapping phase). 
Finally, decoherence is accounted for by aging. More precisely:
~
\begin{definition}[The rounds]\label{def:rounds}
A round starts with a global network state $s$ and ends with a new state $s'$, in five steps:
\begin{enumerate}
\setlength{\itemsep}{1pt}\setlength{\parskip}{0pt}
    \item \textit{Generation} ($s \to x$). Each edge $(i, i+1)$ with both qubits free gains the link $(i, i+1; 0)$ with probability $p_e$, resulting in state $x$. Upon successful entanglement generation, two repeaters are \emph{linked} and their qubits share a Werner state~(\ref{eq:Werner}). 
    
    \item \textit{Swapping} ($x \to y$). Every node $v$ that can swap evaluates $g_s(v, x)$ and swaps if $g_s(v,x) > 0$. Resolving the joint swaps gives the post-swap state $y$. Swaps at connected nodes act jointly: they either all succeed, resulting in one long link, or leave no link if at least one fails. 
    
    \item \textit{Delivery}. If $y$ includes a link $(0, N - 1; M)$, end-to-end entanglement is achieved with age $M$ and the round ends.
    \item \textit{Discard}. Every node $v$ that has a link to any neighbor to the right evaluates $g_d(v, y)$, and discards its right link if $g_d(v,y) > 0$.
    \item \textit{Aging} ($y \to s'$). The age of every link is incremented by one $(i, j; M) \rightarrow (i, j; M + 1)$, and links of age $c$ or higher are removed.
\end{enumerate}
\end{definition}
~
The two functions $g_s$ and $g_d$ will be used to define our \emph{policy} (Definition~\ref{def:policy}). 
The generation, delivery and aging steps involve no decision-making and are therefore fixed for all policies. 
See Fig.~\ref{fig:5.physics} for a schematic representation of each operation.

We consider minimization of the expected delivery time $\E[T]$ of one end-to-end link as our main objective. 
Therefore, our value function from each state $s$ under some policy $\pi$ is the expected delivery time from a starting state $s_0=s$,
~
\begin{equation}
    V_\pi(s) \equiv \E_\pi[T|s_0=s].
\end{equation}
~
The \emph{optimal} value $V^*$ is the expected delivery time of an \emph{optimal} policy $\pi^*$, which is the one that minimizes $\E[T]$:
~
\begin{equation}\label{eq:Vstar}
    V^* = \min_{\pi} V_\pi(s) = \min_{\pi} \E_\pi[T|s_0=s].
\end{equation}
~
Therefore, we aim at finding policies that minimize $V$, reducing the problem to a \emph{stochastic shortest path} problem \cite{bertsekas1991ssp}. 

\subsection{Policies and restrictions}
Since entanglement generation and link aging are assumed to be background processes of the environment, a control policy can be defined strictly via its swap and discard decisions.
~
\begin{definition}[Policies]\label{def:policy}
Let $\mathcal{L}(x)$ be the set of nodes that hold two links whose ages sum to less than $c$, i.e., the nodes that are allowed to swap, and let $O(y)$ be the set of nodes that hold a link to their right, i.e., the nodes allowed to discard a link.
A (stationary deterministic) policy $\pi \in \Pi_\mathrm{sd}$ is a pair of real-valued functions $\pi = (g_s, g_d)$ that take a node and the global state as input. 
A node $v \in \mathcal{L}(x)$ swaps when $g_s(v, x) > 0$, and node $v \in O(y)$ discards its right link when $g_d(v, y) > 0$.  
The set of nodes at which swaps happen is  $u(x) = \{v \in \mathcal{L}(x) : g_s(v, x) > 0\}$, and similarly the set of discarding nodes is $d(y) = \{v \in O(y) : g_d(v, y) > 0\}$. Policies that give the same $u(x)$ and $d(y)$ in every state are identified. 
\end{definition}
~
This policy ignores the history and looks only at the current state of the network, and it is deterministic, i.e., the same state always results in the same action. 
Because it sees the entire chain at once, it is a \emph{global-knowledge} policy. 
In a real-world situation, a given node only learns about the success of a generation or a swap at remote nodes after a classical signal is communicated to it. 
Our model takes this communication to be faster than any other timescale. 

Going forward, we consider two policy classes: \textit{forced-swap policies}, which always swap where allowed and may discard freely, and \textit{never-discard policies}, which never discard and may decline swaps.
~
\begin{definition}[Forced-Swap policy]\label{def:fs}\label{def:forcedswap}
A policy is \emph{forced-swap}, $\pi \in \Pi_\mathrm{fs}$, when every node in $\mathcal{L}(x)$ swaps, $u(x) = \mathcal{L}(x)$ ($g_s(v, x) > 0$ for every $v \in \mathcal{L}(x)$). 
\end{definition}
\begin{definition}[Never-Discard policy]\label{def:nd}\label{def:neverdiscard}
A policy is \emph{never-discard}, $\pi \in \Pi_\mathrm{nd}$, when no node discards, $d(y) = \varnothing$ ($g_d(v, y) \le 0$ for every $v \in O(y)$).
\end{definition}
~
Forced-swap policies attempt a swap whenever two links meet at a node. 
Conversely, never-discard policies remove links only through failed swaps or at the cutoff. 
Swap-ASAP is the only policy in both classes since it both has $u(x) = \mathcal{L}(x)$ at every post-generation state and $d(y) = \varnothing$ at every post-swap state by definition. 
Hence $\Pi_\mathrm{fs} \cap \Pi_\mathrm{nd} = \{\text{\asap}\}$. 
Since each class switches off one control lever, comparing its optimum with the full optimum informs us about the importance of each control option. 
Prior work on swapping~\cite{shchukin2019waiting,shchukin2022optimal,inesta2023optimal} lies within $\Pi_\mathrm{nd}$. 
We optimize both levers jointly and compare them in Sec.~\ref{sec:levers}. 
This way, we can identify in which parameter regimes optimal discarding is worth more than optimal swapping and vice versa.

\subsection{Exact methods and taxonomies}\label{sec:methods}
\paragraph{Parameter regimes.}
We consider various combinations of the hardware parameters $p_e$ (the success probability of entanglement generation), $p_s$ (the success probability of a swap) and $c$ (the link cutoff age), for various chain lengths $N$. 
An optimal policy at one set of parameters need not be optimal, or even good, at another. 
We classify the hardware by the value of $p_s$ and of the product $c\,p_e$. 
Swaps are deterministic at $p_s=1$ (relevant for solid-state architectures such as nitrogen-vacancy (NV) centers in diamond~\cite{pfaff2014unconditional,pompili2021realization,hermans2022qubit}). 
Conversely, swaps are probabilistic for $p_s<1$.

The product $c\,p_e$ expresses the cutoff measured in mean elementary-link generation times. 
It is analogous to the quantum link efficiency $\eta_\mathrm{link}$ of~\cite{humphreysDeterministicDeliveryRemote2018a,zhang2024fast}, with the measured coherence time replaced by the cutoff. 
We define links to be sparse for $c\,p_e<1$ and dense for $c\,p_e\gg 1$, with a crossover near $c\,p_e=1$. 
The sparse regime includes cases with slow generation or short memory coherence times~\cite{pompili2021realization,hermans2022qubit}. 
Taking $\tau_\mathrm{c} = T/2$, with $T$ the memory lifetime measured during network operation, and setting $c = \tau_\mathrm{c}$ gives $c\,p_e\approx\res{derived.hw_delft21_tau_cpe_4dp_tex}$~\cite{pompili2021realization} and $c\,p_e\approx\res{derived.hw_delft22_tau_cpe_4dp_tex}$~\cite{hermans2022qubit}. 
The experiments themselves used shorter retry cutoffs, which give $c\,p_e\approx\res{derived.hw_delft21_cut_cpe_4dp_tex}$ and $\res{derived.hw_delft22_cut_cpe_4dp_tex}$.
Appendix~\ref{app:exact} briefly relates repeater experiments to the $(p_s,c\,p_e)$ regimes.
Most of them lie in the deterministic swaps and sparse links regime; longer memory coherence or faster generation would move them towards the crossover regime of $c\,p_e = 1$.

\paragraph{Exact methods.}
We aim at finding the optimal value function of Eq.~\eqref{eq:Vstar} and an optimal policy $\pi^*$. 
Such a policy is a pair of maps  $u(x) \subseteq \mathcal{L}(x)$ and $d(y) \subseteq O(y)$.
Any reasonable policy $\pi$, such as \asap, eventually delivers a link, but its expected delivery time can be very long. 
It follows from one system of linear equations~\cite{kemeny1960finite}, one equation per state $s$ the policy reaches,
\begin{equation}\label{eq:value}
  V_\pi(s) = 1 + \sum_{s'} P\left(s' \mid s, a\right)\, V_\pi(s'),
\end{equation}
where $a = \pi(s)$ is the swap and discard decision the policy takes in state $s$, $P(s' \mid s, \pi(s))$ is the probability that the state transitions from $s$ to $s'$ following a policy $\pi$, and $V_\pi = 0$ once a link is delivered. 
Because of the Markov property, the optimal policy takes the best decision in every state, so its value obeys the same equation with a minimum over decisions~\cite{bertsekas1991ssp},
\begin{equation}\label{eq:bellman-simple}
  \Vstar(s) = 1 + \min_{a} \sum_{s'} P(s' \mid s, a)\, \Vstar(s').
\end{equation}
We solve it by direct search over all states that a policy can reach; the cutoff keeps this set finite. 
Where value iteration is slow, as it is in situations with sparse links, we use policy iteration instead, solving each policy's linear system ($(I - P_\pi)V_\pi = \one$) with sparse LU factorization in double precision.  
Appendix~\ref{app:exact} gives the details, the stopping rules, and a certificate that turns computed values into two-sided bounds, which are rigorous when evaluated in exact arithmetic.

\paragraph{Restricted optima.}
Restriction to only one control mechanism (either swap scheduling or voluntary discards) can only raise the expected delivery time compared to a policy with unrestricted control options.
When both control levers are available, an optimal policy achieves an expected delivery time we denote $\Vstar$. 
Restricting voluntary discards and swapping optimally, as in Refs.~\cite{shchukin2022optimal,inesta2023optimal}, gives $\Vnd \ge \Vstar$, and swapping as soon as two links meet and allowing only voluntary discards gives $\Vfs \ge \Vstar$.
Swap-ASAP obeys both restrictions, so it can do no better than the worse of the two, and hence
~
\begin{equation}\label{eq:opt_ordering}
    \Vstar \le \min(\Vnd, \Vfs) \le \max(\Vnd, \Vfs) \le V_{\text{\asap}}.
\end{equation}

To compare the different optima with each other, we define the gain of an optimal policy $\pi^*$ over a fixed policy $\pi$ as $G = \left(1- \E[T]_{\pi^*}/\E[T]_{\pi}\right) \equiv  \left(1- \Vstar/V_{\pi}\right)$. 
We use the performance of \asap as a relevant metric to measure gains of fixed policies. 
The gain of an optimal policy $\pi^*$ over some fixed policy like \asap informs us about how much better a policy can use the provided hardware. 
It is a direct measure of the suboptimality of \asap. 
On the other hand, the gain of a restricted optimum over \asap informs us about how much of that advantage comes from a given mechanism. 
Even without voluntary discards, \asap is optimal in three-node chains but not in longer ones~\cite{inesta2023optimal}.
We compare with it since it belongs to both restricted classes and as a way to express differences in expected delivery times as percentages rather than through raw delivery times (which can span several orders of magnitude).

\section{Results}\label{sec:levers}

This section investigates which control mechanism carries the gain over \asap and how this depends on the hardware parameters.
We compute the unrestricted globally optimal policy, resulting in the minimum expected delivery time $V^*$.
We compare this with the restricted optima of the never-discard and forced-swap policies, $\Vnd$ and $\Vfs$, as well as the expected delivery times of two fixed policies: \asap and, at $N=5$, the ``doubling'' policy~\cite{briegel1998quantum,shchukin2019waiting}. 
We compute those across various system sizes, identify relevant control parameters and analyze the influence of link efficiency $c\,p_e$ and swap probability $p_s$.
~
\subsection{Chain length}

Table~\ref{tab:12.levers} compares the computed optima across sizes $N = 4$ to $9$ at $c = 5$, $p_e = 0.5$ and $p_s = 0.8$. 
We call a policy nearly optimal when its expected delivery time is within $\varepsilon = \res[0]{derived.near_opt_eps_pct}\%$ of $\Vstar$.

The forced-swap optimum equals $\Vstar$ at $N = 4$, and its gap to $\Vstar$ grows with $N$. 
At $N = 9$, it is $\res[2]{derived.fs_gap_n9_pct}\%$. It is therefore nearly optimal. 
The forced-swap optimum accounts for most of the gap from $V_{\text{\asap}}$ to $\Vstar$ at every $N$, so the growth of the optimum's gain with $N$ comes mainly from discarding. 
This is consistent with a shrinking age budget. 
Ages add under swapping, so at a fixed cutoff each of the $N-1$ segments can use on average only $c/(N-1)$ rounds, and this budget shrinks as $N$ grows. 

The never-discard optimum also gains more as $N$ grows, but less than the forced-swap optimum at every $N$. 
The never-discard optimum gains $16.8\%$ over \asap at $N = 9$; added on top of discarding, however, swap scheduling lifts the gain only from $55.9\%$ to $57.2\%$.

~
\begin{table}[h!]
\centering
\fitwidth{\begin{tabular}{lrrrr|rrr}
\toprule
 & \multicolumn{4}{c}{$\E[T]$} & \multicolumn{3}{c}{gain (\%)} \\
\cmidrule(lr){2-5}\cmidrule(lr){6-8}
$N$ & swap-ASAP & $\Vnd$ & $\Vfs$ & $\Vstar$ & $\Vnd$ & $\Vfs$ & $\Vstar$ \\
\midrule
4 & 5.11 & 5.06 & 4.86 & 4.86 & 0.925 & 4.91 & 4.91 \\
5 & 7.54 & 7.38 & 6.65 & 6.64 & 2.19 & 11.8 & 12.0 \\
6 & 11.4 & 10.9 & 8.96 & 8.92 & 4.19 & 21.4 & 21.7 \\
7 & 18.0 & 16.7 & 12.1 & 12.0 & 7.60 & 32.7 & 33.6 \\
8$^\dagger$ & 29.9 & 26.4 & 16.7 & 16.3 & 11.9 & 44.3 & 45.7 \\
9$^\dagger$ & 51.9 & 43.2 & 22.9 & 22.2 & 16.8 & 55.9 & 57.2 \\
\bottomrule
\end{tabular}
}
\caption{The three optima at $c = 5$, $p_e = 0.5$, $p_s = 0.8$ and their gains over \asap. Most of the improvement of the optimum is captured by the optimal forced-swap policy, which is nearly optimal in this parameter cell. $\Vstar$ is exact at $N = 4$, enclosed by rational bounds at $N = 5$ to $7$, and computed in double precision at $N = 8$ and $9$ (Appendix~\ref{app:exact}). $N^\dagger$: solved on a larger machine.}
\label{tab:12.levers}
\end{table}
~
The voluntary discards are expected to lower the delivery age, in analogy to fixed cutoffs $c$ that ensure end-to-end links express non-separable states. 
What is not obvious is that discarding also lowers the expected delivery time, which Haldar et al.\ observed for learned policies~\cite{haldar2024fast}. 
We interpret this as follows: old links block a channel that can be used to generate a fresh one, and at the same time risk adding a large age to a young link (upon swapping), resulting in a link that will reach the cutoff before delivery (see Appendix~\ref{app:exact} for an example).

\subsection{Unrestricted optimum advantage}
~
\begin{figure}[t]
\centering
\includegraphics[width=\linewidth]{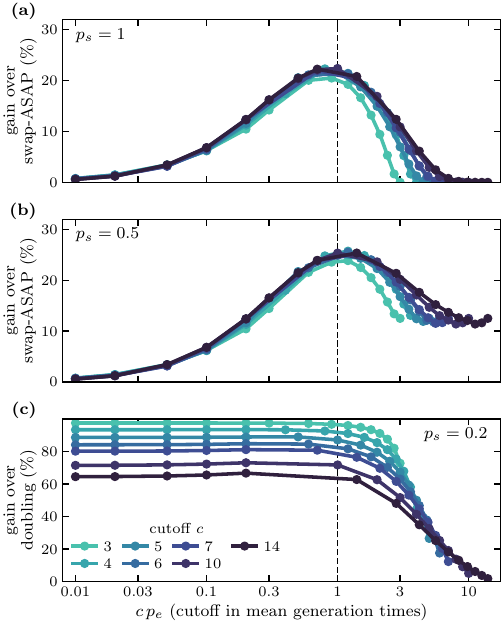}
\caption{The percentage gain of the optimum over \asap at $N = 5$. $\mathrm{Gain}=100\,(V_{\text{\asap}} - \Vstar)/V_{\text{\asap}}$, against $c\,p_e$. For \textbf{(a)} deterministic ($p_s = 1$) and \textbf{(b)} probabilistic ($p_s = 0.5$) swaps. Panel \textbf{(c)} shows the gain of the optimum over the doubling protocol, $100\,(\E[T]_{\text{dbl}} - \Vstar)/\E[T]_{\text{dbl}}$, at $p_s = 0.2$. Each line is one cutoff ($c = 3$--$7$, $10$, $14$), with $p_e = 0.1, 0.2, \ldots, 1$ and at $c\,p_e = 0.01$, $0.02$, $0.05$, $0.1$ and $0.2$. In (a) and (b) the lines for $c = 10$ and $14$ also include $c\,p_e = 0.3$, $0.5$ and $0.7$. The dashed line marks a cutoff of one mean generation time ($c\,p_e = 1$). Every curve in (a) and (b) peaks between $c\,p_e = \res[1]{ch08.param_map.gain_peak_x_min}$ and $\res[1]{ch08.param_map.gain_peak_x_max}$, for both $p_s$. Below $c\,p_e \approx 0.2$ the gain falls towards zero, and below about $0.1$ the curves nearly coincide. Notice that when swaps are probabilistic \textbf{(b)}, the gain stays above zero at large $c\,p_e$ because optimal swap scheduling differs from \asap there. Doubling swaps node $1$ or $3$ only when both of its links are elementary and node $2$ only when it holds $(0,2)$ and $(2,4)$, all while never discarding. In \textbf{(c)} the gain falls at large $c\,p_e$ but stays positive: at $c = 3$ and $p_e = 1$ the optimum still gains $\res[0]{ch08.param_map.dbl.ps02.end_pct.0}\%$ over doubling. However, doubling becomes highly suboptimal when $c\,p_e$ is small: it is much slower than the optimum there. This is because links need to be held in memory for large amounts of time and they expire before the swap reaches their level. Appendix~\ref{app:exact} repeats panels (a) and (b) at $N = 6$, $7$ and $8$.}
\label{fig:8.gain-map}
\end{figure}
~
To show the relative performance across a wide range of parameters, in Fig.~\ref{fig:8.gain-map} we plot the gain of $\Vstar$ over \asap in panels (a) and (b), and over the doubling protocol in panel (c). 

We interpret the peak, where each segment makes just about one link per cutoff time, as follows. 
An existing link ties up its memories, and no new link can be generated on them until it either expires, is swapped or is discarded. 
Thus, a discard trades an aged link for the chance of a new one. 
This is beneficial only when the new link is more likely to replace the old one before the rest of the links expire. 
This depends on the probability that a segment makes a link within one cutoff, 
\begin{equation}
    q = 1 - (1 - p_e)^{c} \approx 1 - e^{-c\,p_e}.
\end{equation}
At $c\,p_e \ll 1$, $q$ is small: a fresh link rarely arrives in time before the rest of the network decoheres, and discarding is not worth it there. When $c\,p_e \gg 1$, $q$ is close to one, and links are joined while young and rarely expire. 
Thus, there is little to gain from discarding there as well.
In between, both $q$ and $1-q$ are of order one. 
An existing link may well expire, and a fresh one may well arrive in time, so the outcome of a discard is uncertain and the choice is most influential at this point. 
On the studied hardware at $N = 5$, the gain peaks between $c\,p_e = \res[1]{ch08.param_map.gain_peak_x_min}$ and $\res[1]{ch08.param_map.gain_peak_x_max}$ for both $p_s$.

\subsection{Restricted optima advantage}
\begin{figure*}[t]
\centering
\includegraphics[width=.99\textwidth]{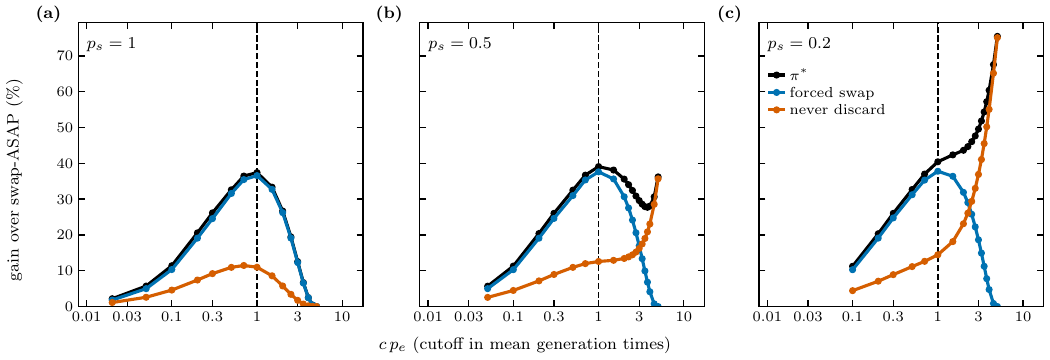}
\captionof{figure}{The gain over \asap of the optimal policy $\pi^* \in \Pi_\mathrm{sd}$ (black), the forced-swap optimum $\pi^*_\mathrm{fs}$ (blue), and the never-discard optimum $\pi^*_\mathrm{nd}$ (vermilion), against $c\,p_e$ (log scale), for $N = \res{derived.fig41_main_N}$ and $c = \res{derived.fig41_c}$ in all panels. Panels show \textbf{(a)} $p_s = \res[0]{derived.fig41_ps_det}$, \textbf{(b)} $p_s = \res[1]{derived.fig41_ps_prob}$ and \textbf{(c)} $p_s = \res[1]{derived.fig41_ps_low}$. The dashed line marks $c\,p_e = 1$. See Fig.~\ref{fig:gain-split-sizes}(a) for $N = \res{derived.fig41_N7}$ and $\res{derived.fig41_N8}$ and Fig.~\ref{fig:gain-split-sizes}(b) in Appendix~\ref{app:exact} for each policy's slowdown relative to $\pi^*$.}
\label{fig:gain-split-main}
\end{figure*}
In order to examine the origins of the gain, in Fig.~\ref{fig:gain-split-main} we split it between the two control levers using the restricted optima of Eq.~\eqref{eq:opt_ordering}: the forced-swap optimum $\pi^*_\mathrm{fs}$, which can only discard, and the never-discard optimum $\pi^*_\mathrm{nd}$, which can only decline swaps (Definitions~\ref{def:fs} and~\ref{def:nd}). 
Discarding carries the gain near the peak. At $c\,p_e = 1$, $\pi^*_\mathrm{fs}$ keeps $98\%$ of the optimum's gain with $p_s = 1$ and $96\%$ with $p_s = 0.5$, and it is nearly optimal whenever $c\,p_e \le 1$. 
With unreliable swaps, the never-discard optimum is faster only at the high-$p_e$ end (see also Fig.~\ref{fig:gain-split-sizes}(a) in Appendix~\ref{app:exact} for $N = 6$, $7$ and $8$ at $c = 5$). 
When swaps are deterministic, the forced-swap optimum is nearly optimal at every sampled $p_e$. 
The never-discard optimum can only gain up to half of the advantage of the optimum over \asap and is therefore suboptimal. 
Thus, when swaps are deterministic, the optimal policy approximately reduces to just optimal discarding. 
With probabilistic swaps, the forced-swap optimum is nearly optimal for $c\,p_e \le 1$ ($p_e \le 0.2$ at $c = 5$), at most $\res[2]{derived.fs_gap_low_ub_pct}\%$ slower than $\Vstar$. 
The never-discard optimum is nearly optimal when $p_e = 1$, where it is at most $\res[1]{derived.fig41_slow_nd_pe1_prob_max_pct}\%$ slower than $\Vstar$. The never-discard optimum, whose only agency is to decline a swap, also gains most at intermediate $c\,p_e$, peaking around $c\,p_e = 0.7$, but by at most $11.5\%$ over \asap when swaps are deterministic. With $p_s = 0.5$ the never-discard optimum's gain plateaus rather than falling, and it climbs for large $c\,p_e$. It rises to $12.6\%$ at $c\,p_e = 1$ and then slowly to $16.2\%$ at $c\,p_e = 3$. Afterwards, it climbs steeply only towards $p_e = 1$, where its $35.7\%$ is close to the optimum's $36.2\%$, therefore accounting for most of the optimum's gain.

The same holds across the $(c, p_e)$ plane at $N = 5$ (Fig.~\ref{fig:8.param-map} in Appendix~\ref{app:exact}). 
Forcing every swap costs at most $\res[2]{ch08.param_map.ps07.max_cost_pct}\%$ at $p_s = 1$ and $0.7$, but up to $\res[0]{ch08.param_map.prob.max_cost_pct}\%$ at $p_s = 0.5$ and $\res[0]{ch08.param_map.low_ps.max_cost_pct}\%$ at $p_s = 0.1$, so the ability to decline a swap gains its value between $p_s = 0.7$ and $0.5$. 
Never discarding costs up to $\res[0]{ch08.param_map.det.max_nd_cost_pct}\%$ and $\res[0]{ch08.param_map.prob.max_nd_cost_pct}\%$ at $p_s = 1$ and $0.5$, and up to $\res[0]{ch08.param_map.low_ps.max_nd_cost_pct}\%$ at $p_s = 0.1$, so discarding keeps its value even where swap scheduling matters most.

\begin{figure*}[!t]
\centering
\includegraphics[width=0.9\linewidth]{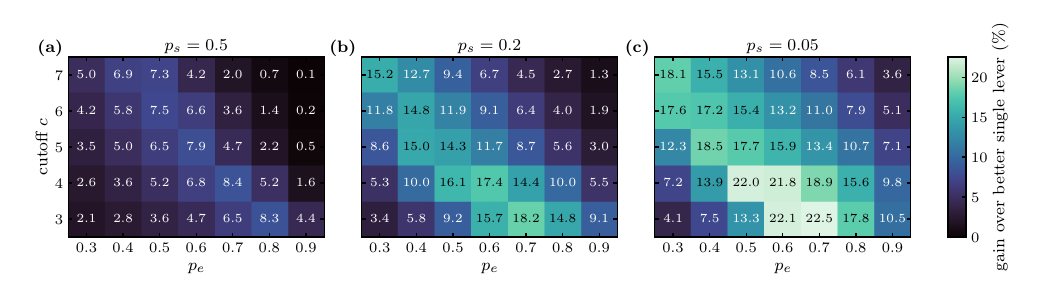}
\caption{Percent of the better single-lever policy's delivery time saved by using both levers, $100\,(1-\Vstar/\min(\Vnd,\Vfs))$. The panels show $N = 5$ over $p_e$ and $c$ for \textbf{(a)} $p_s = 0.5$, \textbf{(b)} $p_s = 0.2$ and \textbf{(c)} $p_s = 0.05$ on a shared color scale. As $p_s$ becomes smaller, the advantage of using both control levers increases across all parameter cells. An intermediate band emerges as $p_s$ becomes smaller where no single-lever optimum is within $5\%$ of the unrestricted optimum. Optimization over both control levers is needed there to achieve optimal hardware utilization.}
\label{fig:12.lever-map}
\end{figure*}

At $c = 5$, the optima cross between $c\,p_e = \res[1]{derived.cross41_n6_ps05_lo}$ and $\res[1]{derived.cross41_n8_ps05_hi}$ at $p_s = 0.5$, and between $c\,p_e = \res[2]{derived.cross41_n6_ps02_lo}$ and $\res[1]{derived.cross41_n8_ps02_hi}$ at $p_s = 0.2$. Around this crossing, both restricted optima are more than $\varepsilon$ slower than $\Vstar$ and thus swaps and discards need to be jointly optimized as shown in Fig.~\ref{fig:12.lever-map}. The crossing shifts with $c$ and $p_s$ (Appendix~\ref{app:exact}).
~
~
\paragraph{Delivered age.}
In many applications, the delivered age is just as important as the delivery time, or even more so. We also calculate the expected delivered age in Appendix~\ref{app:spread-age} to answer whether a decrease in expected delivery time compared to \asap stems from a sacrifice in expected delivered age. We find that the links delivered by the never-discard optimum are on average
$\res[1]{delivered_age.nd_older_lo}$--$\res[1]{delivered_age.nd_older_hi}$ rounds older than those delivered by \asap at $N = \res{delivered_age.N}$ and $c = \res{delivered_age.c}$. The optimal policy does the same. In contrast, the forced-swap optimum changes the delivered age by at most $\res[1]{delivered_age.fs_younger_max}$ rounds. 
Declining swaps therefore results in faster delivery by sacrificing delivered link age. 
The forced-swap optimum, on the other hand, does not: apart from delivering faster than \asap, it also delivers links of similar or smaller age.

Appendix~\ref{app:exact} gives more details about the methods used as well as more supporting experiments. Appendix~\ref{app:distances} defines decision disagreement with $\pi^*$ and gives an example.

\section{Discussion}\label{sec:discussion}

Our research highlights the role of discarding existing entanglement links in small homogeneous quantum repeater networks, and its interplay with the ability to decline swaps. 
Rather counterintuitively, more links are not better, even when their age is below the cutoff. 
Our main contribution is separating the hardware regimes in which each of the two control mechanisms, voluntary discarding and declining swaps, is valuable. 
When the cutoff is at most one mean generation time ($c\,p_e \le 1$), discarding carries most of the improvement over \asap: the forced-swap optimum is within $\varepsilon = \res[0]{derived.near_opt_eps_pct}\%$ of $\Vstar$ at every sampled point.
The forced-swap optimum falls more than $\varepsilon$ behind only with unreliable swaps and $c\,p_e > 1$, and at $p_e = 1$ swap scheduling carries most of the improvement. 
Between the two regimes, at $c\,p_e = \res[1]{derived.cross_band_cpe_lo}$--$\res[1]{derived.cross_band_cpe_hi}$, both restricted optima are more than $\varepsilon$ slower than $\Vstar$ in most cases, so swaps and discards must be controlled together to reach the optimal delivery time. 
A shorter uniform cutoff does not recover the gain: at $N = 5$, giving \asap the best cutoff $c' \le c$ leaves the gain of Fig.~\ref{fig:8.gain-map}(a,b) unchanged at every sampled point with $p_s = 0.5$ and below $c\,p_e = \res[1]{derived.tuned_asap_help_cpe_min}$ with $p_s = 1$ while speeding up \asap by at most $\res[1]{derived.tuned_asap_max_speedup_pct}\%$ beyond it. 
The gain therefore cannot be explained by simple cutoff optimization. 
The gain in delivery speed arising from swap scheduling comes with a tradeoff of delivering older links.
The never-discard optimum delivers links up to $\res[1]{delivered_age.nd_older_hi}$ rounds older than \asap at $c = \res{delivered_age.c}$. In contrast, the forced-swap optimum leaves the delivered age nearly unchanged (Appendix~\ref{app:age}). While the cutoff sets a floor on the delivered fidelity, no policy here trades delivery time against fidelity, for example by minimizing $\E[T]$ under a constraint on the mean delivered fidelity.

\subsection{Limitations}
Our work comes with several limitations. 
Our model idealizes both the hardware and the controller. 
Generated links are perfect Bell pairs, Bell measurements are noiseless, and memory decay is Markovian. 
Under the uniform Pauli noise on Werner states, a link's fidelity then depends only on its age. 
All swaps of a round happen in one joint phase simultaneously, and the chain is homogeneous, with one $p_e$, one $p_s$ and one cutoff $c$ for every repeater. 
We solve chains of $N = 4$ to $9$ nodes, and the controller has global, instantaneous knowledge of the chain state (Sec.~\ref{sec:model}). 
This scope is deliberately narrow to isolate the effects of each control mechanism, but leaves unclear how this behavior changes when more involved noise models are used or when a repeater is allowed to hold more than two qubits. 
One would expect the gain of discarding to be lessened in the latter case due to the memories not being completely halted by one old link. 
Still, the spread of noise induced by an old link would be of relevance in the multi-qubit case, where it could be avoided by discarding the link, or combated with quantum error correction or entanglement distillation. 
Consequently, these findings apply only to small instances of such networks. 
Each added node multiplies the number of pre-generation states by $\res[1]{derived.closure_growth_lo}$ to $\res[1]{derived.closure_growth_hi}$, and from $N = 8$ to $9$ the peak memory grew by a factor of $\res[1]{derived.vstar_mem_growth_n9}$ (Table~\ref{tab:8.closure}). How these effects scale to larger systems can therefore only be extrapolated.

Several extensions are left out. In the nitrogen-vacancy model of Rozp{\k{e}}dek et al.~\cite{rozpedek2019near}, generated links have a fidelity below one. 
Because ages add under swapping (Werner parameters multiply), such a link could enter the model at a positive initial age $M_0 = -\tau_\mathrm{c}\ln\lambda_0$, rounded to a whole number of rounds, for an initial Werner parameter $\lambda_0$.
In the same nitrogen-vacancy hardware, each generation attempt at a node dephases the link already stored in that node's other memory~\cite{kalb2018dephasing}.
A stored link would then decay faster while the neighboring edges attempt generation, so its fidelity would depend on more than its age, and the state would also have to record those attempts. We do not model this either.

Lastly, the effect of classical communication delays has not been taken into account here. 
Classical communication can be a substantial bottleneck in such systems~\cite{JanLi24,haldar2025reducing}.
With the round dynamics, the admissible actions, the delivery criterion and the time accounting held fixed, a delay can only restrict what the policy knows, so $\Vstar$ stays a lower bound on $\E[T]$ (Appendix~\ref{app:exact}).

\begin{acknowledgments}
This publication is part of the project \textrm{`Formal games for solving hard quantum control problems'} with file number VI.Vidi.243.141 of the research programme Vidi ENW, which is (partly) financed by the Dutch Research Council (NWO) under the grant \href{https://doi.org/10.61686/DPSYN30133}{https://doi.org/10.61686/DPSYN30133}.
This work was performed using the compute resources from the Academic Leiden Interdisciplinary Cluster Environment (ALICE) provided by Leiden University. Generative AI (Claude Opus 5 and 5.5) was used in the role of a research assistant: brainstorming, writing code for the numerical experiments and polishing the draft. The results were verified by both automated verification and manual inspection by the authors.
\end{acknowledgments}

\section*{Code availability}

The code and data behind the results of this paper are available from the authors upon reasonable request.

\bibliography{refs}
\appendix
\onecolumngrid  
\section{Werner states, memory noise and summed ages}\label{app:noise}

This appendix gives the details of the physical noise model. Consider the pure density matrix of the maximally entangled Bell state $\Phi = \ket{\Phi^+}\!\bra{\Phi^+}$, so that the Werner state of Eq.~\eqref{eq:Werner} is $\rho(\lambda) = \lambda\,\Phi + (1 - \lambda)\,\mathbb{I}_4/4$. Let every generated link be in a perfect Bell state, $\lambda = 1$.

\begin{lemma}[Memory noise]\label{lem:noise}
Let each stored qubit undergo, in every round, the uniform Pauli channel
$\mathcal{D}_p(\sigma) = (1 - p)\,\sigma + p\,(\operatorname{tr}\sigma)\,\mathbb{I}_2/2$. A link in $\rho(\lambda)$ whose two
qubits are both stored is in the state $\rho\big((1 - p)^2 \lambda\big)$ one round later, so a link of age $M$ has
$\lambda = e^{-M/\tau_\mathrm{c}}$ with $\tau_\mathrm{c} = -1/[2\ln(1 - p)]$.
\end{lemma}
\begin{proof}
On one qubit, $(\mathcal{D}_p \otimes \mathrm{id})(\Phi) = (1 - p)\,\Phi + p\,(\mathbb{I}_2/2) \otimes \operatorname{tr}_1 \Phi
= (1 - p)\,\Phi + p\,\mathbb{I}_4/4$, since $\operatorname{tr}_1 \Phi = \mathbb{I}_2/2$, and the channel leaves
$\mathbb{I}_4/4$ unchanged. By linearity it maps $\rho(\lambda)\mapsto\rho\big((1 - p)\lambda\big)$, and the channel on the other qubit contributes a second factor $1 - p$.
\end{proof}

\begin{lemma}[Swapping]\label{lem:swap}
A Bell measurement on the qubits $B$ and $B'$ of $\rho_{AB}(\lambda_1) \otimes \rho_{B'C}(\lambda_2)$, followed by the Pauli
correction on $C$ for its outcome, leaves $AC$ in the state $\rho(\lambda_1 \lambda_2)$, whatever the outcome of the measurement.
\end{lemma}
\begin{proof}
Each Werner state is a classical mixture. With probability $\lambda_i$ the pair is in $\Phi$, and otherwise it is in
$\mathbb{I}_4/4 = (\mathbb{I}_2/2) \otimes (\mathbb{I}_2/2)$. If both pairs are in $\Phi$, the corrected swap leaves $AC$ in
$\Phi$~\cite{Event-ready-detectors-1993,swap1998}. Otherwise one pair is a product of maximally mixed qubits, so $A$ or $C$
is maximally mixed and uncorrelated with every other qubit, and the measurement leaves the other end maximally mixed as well.
$AC$ is then in $\mathbb{I}_4/4$. Every outcome has probability $1/4$ in each branch, so conditioning on it keeps the weights,
and $AC$ is in $\lambda_1\lambda_2\,\Phi + (1 - \lambda_1\lambda_2)\,\mathbb{I}_4/4$.
\end{proof}

With $\lambda = e^{-M/\tau_\mathrm{c}}$, a swap of links of ages $M_1$ and $M_2$ gives
$e^{-M_1/\tau_\mathrm{c}} e^{-M_2/\tau_\mathrm{c}} = e^{-(M_1 + M_2)/\tau_\mathrm{c}}$: the fused link behaves as a link of age $M_1 + M_2$, which is the summed-age rule used in~\cite{haldar2024fast, JanLi24}. Its fidelity is $F(M) = (1 + 3e^{-M/\tau_\mathrm{c}})/4$. A Werner state is entangled exactly when $\lambda > 1/3$, that is, $F > 1/2$~\cite{werner1989}. With the cutoff equal to the coherence time, $c = \tau_\mathrm{c}$, every link the chain holds has age at most $c - 1$, so $\lambda \ge e^{-(c - 1)/c} > e^{-1} > 1/3$, ensuring that every stored link is entangled. Swaps at adjacent nodes act jointly, on the links between them. If $r$ swaps are attempted on connected nodes, they succeed with probability $p_s^r$. Their links are then joined into one longer link $(i, j; M)$, where $i$ and $j$ are its outermost nodes and $M$ is the sum of the ages of its links. If \emph{any of them} fails, all of their links are lost.  
A joined link with $M \ge c$ is dropped. See Fig.~\ref{fig:5.physics} for a schematic representation of each operation.

\section{Exact solution}\label{app:exact}
This appendix gives the details of Sec.~\ref{sec:methods}: the equations for each phase of operation, the exact solve, the restricted optima and certificates of optimality.
\subsection{Kernels and phase equations}
We write each round as a kernel, 
\begin{equation}\label{eq:kernels}
  s \xrightarrow{\ G(x \mid s)\ } x \xrightarrow{\ S_u(y \mid x)\ } y
    \xrightarrow{\ D_d\ } D_d(y) \xrightarrow{\ \text{age}\ } s' ,
\end{equation}
where the generation kernel $G(x|s)$ is the probability of transitioning from state $s$ to state $x$, the swap kernel $S_u(y|x)$ 
the probability of transitioning to state $y$ from state $x$ for some choice of swaps $u$ and the discard kernel $D_d$ the probability 
of transitioning to state $D_d(y)$ for some choice of discards $d$. Here, $G(x \mid s) = p_e^{f}(1 - p_e)^{n_\mathrm{f} - f}$ when $x$ adds $f$ links 
to the $n_\mathrm{f}$ free ports of $s$ and $S_u(y \mid x)$ sums $p_s^{k}(1-p_s)^{|u|-k}$ over the patterns of $k$ successful measurements that produce $y$ (or delivery).
 $D_d$ removes the links owned by $d$ and ``age'' adds one to every age and removes links that reach $c$.
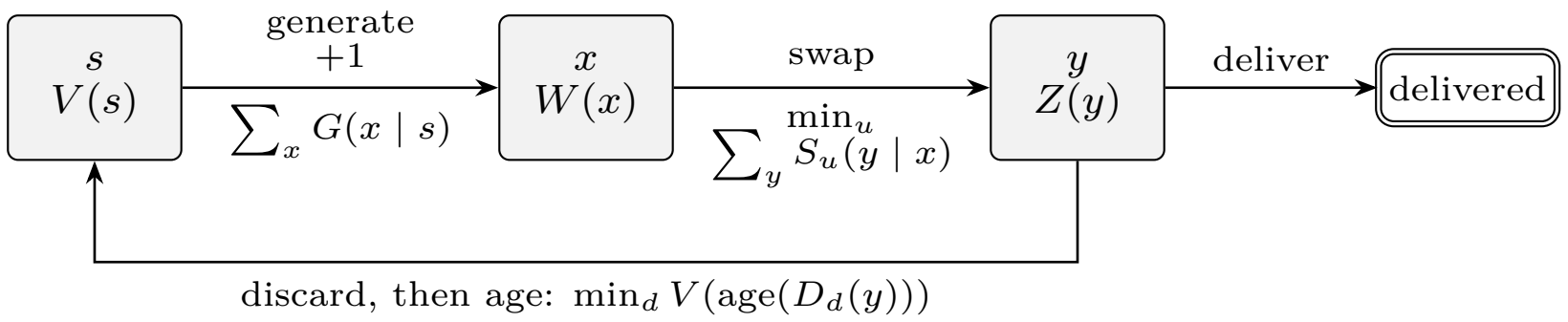
\begin{figure}[!htb]
\centering
\begin{tikzpicture}[x=1mm,y=1mm]
  \tikzset{pbox/.style={phasebox,draw,minimum width=12mm,minimum height=10mm,align=center,font=\footnotesize}}
  \node[pbox,fill=phaseS] (S) at (0,0) {$s$\\[-0.3ex]$V(s)$};
  \node[pbox,fill=phaseX] (X) at (34,0) {$x$\\[-0.3ex]$W(x)$};
  \node[pbox,fill=phaseY] (Y) at (68,0) {$y$\\[-0.3ex]$Z(y)$};
  \node[absorbing,font=\scriptsize,minimum height=5mm,minimum width=8mm] (D) at (95,0) {delivered};

  \draw[phasestep] (S) -- node[above,font=\scriptsize,align=center] {generate\\[-0.4ex]$+1$}
                     node[below,font=\scriptsize] {$\sum_x G(x \mid s)$} (X);
  \draw[phasestep] (X) -- node[above,font=\scriptsize] {swap}
                     node[below,font=\scriptsize,align=center] {$\min_{u}$\\[-0.3ex]$\sum_y S_u(y \mid x)$} (Y);
  \draw[phasestep] (Y) -- node[above,font=\scriptsize] {deliver} (D);
  \draw[phasestep] (Y.south) -- ++(0,-7) -| node[pos=0.25,below,font=\scriptsize,align=center]
        {discard, then age: $\min_{d} V(\operatorname{age}(D_d(y)))$} (S.south);
\end{tikzpicture}
\caption{A round as three distinct phases, each valued from the next. $V$: sums over the generation outcomes and counts the round, $W$: minimizes over the swap sets  $u \subseteq \mathcal{L}(x)$ and averages over their outcomes, $Z$: minimizes over the discard sets $d \subseteq O(y)$. Aging then returns to a pre-generation state. 
A post-swap state $y$ holding a link $(0, N - 1)$ is an absorbing state and therefore leaves the loop. All three of $V, W, Z$ are distinct value functions, one for each type of state.}
\label{fig:8.phases}
\end{figure}
With phase-labeled states (see Eq.~\eqref{eq:kernels} and Fig.~\ref{fig:8.phases}), Bellman's equation splits  into three coupled equations, one per phase:
\begin{align}
  V(s) &= \sum_x G(x \mid s)\,\big[1 + W(x)\big], \label{eq:bellman-phases}\\
  W(x) &= \min_{u \subseteq \mathcal{L}(x)} \sum_{y} S_u(y \mid x)\, Z(y), \nonumber\\
  Z(y) &= \min_{d \subseteq O(y)} V\big(\operatorname{age}(D_d(y))\big). \nonumber
\end{align}
Each line follows one kernel of Eq.~\eqref{eq:kernels}: $V$ averages over $G$ and counts the round, $W$
chooses $u$ and averages over $S_u$, and $Z$ chooses $d$ before aging. In operations-research terms~\cite{powell2011approximate}, $x$ and $y$ are pre-decision states, and $s$, which the discards and aging reach from $y$ with no chance step, is the post-decision state of the discard choice. The sum over $y$ omits the delivery. Only $S_u$ and $D_d$ depend on the policy of Definition~\ref{def:policy}. Fixing $\pi$ fixes $S_{u}$ and $D_{d}$ in Eq.~\eqref{eq:kernels}, so the round becomes a Markov chain on the pre-generation states, absorbed at delivery.
\subsection{Policy evaluation}
Composing the kernels of Eq.~\eqref{eq:kernels} along one round gives the transition probabilities between pre-generation states,
\begin{equation}\label{eq:compose}
  P_\pi(s, s') = \sum_x G(x \mid s) \sum_y S_{u(x)}(y \mid x)
  \cdot \big[\operatorname{age}(D_{d(y)}(y)) = s'\big].
\end{equation}
The probability of delivering in the round is given by $b_\pi(s) = \sum_x G(x \mid s)\, S_{u(x)}(\star \mid x)$, and the expected delivered age collected in the round is $\bar g_\pi(s)$, defined in the same way with each delivering outcome weighted by its age. In matrix form, $P_\pi = G\, S_u\, D_d$: a transition matrix from pre-generation to post-generation states ($s\rightarrow x$), one from post-generation to post-swap  states $x\rightarrow y$ (one row per state, the row of the chosen $u$), and a $0/1$ matrix sending each post-swap state to its successor. Only the middle and last factors depend on the policy. A linear solve, $(I - P_\pi)t = \one$, gives the mean delivery time from every state, and  $(I - P_\pi)a_\pi = \bar g_\pi$ the mean delivered age. 

To evaluate a policy we start from the empty state and follow the policy's actions, keeping only the states it reaches. This is much smaller than the all-action closure, which finds every state a policy can reach and picks the row corresponding to the desired policy. At $N=6$ and cutoff $c=5$, for example, the all-action closure contains $n_6=6575$ states while \asap reaches only $463$ of them. At sizes where the closure cannot fit in memory, we evaluate the policies with this option. A Monte Carlo simulation also checks this evaluation. It draws every generation and swap outcome as a separate coin, but it shares the deterministic swap and aging rules with the solver. With $20{,}000$ episodes per policy at $c = 5$, $p_e = 1/2$ and $p_s = 4/5$, it gives $\res[2]{ch06.mc.asap_n6.mean} \pm \res[2]{ch06.mc.asap_n6.se}$ rounds for \asap at $N = 6$, against $\res[2]{ch06.mc.asap_n6.exact}$ from the direct solve. For a policy at $N = 4$ that declines a swap when the ages of its two links differ by two or more, it gives $\res[2]{ch06.mc.balanced_n4.mean} \pm \res[2]{ch06.mc.balanced_n4.se}$ rounds, against $\res[2]{ch06.mc.balanced_n4.exact}$. Both estimates lie within two standard errors of the direct solves.
\paragraph{The phase equations.}
In Eq.~\eqref{eq:bellman-phases}, we sum over all non-delivering outcomes $y$, since delivery counts as $+1$ and then ends the episode, contributing nothing in later rounds. $V, W, Z$ are the optimal expected number of rounds from a pre-generation, post-generation or post-swap state respectively. They are three pieces of a unified value function; here we separate them by phase. The minimum in $W$ runs over all subsets of the nodes that may jointly swap since swaps at adjacent nodes are coupled (a connected chain produces a link only if every attempted swap succeeds). The minimum in $Z$ runs over all subsets of link owners (each node owns its right link).
\paragraph{Deciding after a chance outcome.}
Choosing an action after a chance outcome $\omega$ can never be worse than committing to it beforehand. Let $f(a,\omega)$ be the expected future cost of action $a$ given $\omega$; then $\min_a f(a,\omega)\le f(a',\omega)$ for every $a'$. Taking expectation values: $\E_\omega\big[\min_a f(a, \omega)\big] \le \min_a \E_\omega\big[f(a, \omega)\big]$. Since $u$ knows the outcome $x$ and $d$ knows the outcome $y$, any policy that sets those decisions beforehand thus can never be faster. Swapping and discarding are local operations, but they require information from the rest of the chain since $u$ depends on the whole post-generation state $x$ and $d$ on the whole post-swap state $y$ (Definition~\ref{def:policy}). To know $x$ and $y$, a node needs the generation and swap outcomes at remote nodes, and these arrive by classical communication that is bound by the speed of light. Our model takes this communication to be instantaneous. If one holds fixed the round dynamics, the admissible actions, the delivery criterion and the time accounting, a delay only makes the decisions use older information. A policy that decides on older states is therefore a history-dependent policy of this model, and no such policy can have a smaller $\E[T]$ than $\Vstar$~\cite{bertsekas1991ssp,puterman1994mdp}.
\paragraph{The unrestricted optimum.}
Substituting $W$ and $Z$ into $V$ in Eq.~\eqref{eq:bellman-phases} gives one equation $V = \mathcal{T}V$ on just the pre-generation states. This is what we iterate to find the optimal value $V^*$.
\begin{equation}\label{eq:T}
  (\mathcal{T}V)(s) = \sum_x G(x \mid s)\Big[1 + \min_{u \subseteq \mathcal{L}(x)} \sum_y S_u(y \mid x)
  \cdot \min_{d \subseteq O(y)} V\big(\operatorname{age}(D_d(y))\big)\Big].
\end{equation}
Note that $W$ and $Z$ just name the two inner minima without adding extra unknowns. Following Eq.~\eqref{eq:T}, the optimal policy picks a minimizer at each $x$ and $y$. Every round in the system costs one unit of time. Thus, the expected delivery time $\E[T]$ is the expected cost to absorption, making the repeater chain MDP a stochastic shortest-path problem~\cite{bertsekas1991ssp,puterman1994mdp}. A policy is said to be \emph{proper} if it delivers with probability one from every state. We write $\Pi_\mathrm{sd}$ for the set of all stationary deterministic policies, and $\mathcal{T}_\pi$ for the map $\mathcal{T}$ with the minima replaced by the actions of $\pi$, such that $\mathcal{T}_\pi V = \one + P_\pi V$. The following theorem applies:
\begin{theorem}[Bellman's equation~\cite{bertsekas1991ssp}]\label{thm:bellman}
If some policy in $\Pi_\mathrm{sd}$ is proper and every improper policy has infinite expected cost from some state, then $\Vstar$ is the unique solution of Eq.~\eqref{eq:bellman-phases}, and a policy that picks a minimizer at every $x$ and every $y$ is optimal from every state.
\end{theorem}
\paragraph{Iteration.}
Both conditions hold here: every round costs one step, and \asap is proper (see Proper policies below). The results of Sec.~\ref{sec:levers} use three facts: $\Vstar$ is finite and the unique solution of $V = \mathcal{T}V$, value iteration converges to it~\cite{bertsekas1991ssp}, and a policy that picks a minimizer is optimal. Thus, we iterate $V_{k+1} = \mathcal{T}V_k$ from $V_0 = 0$ on the closure until we reach $\max_s |V_{k+1}(s) - V_k(s)| < 10^{-13}$, an absolute tolerance, with a cap of $200{,}000$ sweeps past which the solver stops with an error. From zero the iterates rise monotonically to $\Vstar$~\cite{bertsekas2012dpoc}, so a stopped iteration gives a value but not a proof; this is where a certificate is needed. We then evaluate the greedy policy with one direct sparse LU solve in double precision. The $N = 9$ \asap comparator in Table~\ref{tab:12.levers} uses a fixed-point fallback because its LU factors fill in. From $t_0 = 0$, it iterates $t_{k+1} = \one + P_\pi t_k$ on states reachable from the empty chain. It stops when $\max_s |t_{k+1}(s) - t_k(s)| < \res{derived.asap_fixed_point_rel_tol}\max_s t_{k+1}(s)$. Where value iteration is slow (as is the case in sparse cells), we instead run policy iteration from \asap, solving each policy's linear system directly by sparse LU in double precision. It switches an action only where another lowers the value by more than $\res{derived.audit_pi_tol}\max_s V(s)$, and it stops when no action does so.
\paragraph{Numerical accuracy check.}
We re-solve a stress sample of the cached cells, including sparse cells with large $\E[T]$. The audit uses the stopping rules above, value iteration (VI) in dense cells and policy iteration (PI) in sparse cells. After a final PI pass at relative tolerance $10^{-14}$, it evaluates the Bellman residuals to estimate the bracket of Theorem~\ref{thm:certificate} in floating point. We call the condition that the $\E[T]$ of \asap is at most $\res{derived.audit_guard}$ the guard. For cells within the guard, the relative bracket width is at most $\res{derived.audit_dense_width_ub_tex}$ for dense (VI) cells and $\res{derived.audit_sparse_width_ub_tex}$ for sparse (PI) cells. The audit separately compares the recomputed and cached values within the guard. The largest relative difference in delivery times across the $\res{derived.audit_et_cells}$ cells with cached times is $\res{derived.audit_vi_maxrel}$. In the other $\res{derived.audit_gain_cells}$ cells, the largest difference in cached gains or costs is $\res{derived.audit_gain_maxdiff_pp}$ percentage points. The floating-point bracket is wider in the sampled cell above the guard, so the sweeps of Fig.~\ref{fig:gain-split-main} and Appendix~\ref{app:gain-sizes} omit cells where the $\E[T]$ of \asap exceeds $\res{derived.audit_guard}$.
\paragraph{Proper policies.}
Theorem~\ref{thm:bellman} has two conditions. The first holds because every forced-swap policy is proper. The second condition holds because every round costs one time step; therefore, a policy that fails to deliver with positive probability from some state $s$ has infinite expected cost there. Thus, Theorem~\ref{thm:bellman} guarantees a unique optimal value $\Vstar$, attained by every policy that picks a minimizer (several optimal policies can still tie). This is in general not true for the never-discard family as it can contain policies that never deliver, for example, a policy that always refuses to swap at one of the nodes in the chain. But since every such policy will have infinite cost, Theorem~\ref{thm:bellman} still applies. 
\subsection{Restricted classes and optima}\label{def:class}
A policy class is a set $\Pi \subseteq \Pi_\mathrm{sd}$ and its optimum is $V^*_\Pi = \min_{\pi \in \Pi} V_\pi(\varnothing)$, from the empty chain. These can be ordered:
\begin{theorem}[Bracket]
\label{thm:bracket}
If $\Pi_1 \subseteq \Pi_2 \subseteq \Pi_\mathrm{sd}$, then $V^*_{\Pi_\mathrm{sd}}\le V^*_{\Pi_2} \le V^*_{\Pi_1}.$ For every class $\Pi$ and every $\hat\pi \in \Pi$, $\Vstar(\varnothing) \le V^*_\Pi \le V_{\hat\pi}(\varnothing)$.
\end{theorem}
\begin{proof}[Proof of Theorem~\ref{thm:bracket}]
A minimum over a larger set is no larger. By Theorem~\ref{thm:bellman}, $\Pi_\mathrm{sd}$ contains a policy that is optimal from every state, so $V^*_{\Pi_\mathrm{sd}} = \Vstar(\varnothing)$; and $V^*_\Pi \le V_{\hat\pi}(\varnothing)$ by the definition of a minimum.
\end{proof}
A search over $\Pi$ that returns some policy $\hat\pi$ therefore gives an interval guaranteed to contain $V^*_\Pi$. From the search alone, the cost of the restriction is bounded only by the width of this interval. Consequently, the value iteration above lacks a proof of optimality. The proof comes from a certificate, which turns any candidate vector into two-sided bounds (Theorem~\ref{thm:certificate} below): a lower bound on $\Vstar$ and an upper bound on $V_{\hat\pi}$, which prove $\hat\pi$ is optimal when they coincide. In exact arithmetic it also makes both ends of the bracket rigorous. The certificate holds with the operator of a single-lever class in place of $\mathcal{T}$, so it also bounds $\Vfs$ and $\Vnd$ from below. In exact arithmetic it brackets both restricted optima at the $\res{derived.rcert_total_cells}$ cells behind Fig.~\ref{fig:8.param-map} and the crossing brackets and slowdowns of Sec.~\ref{sec:levers} and Appendix~\ref{app:gain-sizes}. The intervals certify the ordering of the two restricted optima at each sampled crossing endpoint. The plotted values are floating-point estimates checked against these certificates.

In $\res{derived.rcert_plot_outside_count}$ cases the plotted forced-swap estimate lies outside a zero-width rational interval by less than $\res{derived.rcert_plot_excess_ub_tex}$ relative width. The relative width, $(\text{upper} - \text{lower})/\text{lower}$, is at most $\res{derived.rcert_width_max_fs_ub_tex}$ for $\Vfs$ and $\res{derived.rcert_width_max_nd_ub_tex}$ for $\Vnd$. Both maxima fall at the cell with the largest $\E[T]$ ($N = 8$, $c = 5$, $p_e = 3/50$, $p_s = 1/5$), where the accuracy of the double-precision candidate $U$ limits the width. At every other cell the width for $\Vnd$ is at most $\res{derived.rcert_width_max_nd_rest_ub_tex}$. At these cells $\Vstar$ itself is not certified.

We consider the link discard and swapping parts of the policy as two different control levers. Each single-lever class is an MDP of its own, whose Bellman equation follows from Eq.~\eqref{eq:bellman-phases} by removing one choice. \emph{Never-discard}: Forbidding discards replaces the third line in Eq.~\eqref{eq:bellman-phases} by $Z(y) = V(\operatorname{age}(y))$. \textit{Forced swaps}: Forcing swaps replaces the minimum over $u$ by the single option $u = \mathcal{L}(x)$. Both classes contain \asap, which is proper, so Theorem~\ref{thm:bellman} applies to each, and the same value iteration gives $\Vnd$ and $\Vfs$. The never-discard class is the class optimized by I\~nesta et al.~\cite{inesta2023optimal}, here with summed instead of maximal ages. The forced-swap closure is far smaller than the full one, since no node ever holds two links before generation (Definition~\ref{def:forcedswap}), and therefore we can find its optimum for up to $N = 11$.
\subsection{Solving the MDP}
\begin{figure}[h]
\centering
\includegraphics[width=3.0in]{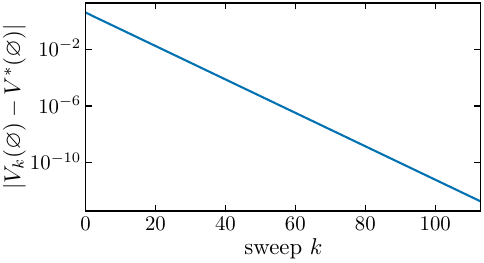}   
\caption{Value iteration at $N = 4$, $c = 5$, $p_e = 1/2$ and $p_s = 4/5$: the error $|V_k(\varnothing) - \Vstar(\varnothing)|$ after
sweep $k$.}
\label{fig:8.vi}
\end{figure}

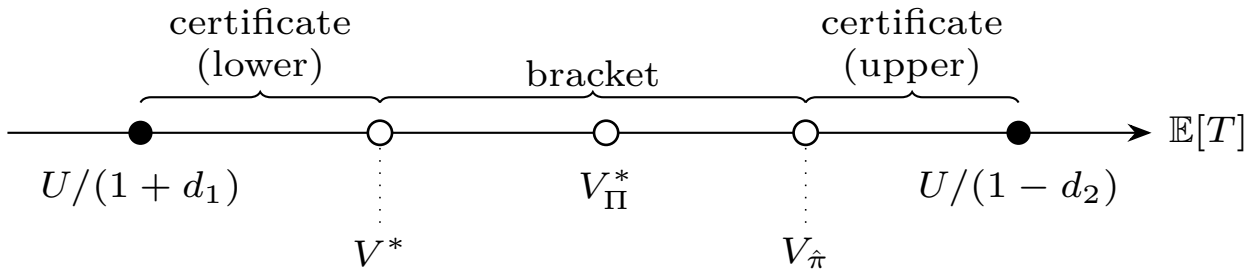
\begin{figure}[!htb]
\centering
\begin{tikzpicture}[x=0.88mm,y=1mm]
  \tikzset{known/.style={circle,fill=black,inner sep=0pt,minimum size=1.6mm},
           unknown/.style={circle,draw,fill=white,inner sep=0pt,minimum size=1.6mm,line width=0.5pt},
           axis/.style={-{Stealth[length=1.6mm]},line width=0.4pt},
           lab/.style={font=\scriptsize,anchor=north,inner sep=1pt},
           drop/.style={line width=0.3pt,dotted},
           span/.style={decorate,decoration={brace,amplitude=2pt},line width=0.4pt},
           spanlab/.style={font=\scriptsize,anchor=south,inner sep=1pt,align=center}}

  \draw[axis] (0,0) -- (86,0) node[right,font=\scriptsize] {$\E[T]$};

  \node[known]   (a) at (10,0) {};
  \node[unknown] (b) at (28,0) {};
  \node[unknown] (c) at (45,0) {};
  \node[unknown] (d) at (60,0) {};
  \node[known]   (e) at (76,0) {};

  \node[lab] at (10,-2) {$U/(1+d_1)$};
  \node[lab] at (45,-2) {$V^*_\Pi$};
  \node[lab] at (76,-2) {$U/(1-d_2)$};
  \draw[drop] (28,-1) -- (28,-6.5); \node[lab] at (28,-6.5) {$\Vstar$};
  \draw[drop] (60,-1) -- (60,-6.5); \node[lab] at (60,-6.5) {$V_{\hat\pi}$};

  \draw[span] (10,2) -- (28,2) node[spanlab,midway,yshift=2pt] {certificate\\(lower)};
  \draw[span] (28,2) -- (60,2) node[spanlab,midway,yshift=2pt] {bracket};
  \draw[span] (60,2) -- (76,2) node[spanlab,midway,yshift=2pt] {certificate\\(upper)};
\end{tikzpicture}
\caption{The certificate and the bracket on the $\E[T]$ axis. Filled dots are computed numbers and open dots are the quantities they enclose. The certificate (Theorem~\ref{thm:certificate}) turns one vector $U$ into a rigorous lower bound on $\Vstar$ and an upper bound on $V_{\hat\pi}$. The bracket (Theorem~\ref{thm:bracket}) encloses the class optimum $V^*_\Pi$ between those two.}
\label{fig:bracket-certificate}
\end{figure}

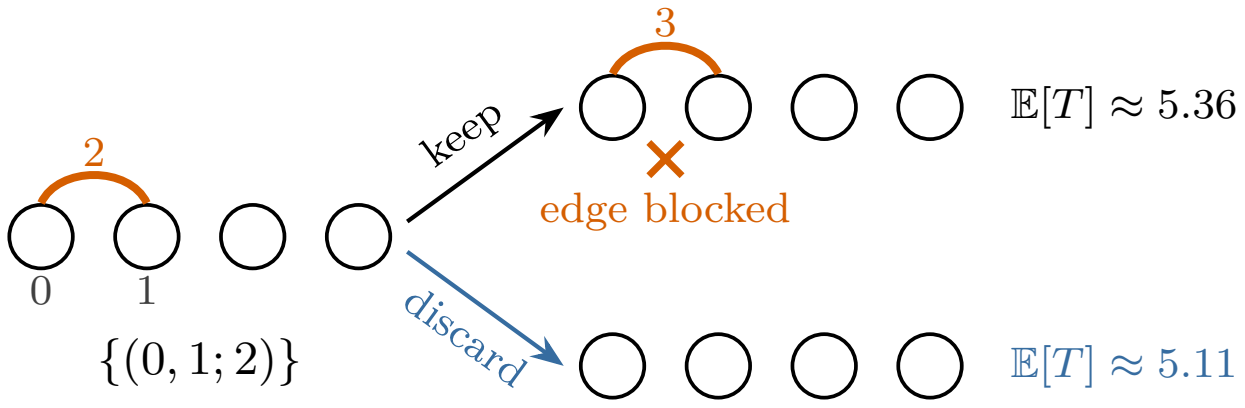
\begin{figure}[tp]
\centering
\begin{tikzpicture}[x=7mm,y=9mm]
  \foreach \i in {0,...,3} {\node[pnode] (s\i) at (\i,0) {};}
  \draw[pold] (s0.north) to[out=65,in=115] node[page] {$2$} (s1.north);
  \node[pnum] at (s0.south) {$0$};
  \node[pnum] at (s1.south) {$1$};
  \node[font=\small,anchor=north] at ($(s1)!0.5!(s2)+(0,-0.62)$) {$\{(0, 1; 2)\}$};
  \foreach \i in {0,...,3} {\node[pnode] (k\i) at (\i+5.4,0.95) {};}
  \draw[pold] (k0.north) to[out=65,in=115] node[page] {$3$} (k1.north);
  \pcut{($(k0)!0.5!(k1)+(0,-0.38)$)}
  \node[font=\footnotesize,anchor=north,text=okvermilion] at ($(k0)!0.5!(k1)+(0,-0.5)$) {edge blocked};
  \node[pnote] at (9.0,0.95) {$\E[T] \approx \res[2]{ch08.pi.lookaheads.2.options.0.V_float}$};
  \foreach \i in {0,...,3} {\node[pnode] (e\i) at (\i+5.4,-0.95) {};}
  \node[pnote,text=makoB] at (9.0,-0.95) {$\E[T] \approx \res[2]{ch08.pi.lookaheads.2.options.1.V_float}$};
  \draw[pstep] ($(s3.east)+(1mm,1mm)$) -- node[above,sloped,font=\footnotesize] {keep} ($(k0.west)+(-1mm,0)$);
  \draw[pstep,makoB] ($(s3.east)+(1mm,-1mm)$) -- node[below,sloped,font=\footnotesize] {discard} ($(e0.west)+(-1mm,0)$);
\end{tikzpicture}
\caption{A link that should be discarded, at $c = 5$, $p_e = 0.5$, $p_s = 0.8$ with $N = 4$ following the \asap policy. From the chain holding one link of age $2$, keeping it (top) blocks the edge it occupies, and the expected delivery time from the next state is $\res[2]{ch08.pi.lookaheads.2.options.0.V_float}$ rounds. Discarding it (bottom) frees the edge, and the expected time reduces to $\res[2]{ch08.pi.lookaheads.2.options.1.V_float}$ rounds. Keeping an old link can hurt delivery.}
\label{fig:old-link}
\end{figure}

\paragraph{The closure.} 
Value and policy iteration need values at every state that some policy can reach, since an improvement step compares actions that lead elsewhere. We build the all-action closure by breadth-first search from the empty chain: from each pre-generation state all generation outcomes, from each post-generation state all subsets $u \subseteq \mathcal{L}(x)$ and their outcomes, and from each post-swap state all subsets $d \subseteq O(y)$ (Table~\ref{tab:8.closure}). A link blocks generation on the edges at its ends, so the distribution of the state has no product form, and the closure is therefore enumerated explicitly. Evaluating a fixed policy, such as \asap or doubling, needs only the states it reaches. These are found by a search that follows its own actions.
\paragraph{Policy iteration at $N = 4$.} 
Starting from \asap, our policy iteration~\cite{howard1960} alternates an exact evaluation, solved over the rationals, with a greedy improvement that changes an action only where another action is better (Table~\ref{tab:8.pi}). The first iteration changes many decisions, most of them at states \asap never visits. After it, swap decisions stay the same, and the later steps tune the age at which links are discarded. The final policy has zero Bellman residual, so it is optimal by Theorem~\ref{thm:bellman}.
\begin{table*}[t]
\centering
\small
\begin{tabular}{lrrrrr}
\toprule
$i$ & $E[T]$ from empty & digits & swap flips & discard flips & states \\
\midrule
0 & 5.111294818875 & 8 & 50 (14) & 178 (24) & 37 \\
1 & 4.999148501362 & 4 & 0 (0) & 63 (7) & 17 \\
2 & 4.860702880695 & 6 & 0 (0) & 26 (2) & 26 \\
3 & 4.860583122138 & 6 & 0 (0) & 0 (0) & 24 \\
\bottomrule
\end{tabular}

\caption{Policy iteration at $N = 4$ in exact arithmetic, starting from \asap. Row $i$ gives the value of policy $i$ from the empty chain, the
number of digits of its denominator as an exact fraction, the swap and discard decisions changed
when improving it (in parentheses, those at states policy $i$ actually visits), and the number of
pre-generation states it visits.}
\label{tab:8.pi}
\end{table*}
\paragraph{Value iteration.}
Figure~\ref{fig:8.vi} shows value iteration solving the same equations in floating point from $V = 0$. After a short transient the error falls geometrically, at the rate of the spectral radius of the optimal policy's transient matrix: once the greedy policy is optimal, it stays optimal and each sweep multiplies the error by that matrix. 
\paragraph{Certificate.}
Let $P_a$ be the matrix of transitions between pre-generation states under the round action $a$, a choice of $u$ at every post-generation state and of $d$ at every post-swap state. Each row sums to one minus the probability of delivery in that round. Then $\mathcal{T}U = \one + \min_a P_a U$ and $\mathcal{T}_\pi U = \one + P_\pi U$.
\begin{theorem}[Certificate]\label{thm:certificate}
Let $U \ge 0$ be a vector on the pre-generation states, $\pi \in \Pi_\mathrm{sd}$, $d_1 = \max_s\,(U - \mathcal{T}U)(s)$ and $d_2 = \max_s\,(\mathcal{T}_\pi U - U)(s)$. If $1 + d_1 > 0$, then $\Vstar \ge U/(1 + d_1)$. If $d_2 < 1$, then $\pi$ is proper and $V_\pi \le U/(1 - d_2)$.
\end{theorem}
\begin{proof}[Proof of Theorem~\ref{thm:certificate}]
Set $\underline{U} = U/(1 + d_1)$. Since $1 + d_1 > 0$ and $\mathcal{T}U \ge U - d_1$, $\mathcal{T}\underline{U} = \one + (\min_a P_a U)/(1 + d_1) = (\mathcal{T}U + d_1)/(1 + d_1) \ge \underline{U}$. For an optimal proper policy $\pi^*$, $\underline{U} \le \mathcal{T}\underline{U} \le \mathcal{T}_{\pi^*} \underline{U}$, and iterating the monotone map $\mathcal{T}_{\pi^*}$ gives $\underline{U} \le \mathcal{T}_{\pi^*}^k \underline{U} \to V_{\pi^*} = \Vstar$. Now set $\overline{U} = U/(1 - d_2) \ge 0$. Since $\mathcal{T}_\pi U \le U + d_2$, $\mathcal{T}_\pi \overline{U} = (\mathcal{T}_\pi U - d_2)/(1 - d_2) \le \overline{U}$, and iterating, $\sum_{n < k} P_\pi^n \one + P_\pi^k \overline{U} = \mathcal{T}_\pi^k \overline{U} \le \overline{U}$. As $\overline{U} \ge 0$, the expected number of rounds of $\pi$ truncated at any $k$ is at most $\overline{U}$, so $\pi$ delivers with probability one (it is proper) and $V_\pi = \lim_k \mathcal{T}_\pi^k \overline{U} \le \overline{U}$.
\end{proof}
At $c = 5$, $p_e = 1/2$ and $p_s = 4/5$, the unrestricted optimum is an exact rational value at $N = 4$. At $N = 5$ to $7$ we take $U$ to be the computed value of the greedy policy, convert it exactly to rationals, and evaluate $d_1$ and $d_2$ in rational arithmetic. The resulting enclosure of $\Vstar(\varnothing)$ has a relative width below $2\times10^{-14}$. At $N = 8$ and $9$ the values use double precision. Table~\ref{tab:8.scaling} gives the time and memory costs as the chain grows. Figure~\ref{fig:bracket-certificate} shows a visual representation of the certificate's bounds and the bracket of Theorem~\ref{thm:bracket} on one axis.
When both $p_e$ and $p_s$ are rational, $\mathcal{T}U$ and $\mathcal{T}_\pi U$ can be computed exactly over the rationals from a floating-point $U$, so both bounds are provable. At $N = 4$ we instead run policy iteration~\cite{howard1960} in exact rational arithmetic from \asap (Table~\ref{tab:8.pi}). It stops at a policy whose Bellman residual is exactly zero, which is optimal by Theorem~\ref{thm:bellman}, so $\Vstar$ is known there as an exact fraction. At $N = 6$ the certificate, evaluated in rational arithmetic, encloses $\Vstar$ in an interval of relative width below $10^{-14}$. The closure grows by a large factor with every added node (Table~\ref{tab:8.closure}). On a larger machine we solve $N = 8$ and $9$, with the certificate evaluated in floating point, which is not a rigorous enclosure. At $N = 5$ and $7$ the same rational certificate encloses $\Vstar$ in intervals of absolute width $\res{certificates.5.width}$ and $\res{certificates.7.width}$.
\begin{table*}[h]
\centering\footnotesize\setlength{\tabcolsep}{3pt}
\begin{tabular}{l!{\vdashsep}rrrrrrr}
\toprule
$N$ & pre-gen. $s$ & post-gen. $x$ & post-swap $y$ & discard options & seconds & peak GB & $V^*$ \\
\midrule
4 & $\res{ch05.closure.4.P}$ & $\res{ch05.closure.4.X}$ & $\res{ch05.closure.4.Y}$ & 1,551 & 0.0 & 0.62 & 4.860583 \\
5 & $\res{ch05.closure.5.P}$ & $\res{ch05.closure.5.X}$ & $\res{ch05.closure.5.Y}$ & 19,471 & 0.1 & 0.62 & 6.636872 \\
6 & $\res{ch05.closure.6.P}$ & $\res{ch05.closure.6.X}$ & $\res{ch05.closure.6.Y}$ & 245,233 & 1.9 & 0.62 & 8.921182 \\
7 & $\res{ch08.scaling.7.P}$ & $\res{ch08.scaling.7.X}$ & $\res{ch08.scaling.7.Y}$ & 3,101,681 & 24.0 & 0.79 & 11.975687 \\
8$^\dagger$ & $\res{large_n.vstar.8.P}$ & $\res{large_n.vstar.8.X}$ & $\res{large_n.vstar.8.Y}$ & 39,371,931 & 488 & 6.3 & 16.262878 \\
9$^\dagger$ & $\res{large_n.vstar.9.P}$ & $\res{large_n.vstar.9.X}$ & $\res{large_n.vstar.9.Y}$ & 501,239,599 & 6668 & 64.7 & 22.234315 \\
\bottomrule
\end{tabular}
\caption{Size of the closure at $c = 5$ (pre-generation states and discard options), time to build it and solve for $\Vstar$, peak memory, and the resulting $\Vstar$. Rows marked $^\dagger$ were computed on a larger machine.}
\label{tab:8.closure}
\label{tab:8.scaling}
\end{table*}
\paragraph{Validation of the model.}
The certificate shows that the solver solved the coded model but does not check the physical model itself. To do so, we momentarily switch our model to match previous literature (max-ages to match I\~nesta et al.~\cite{inesta2023optimal}, no decoherence to match Shchukin, Schmidt and van Loock~\cite{shchukin2019waiting}) and compare with their published results. In the model of I\~nesta et al.~\cite{inesta2023optimal}, which fuses ages by their maximum, has no voluntary discards and checks its cutoff after the swaps, the worked example at $n = 5$, $p = 0.9$, $p_s = 0.5$, $t_{\text{cut}} = 2$ reports $9.35$ rounds for \asap and $8.34$ for a policy that withholds the middle swap when all links are present; our kernels and optimizer give $\res[4]{appC.inesta.pair.asap}$ and $\res[4]{appC.inesta.pair.nested}$. The largest gains of the optimum that they report, $13.2\%$ with probabilistic swaps and $5.25\%$ with deterministic ones, we find as $\res[2]{appC.inesta.max_prob.gain_vs_opt_pct}\%$ and $\res[2]{appC.inesta.max_det.gain_vs_opt_pct}\%$. They studied $p_e \ge 0.3$ and cutoffs  $c\in[2,6]$ at $N = 5$, that is, $c\,p_e \gtrsim 0.6$. With deterministic swaps the optimum's advantage over \asap grew there as $p_e$ and the cutoff decreased. With deterministic swaps, our never-discard optimum's gain likewise grows as $c\,p_e$ decreases, up to its peak near $c\,p_e = 0.7$.
The exact evaluation also reproduces the two closed forms with a cutoff given by Shchukin, Schmidt and van Loock~\cite{shchukin2019waiting} in our model, and the optimal swapping schemes of Shchukin and van Loock~\cite{shchukin2022optimal} in a transcription of their model without a cutoff.
\paragraph{A link that should be discarded.}\label{app:link-disc}
Consider the following scenario. A system at $c = 5$, $p_e = 1/2$, $p_s = 4/5$ with $N = 4$ starts from one of two different post-swap states: the empty state $y_1 = \varnothing$, or a state with a link of age $2$ between nodes
$0$ and $1$, denoted $y_2 = \{(0, 1; 2)\}$. If the link is kept, the system will be led to the next pre-generation state $s' = \{(0, 1; 3)\}$; if it is discarded, it will return to the empty state. We ask: what is the expected delivery time from $\varnothing$ and from $s'$ when the chain then follows \asap? We compute both exactly in rational arithmetic.
\begin{align*}
  V_{\text{\asap}}(\{(0, 1; 3)\}) &= \res[frac]{ch08.pi.lookaheads.2.options.0.V} \approx
  \res[4]{ch08.pi.lookaheads.2.options.0.V_float}, \\
  V_{\text{\asap}}(\varnothing) &= \res[frac]{ch08.pi.lookaheads.2.options.1.V} \approx
  \res[4]{ch08.pi.lookaheads.2.options.1.V_float}.
\end{align*}
Figure~\ref{fig:old-link} draws the two choices. Delivery is faster from the empty chain than from a chain that holds one old link. The old link blocks the memory and no fresh link can be generated while it is held. Holding it is worthwhile only if the chain is close to being end-to-end entangled. Discarding the link frees the memory and leads to a faster end-to-end delivery. Both values follow \asap after this choice, so their difference mixes two effects: the old link blocks its memory, and if it is later joined it also contributes its large age to the longer link.
\paragraph{A swap that should be declined.}\label{app:swap-dec}
Most declined swaps would join a young link to an old one (Fig.~\ref{fig:decline}). Declining such a swap keeps the young link, and the old one is then either discarded in the following discard phase or left to expire, an indirect discard.
\begin{figure}[h]
\centering
\begin{tikzpicture}[x=8mm,y=9mm]
  \foreach \row/\y/\lab in {s/0/{state}, w/-1.9/{swap}, d/-3.8/{decline,\\discard $(1,2)$}} {
    \foreach \i in {0,...,4} {\node[pnode] (\row\i) at (\i,\y) {};}
    \node[plab] at (-0.5,\y) {\lab};
  }
  \node[pact] at (s1) {};
  \node[pnum] at (s0.south) {$0$};
  \node[pnum] at (s1.south) {$1$};
  \node[pnum] at (s2.south) {$2$};
  \draw[pyoung] (s0.north) to[out=65,in=115] node[page] {$1$} (s1.north);
  \draw[pold] (s1.north) to[out=65,in=115] node[page] {$3$} (s2.north);
  \node[pnote] at (4.4,0) {cutoff $c = 5$};
  \draw[pgone] (w0.north) to[out=55,in=125] coordinate[pos=0.5] (m) (w2.north);
  \node[page,text=gray!80!black] at ($(m)+(0,0.6mm)$) {$4$};
  \pcut{($(m)+(0,-2.2mm)$)}
  \node[pnote] at (4.4,-1.9) {joined link ages\\to $5$ and expires};
  \draw[pyoung] (d0.north) to[out=65,in=115] node[page] {$2$} (d1.north);
  \draw[pgone] (d1.north) to[out=65,in=115] coordinate[pos=0.5] (m2) (d2.north);
  \pcut{(m2)}
  \node[pnote] at (4.4,-3.8) {the young link\\survives};
\end{tikzpicture}
\caption{A swap worth declining, at cutoff $c = 5$. Top: node $1$ (blue) holds a young link of age $1$ and an old one of age $3$. Middle: swapping joins them into a link of age $4$ (which expires when it ages to $5$). A failed swap loses both links. Bottom: declining the swap instead of attempting it and discarding the old link keeps the young one, which ages to $2$. At nearly deterministic $p_s$ this is the main mechanism behind swap declines of the optimum $\pi^*$.}
\label{fig:decline}
\end{figure}
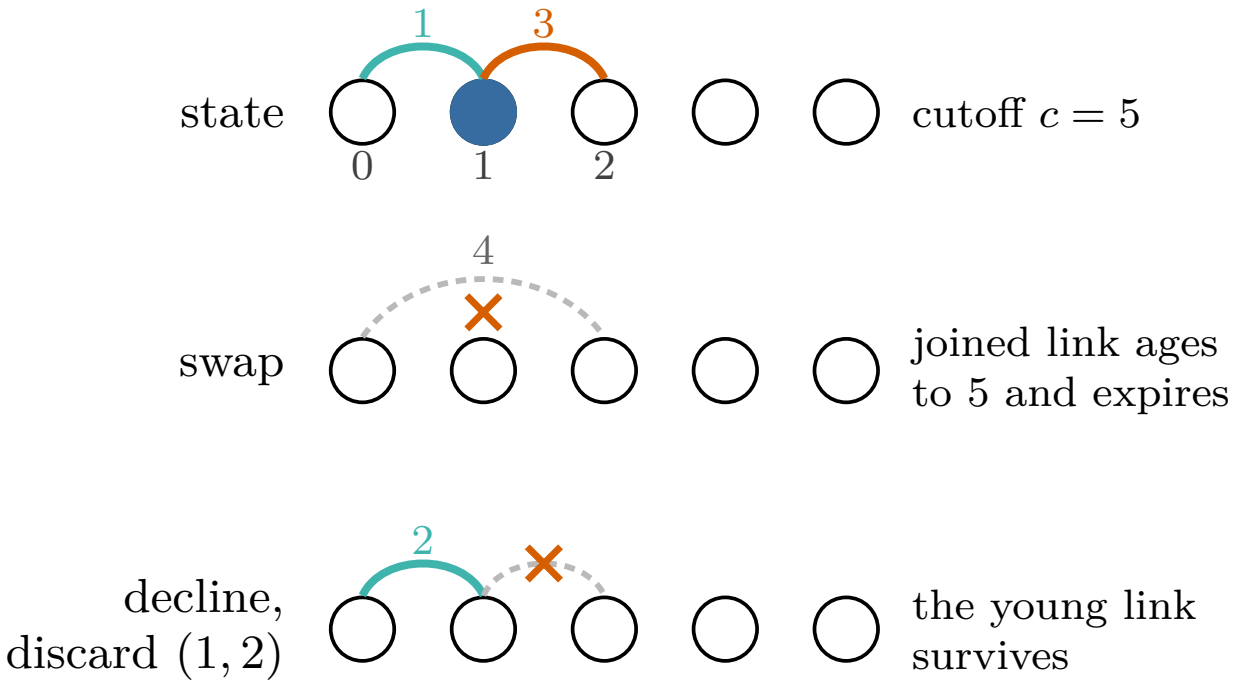
\subsection{The gain across sizes and settings}\label{app:gain-sizes}
\begin{figure*}[h]
\centering
\includegraphics[width=0.8\linewidth]{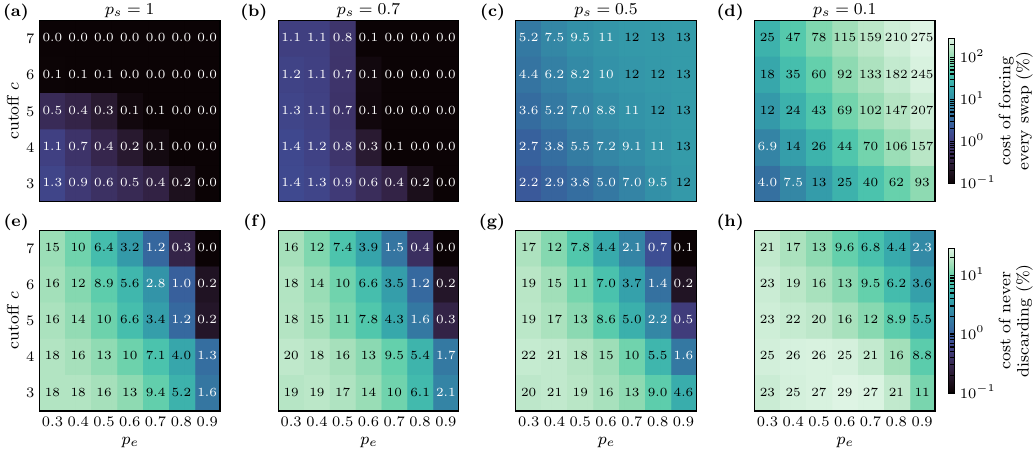}
\caption{Where the gain of Fig.~\ref{fig:8.gain-map} comes from, for $p_e\in[0.3, 0.9]$ and $c\in[3,7]$. Columns: $p_s = 1$, $0.7$, $0.5$ and $0.1$. Each row has one logarithmic color scale, and cells below $0.1\%$ take its darkest color. \textbf{(a--d)}: the cost of forcing every swap, $\Delta V(\pi^*_\mathrm{fs})=(\Vfs - \Vstar)/\Vstar$. These panels are the equivalent of Fig.~6 of Ref.~\cite{inesta2023optimal} but for our summed-age model. \textbf{(e--h)}: the cost of never discarding, $\Delta V(\pi^*_\mathrm{nd})=(\Vnd - \Vstar)/\Vstar$. Notice that contrary to panels (a--d), the cost keeps its shape for all values of $p_s$ plotted. Allowing every link to reach the cutoff slows the policy by up to $\res[0]{ch08.param_map.low_ps.max_nd_cost_pct}\%$, at $p_s = 0.1$, $c = \res{ch08.param_map.low_ps.max_nd_cost_c}$ and $p_e = \res[1]{ch08.param_map.low_ps.max_nd_cost_pe}$.}
\label{fig:8.param-map}
\end{figure*}

\begin{figure*}[h]
\centering
\includegraphics[width=.8\linewidth]{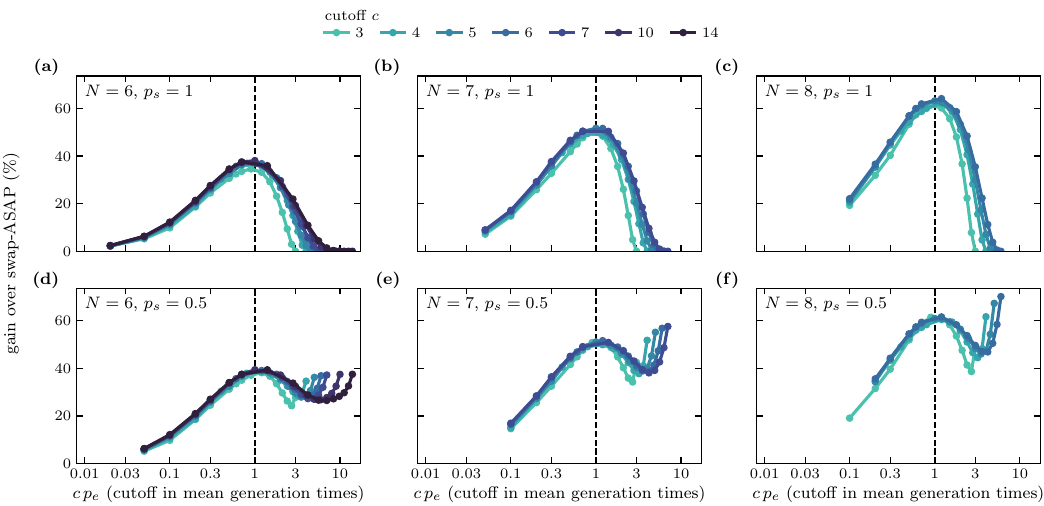}
\caption{Gain of the optimal policy over \asap against $c\,p_e$ on a log scale, with one curve per cutoff as in Fig.~\ref{fig:8.gain-map}. Columns show $N = 6$, $7$ and $8$, with deterministic swaps above and $p_s = 0.5$ below. Cutoffs reach $c = 7$ at $N = 7$ and $c = 6$ at $N = 8$. At the sparse end we omit points where the mean delivery time of \asap exceeds $10^{10}$ rounds. The dashed line marks $c\,p_e = 1$. At small $c\,p_e$ the lines of all cutoffs converge, with the gain falling as $c\,p_e$ decreases. The gain peaks at $c\,p_e=1$ for both deterministic and probabilistic swaps but in the latter case, at $N \ge 7$ and $c \ge 4$, it is not the global maximum; that comes at $c\,p_e \gg1$ where the importance of swap scheduling is increased and that of discarding decreased (cf.\ Fig.~\ref{fig:gain-split-sizes}(a)).}
\label{fig:gain-sizes}
\end{figure*}

\begin{figure*}[h]
\centering
\includegraphics[width=\linewidth]{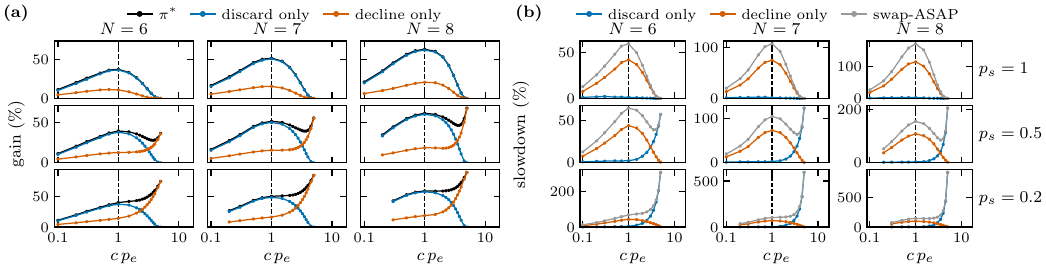}
\caption{The restricted optima at $c = 5$. Columns show $N = 6$, $7$ and $8$, and rows show $p_s = 1$, $0.5$ and $0.2$. \textbf{(a)} Gain over \asap for $\pi^*$ (black), the forced-swap optimum $\pi^*_{\mathrm{fs}}$ (blue, discard only) and the never-discard optimum $\pi^*_{\mathrm{nd}}$ (vermilion, decline only). The curve with the highest value is the fastest. The forced-swap optimum may voluntarily discard links. The never-discard optimum may decline to swap two links. With deterministic swaps the blue line nearly covers the black one. Notice that the gain of $\pi^*_{\mathrm{fs}}$ tracks closely that of $\pi^*$ until $c\,p_e\simeq1$, where it falls off quickly. Near $c\,p_e = 2.25$--$3.5$, $\pi^*_\mathrm{nd}$ and $\pi^*_\mathrm{fs}$ tie (points are denser there). For larger $c\,p_e$ the gain of discarding drops towards zero, and $\pi^*_\mathrm{nd}$ approaches $\pi^*$ as $p_e \to 1$ and is nearly optimal (within $\varepsilon$ of $\Vstar$, Sec.~\ref{sec:levers}) at $p_e = 1$. At $c = 5$, the crossing bracket, where the gain of one restricted optimum overtakes that of the other, spans $c\,p_e = \res[2]{derived.cross41_n6_ps05_lo}$--$\res[2]{derived.cross41_n8_ps05_hi}$ at $p_s = 0.5$ and $\res[2]{derived.cross41_n6_ps02_lo}$--$\res[2]{derived.cross41_n8_ps02_hi}$ at $p_s = 0.2$. \textbf{(b)} Percent slowdown relative to $\pi^*$ for the forced-swap optimum (blue), the never-discard optimum (vermilion) and \asap (gray). The curve with the lowest value gives the fastest of the three. The panels use the sampling grid of (a) without its added points near the crossing. At $c = 5$ and $p_e = 1$, the forced-swap optimum is $\res[0]{derived.fig41_slow_fs_pe1_ps05_lo_pct}$--$\res[0]{derived.fig41_slow_fs_pe1_ps05_hi_pct}\%$ slower than $\Vstar$ at $p_s = 0.5$. The slowdown reaches $\res[0]{derived.fig41_slow_fs_pe1_ps02_max_pct}\%$ at $p_s = 0.2$.}
\label{fig:gain-split-sizes}
\end{figure*}

\paragraph{Improvement in the $(c, p_e)$ plane.}
Define the cost of policy $\pi$ over the optimum as $\Delta V(\pi) = (V_\pi - \Vstar)/\Vstar$. For $\pi = $ \asap it relates to the gain $G$ of the main text by $\Delta V = G\,V_\pi/\Vstar$.
A large cost of some restricted policy means that the policy is optimizing over the wrong control lever for the parameter cell. A cost of zero means that the policy is optimal there. Figure~\ref{fig:8.param-map} maps $\Delta V$ (in $\%$) of the two restricted optima at $N = 5$ discussed in Sec.~\ref{sec:levers}. The purpose of the figure is to separate the effect of $c$ and $p_e$ and at the same time benchmark the restricted optima against $\pi^*$. The cost of forcing every swap, in the top row (a--d), expresses the percent slowdown of the forced-swap optimum over the unrestricted optimum $\pi^*$. Similarly, the cost of never discarding, in the bottom row (e--h), expresses the percent slowdown of the never-discard one. The cost of forcing every swap increases as $p_s$ decreases. Below $p_s=0.7$ the cost is maximum in the large $p_e$, large $c$ corner, where links are dense. At $p_s = 1$ and $0.7$ it stays below $\res[1]{ch08.param_map.det.max_cost_pct}\%$ and $\res[2]{ch08.param_map.ps07.max_cost_pct}\%$ (a, b), so the ability to decline a swap gains its value between $p_s = 0.7$ and $0.5$, where the cost reaches $\res[0]{ch08.param_map.prob.max_cost_pct}\%$ (c). With extremely unreliable swaps, $p_s = 0.1$, scheduling the swaps matters the most: forcing every swap costs from $\res[0]{ch08.param_map.low_ps.min_cost_pct}\%$ to $\res[0]{ch08.param_map.low_ps.max_cost_pct}\%$ (d). Discarding, however, does not lose its worth there. The cost of never discarding reaches $\res[0]{ch08.param_map.det.max_nd_cost_pct}\%$ and $\res[0]{ch08.param_map.prob.max_nd_cost_pct}\%$ at $p_s = 1$ and $0.5$ (e, g), and at $p_s = 0.1$ it lies between $\res[0]{ch08.param_map.low_ps.min_nd_cost_pct}\%$ and $\res[0]{ch08.param_map.low_ps.max_nd_cost_pct}\%$ (h), more than with deterministic swaps in every parameter regime.
\paragraph{The gain at different sizes.}
To see how the shape of Fig.~\ref{fig:8.gain-map} changes with $N$, we re-plot it for larger sizes ($N=6,7,8$) in Fig.~\ref{fig:gain-sizes}. Two main observations: first, the peak at $c\,p_e=1$ persists across sizes. With deterministic swaps, the peak rises from $\res[1]{gain_sizes.n5_ps1.peak_max_pct}\%$ at $N = 5$ to $\res[1]{gain_sizes.n8_ps1.peak_min_pct}$--$\res[1]{gain_sizes.n8_ps1.peak_max_pct}\%$ at $N = 8$. Second, with probabilistic swaps, the gain rises again near $p_e = 1$.
\paragraph{The origin of the gain.}
In larger chains, the rise near $p_e = 1$ can exceed the intermediate peak. To explain the origin of these two peaks, we re-plot Fig.~\ref{fig:gain-split-main} of the main text for the larger values of $N$ in Fig.~\ref{fig:gain-split-sizes}(a). Notice that with deterministic swaps, both restricted optima show a gain peak near $c\,p_e = 1$. The forced-swap optimum peaks there at every sampled $p_s$. The never-discard hump flattens at $p_s = 0.5$ and disappears at $p_s = 0.2$. Increasing the system size exaggerates the effect each policy has on each parameter cell but does not alter the qualitative behavior of the curves of Fig.~\ref{fig:gain-split-main}. 
In order to not confound the effect of each restricted class with the performance of \asap, in Fig.~\ref{fig:gain-split-sizes}(b) we plot the percent slowdown of both restricted optima and \asap, relative to the unrestricted optimum $\pi^*$. Notice that the qualitative behavior is the same. The forced-swap optimum is almost as fast as $\pi^*$ everywhere except when both $p_s<1$ and $c\,p_e\gtrsim1.5$. The never-discard optimum experiences the largest slowdown at $c\,p_e=1$, precisely where discarding is most important. Swap-ASAP also slows down there and in the large $c\,p_e$ limit when swaps are probabilistic. Figure~\ref{fig:12.lever-map} shows, at $N = 5$ over the whole $(p_e, c)$ grid, the percent of the delivery time of the faster restricted optimum that $\pi^*$ saves. It marks the cells in which discards and swaps must be optimized jointly. As $p_s$ decreases, an intermediate band appears in which neither restricted optimum is within $\varepsilon$ of $\Vstar$. It is the $N = 5$ counterpart of the crossing of the forced-swap and never-discard lines in Fig.~\ref{fig:gain-split-sizes} at $N = 6$ to $8$.
\paragraph{Quantitative analysis.}
The handoff between the two control mechanisms depends on $c$: at $N = 5$ and $p_s = 0.5$ it shifts from $c\,p_e = \res{derived.cross08_ps05_c3_cpe_tex}$ at $c = 3$ to $\res{derived.cross08_ps05_c7_cpe_tex}$ at $c = 7$, and at the studied $p_s \ge \res[1]{derived.cross08_no_handoff_ps_min}$ the forced-swap optimum stays faster at the plotted points up to $p_e = 0.9$ (Fig.~\ref{fig:8.param-map}). The envelope of these two brackets, of the $N = 5$ bracket at $p_s = 0.2$ and $c = 5$, and of the crossing brackets on the $p_s = 0.5$ and $0.2$ lines of Fig.~\ref{fig:gain-split-sizes} is the handoff region $c\,p_e = \res[1]{derived.cross_band_cpe_lo}$--$\res[1]{derived.cross_band_cpe_hi}$ of Sec.~\ref{sec:levers}. Both optima coincide with \asap at $p_e = p_s = 1$ (not shown here).

On the $c = 5$ sweeps at $N = 6$ to $8$ with $c\,p_e \le 1$, the forced-swap optimum is within $\res[2]{derived.fs_gap_low_ub_pct}\%$ of $\Vstar$ (Fig.~\ref{fig:gain-split-sizes}(b)). At the sampled points with $p_e = 1$ and probabilistic swaps, the never-discard optimum is within $\res[1]{derived.fig41_slow_nd_pe1_prob_max_pct}\%$ of $\Vstar$. At $p_s = 0.5$, combining both control levers saves up to $\res[1]{derived.fig8_prob_max_gain_pct}\%$ at $c = \res{derived.fig8_prob_max_gain_c}$ and $p_e = \res[1]{derived.fig8_prob_max_gain_pe}$ (Fig.~\ref{fig:12.lever-map}). At $p_s = 0.2$ the saving reaches $\res[1]{derived.fig8_ps02_max_gain_pct}\%$ at $c = \res{derived.fig8_ps02_max_gain_c}$ and $p_e = \res[1]{derived.fig8_ps02_max_gain_pe}$.
At $p_s = 0.05$, the saving reaches $\res[1]{derived.fig8_ps005_max_gain_pct}\%$ at $c = \res{derived.fig8_ps005_max_gain_c}$ and $p_e = \res[1]{derived.fig8_ps005_max_gain_pe}$. At both checked endpoints of each crossing bracket, both restricted optima are more than $\varepsilon$ slower than $\Vstar$. Finally, at a fixed cutoff the age budget per segment, $c/(N-1)$, shrinks as $N$ grows, since the ages of joined links add up. This tighter budget may also contribute to the growth of the gains with $N$ (Table~\ref{tab:12.levers}), but it does not decide which control lever carries those gains: at $N = 5$ the forced-swap optimum is up to $\res{ch08.param_map.det.max_cost_pct}\%$ slower than $\Vstar$ with deterministic swaps and up to $\res{ch08.param_map.prob.max_cost_pct}\%$ slower with $p_s = 1/2$ (Fig.~\ref{fig:8.param-map}).
\paragraph{Current hardware.}
Gate-based repeater experiments with NV centers~\cite{pompili2021realization,hermans2022qubit} and trapped ions~\cite{krutyanskiy2023telecom} lie in the sparse regime, $c\,p_e<1$, with $p_s\approx 1$ at the Bell-measurement method limit. Experiments using photonic Bell measurements~\cite{langenfeld2021quantum,pu2021experimental} have $c\,p_e>1$ under their operating retry cutoffs and much smaller effective swap probabilities. This comparison is qualitative: a retry cutoff need not equal our model's coherence cutoff, and a method limit or effective efficiency need not equal the protocol's swap success probability.

\section{Spread of the delivery time and delivered age}\label{app:spread-age}
Here we give more statistics of the experiments presented in the main text. We report the standard deviation of the delivery time \(T\) and the mean delivered age $\E[A]$.
\subsection{Spread of the delivery time}\label{app:spread-t}
Figure~\ref{fig:8.gain-map} compares policies by their expected delivery times. These are computed exactly, so the gains it shows carry no sampling error. However, a single delivery time $T$ is a random variable. Moreover, any experiment that compares two policies observes only a finite number of deliveries. In order to estimate the number of deliveries such an experiment needs to observe the gain of $\pi^*$ over \asap, we compute the standard deviation of $T$. The second moment of $T$ follows from the same linear system as that of the mean. Let $V_\pi = (I - P_\pi)^{-1}\one$ be the expected number of rounds to delivery from each pre-generation state, with $P_\pi$ from Eq.~\eqref{eq:compose}. Write $T = 1 + T'$, where $T'=0$ if the current round results in a delivery and is otherwise the remaining time from the next pre-generation state. Taking expectations of $T^2 = 1 + 2T' + T'^2$ gives the second-moment equation $(I - P_\pi)\, \mu_\pi = \one + 2\, P_\pi V_\pi$, where $\mu_\pi(s) = \E[T^2 \mid s]$. The standard deviation from the empty chain is $\mathrm{SD}_\pi[T] = \sqrt{\mu_\pi(\varnothing) - V_\pi(\varnothing)^2}$. This equation has the same matrix as the mean; thus, we solve it with the same sparse LU solver.

\begin{figure*}[h]
\centering
\includegraphics[width=\linewidth]{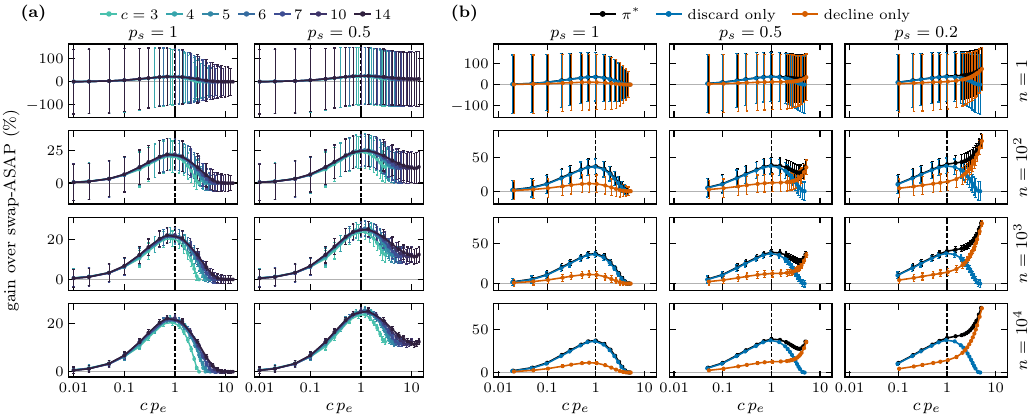}
\caption{Gains over \asap with error bars of $\pm\sigma_n$, the standard deviation of the gain estimated through $n$ deliveries of each policy using Eq.~\eqref{eq:gain-sd} on top of the exact expected values. Rows show $n = 1$, $10^2$, $10^3$ and $10^4$, each with its own y-scale. \textbf{(a)} The gain of $\pi^*$ at $N = 5$ from Fig.~\ref{fig:8.gain-map}, for $p_s = 1$ and $0.5$, with color hue expressing $c$. \textbf{(b)} The gains of $\pi^*$ (black), of the forced-swap optimum $\pi^*_\mathrm{fs}$ (blue) and of the never-discard optimum $\pi^*_\mathrm{nd}$ (vermilion) from Fig.~\ref{fig:gain-split-main}, at $N = \res{derived.fig41_main_N}$ and $c = \res{derived.fig41_c}$, for $p_s = \res[0]{derived.fig41_ps_det}$, $\res[1]{derived.fig41_ps_prob}$ and $\res[1]{derived.fig41_ps_low}$. Each bar uses the standard deviation of its own policy in Eq.~\eqref{eq:gain-sd}. The blue and vermilion bars are slightly offset left and right so that they do not hide one another.}
\label{fig:gain-spread}
\end{figure*}

We evaluate \asap and the optimum $\pi^*$, found by policy iteration from \asap, at every point of Fig.~\ref{fig:8.gain-map}. For both policies $\mathrm{SD}[T]$ is close to $\E[T]$ at most points, as for a waiting time with a roughly geometric tail. The spread is small only where delivery becomes nearly deterministic, at $p_s = 1$ and $p_e\to 1$. Suppose an experiment, starting from the empty state, follows each policy for $n$ independent deliveries and estimates the gain as $100\,(\bar T_{\text{\asap}} - \bar T_{\pi^*})/\E[T_{\text{\asap}}]$ from the two sample means. The standard deviation of this estimate is:
\begin{equation}\label{eq:gain-sd}
  \sigma_n = \frac{100}{\sqrt{n}}\,
  \frac{\sqrt{\mathrm{SD}_{\text{\asap}}[T]^2 + \mathrm{SD}_{\pi^*}[T]^2}}{\E[T_{\text{\asap}}]} .
\end{equation}
Figure~\ref{fig:gain-spread}(a) shows the gains of Fig.~\ref{fig:8.gain-map} with bars of $\pm\sigma_n$ for $n = 1$, $10^2$, $10^3$ and $10^4$. For a single delivery of each policy ($n = 1$) the bars are several times larger than the gain wherever the gain is not negligible, so one run of each policy is not enough to distinguish which is faster. This is not the case as $n$ increases; the bars shrink as $1/\sqrt{n}$. At $n = 10^3$ the peak near $c\,p_e = 1$ is clearly visible, and at $n = 10^4$ the error bars are smaller than the differences between cutoffs. Figure~\ref{fig:gain-spread}(b) repeats this for the restricted optima of Fig.~\ref{fig:gain-split-main}, at $N = \res{derived.fig41_main_N}$ and $c = \res{derived.fig41_c}$. Each of $\pi^*$, $\pi^*_\mathrm{fs}$ and $\pi^*_\mathrm{nd}$ is compared with \asap, with $\mathrm{SD}_{\pi^*}[T]$ in Eq.~\eqref{eq:gain-sd} replaced by that policy's SD. The qualitative picture remains the same: a single delivery resolves none of the curves, while the split between discarding and declining swaps starts becoming visible at $n = 10^3$. Telling $\pi^*$ and $\pi^*_\mathrm{fs}$ apart where their gains nearly coincide, at $c\,p_e \le 1$, needs a bar on their own difference, and with a gap of a few percent and $\mathrm{SD}[T]$ close to $\E[T]$ it needs far more deliveries than any row shown.
\subsection{Delivered age}\label{app:age}
The expected delivery time does not say how old the delivered end-to-end link is, and the age sets its fidelity through the decay of Sec.~\ref{sec:model}. Since this quantity can be of paramount importance to applications requiring high-quality entanglement, we report it here. The expected delivered age $\E[A]$ solves a linear system with the same matrix, $(I - P_\pi)\, a_\pi = \bar g_\pi$, where $\bar g_\pi$ is the expected delivered age collected in a round (see Appendix~\ref{app:exact}), and $\E[A] = a_\pi(\varnothing)$. 

\begin{figure*}[h]
\centering
\includegraphics[width=\linewidth]{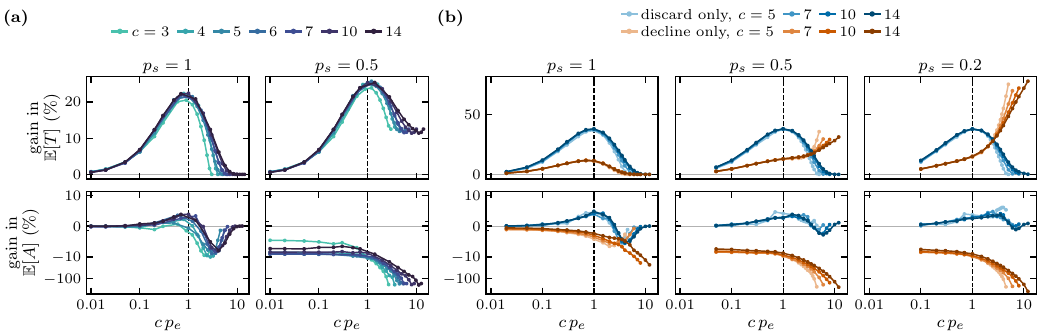}
\caption{Gains over \asap in the expected delivery time $\E[T]$ (top) and in the expected delivered age $\E[A]$ (bottom). A negative gain in $\E[A]$ means older delivered links than \asap. \textbf{(a)} The gain of $\pi^*$ at $N = 5$, as in Fig.~\ref{fig:8.gain-map}, for $p_s = 1$ and $0.5$, with color hue expressing $c$. $\pi^*$ minimizes $\E[T]$ by sacrificing $\E[A]$. \textbf{(b)} The gains of the forced-swap optimum $\pi^*_\mathrm{fs}$ (blue) and of the never-discard optimum $\pi^*_\mathrm{nd}$ (vermilion), as in Fig.~\ref{fig:gain-split-main}, at $N = \res{derived.fig41_main_N}$ for $c = 5$, $7$, $10$ and $14$ (light to dark), for $p_s = \res[0]{derived.fig41_ps_det}$, $\res[1]{derived.fig41_ps_prob}$ and $\res[1]{derived.fig41_ps_low}$. Points where the $\E[T]$ of \asap exceeds the guard of Appendix~\ref{app:exact} are left out, and the lines for $c \ge 7$ end before $p_e = 1$. The bottom row axis is linear between $-5\%$ and $5\%$ and logarithmic elsewhere. The points at $p_e = 1$ are left out of the bottom row.}
\label{fig:gain-age}
\end{figure*}

\paragraph{The optimum.}
Figure~\ref{fig:gain-age}(a) plots both the gain of $\pi^*$ over \asap in $\E[T]$, as in Fig.~\ref{fig:8.gain-map}, and in $\E[A]$. The policy is the same $\pi^*$, which minimizes the delivery time and does not care about the delivered age, so it can deliver older links than \asap. This is expressed by a negative gain in $\E[A]$. With deterministic swaps the delivered age stays largely unchanged. Around the peak of the $\E[T]$ gain, $\pi^*$ delivers slightly younger links for most cutoffs, and beyond it slightly older ones. With probabilistic swaps $\pi^*$ delivers older links at every sampled point, and much older ones at large $c\,p_e$. There its gain comes from declining swaps and holding links for later, while the delivered age of \asap is itself small, so the relative difference is large. The policy thus sacrifices age for time. The discards that carry the time gain at $c\,p_e \lesssim 1$ therefore cost little in delivered age, whereas declined swaps heavily trade age for time. We leave points at $p_e = 1$ out since \asap delivers links of age zero, making the relative gain in age undefined there.
~
~
\paragraph{The restricted optima.}
Figure~\ref{fig:gain-age}(b) plots the same for the restricted optima of Fig.~\ref{fig:gain-split-main}, at $N = \res{derived.fig41_main_N}$ and $c = 5$, $7$, $10$ and $14$. The two control levers act on the delivered age in opposite directions. The forced-swap optimum $\pi^*_\mathrm{fs}$ delivers younger links than \asap at most points, since it removes old links before their age gets added to the delivered link. The never-discard optimum $\pi^*_\mathrm{nd}$ delivers older links at every point, since it waits on links to swap them later. With probabilistic swaps the delivered age of $\pi^*$ (computed, not in the plot) stays close to that of $\pi^*_\mathrm{nd}$ even at $c\,p_e \le 1$, where we know its delivery time is close to that of $\pi^*_\mathrm{fs}$. Therefore, the swaps that $\pi^*$ declines save little time but have a large negative impact on the delivered age. The optimal policy is not unique. Many policies attain the optimal value $\Vstar = \min_{\pi} \E_{\pi}[T]$. Therefore, it might be the case that some of them perform better in terms of the delivered age than the policies shown in Fig.~\ref{fig:gain-age}. Since we have not optimized for delivered age, however, we refrain from presenting these results as a general feature of time-minimizing policies.

\section{Policy disagreements}\label{app:distances}
The comparisons of Sec.~\ref{sec:levers} use $\E[T]$ alone. Two policies with close values can still make different decisions, so we also measure how far a policy $\pi$ acts from $\pi^*$. Let $\nu_\pi(s)$ be the expected number of visits per delivery that $\pi$ makes to a decision state $s$, counting post-generation states (where swaps are chosen) and post-swap states (where discards are chosen). Let $C(s)$ be the nodes with a real choice at $s$ in the full model, that is, whose alternatives lead to different successor states, and let $A^*_v(s)$ be the actions of node $v$ that appear in some optimal joint action at $s$. We define the decision disagreement,
~
\begin{equation}\label{eq:disagreement}
    D(\pi) = \frac{1}{{\sum_s \nu_\pi(s)\,|C(s)|}}\sum_s \nu_\pi(s) \sum_{v \in C(s)} [\pi_v(s) \notin A^*_v(s)],
\end{equation}
~
where $[\cdot]$ equals $1$ when its condition holds and $0$ otherwise. It is the share of the policy's own decisions, weighted by its own visits, that $\pi^*$ would not make. Ties count as agreement, and $D(\pi)\in[0,1]$. Because $A^*_v(s)$ is a per-node marginal of the optimal joint actions, $D = 0$ does not imply that $\pi$ is optimal: each node's action can appear in some optimal joint action while their combination appears in none.

To calculate it, we value each set of swaps by the $W$ line of Eq.~\eqref{eq:bellman-phases} with $V = V^*$, considering the best discards after each swap outcome. The discard sets are similarly evaluated by the $Z$ line. Actions within $10^{-9}\max(1, f_\mathrm{min})$ of the smallest value $f_\mathrm{min}$ at $s$ are treated as ties. States with $C(s) = \varnothing$ do not contribute to either sum. Similarly, a state that $\pi$ never visits carries no weight, even if $\pi^*$ visits it. $D$ is also affected by policy restrictions. For example, a forced-swap policy that swaps where $\pi^*$ declines counts as a disagreement, although its class leaves it with no choice. To ensure that $\pi^*$ has an action at every state a restricted optimum reaches, we solve it on the entire closure.

\begin{figure}[h]
\centering
\includegraphics[width=0.8\linewidth]{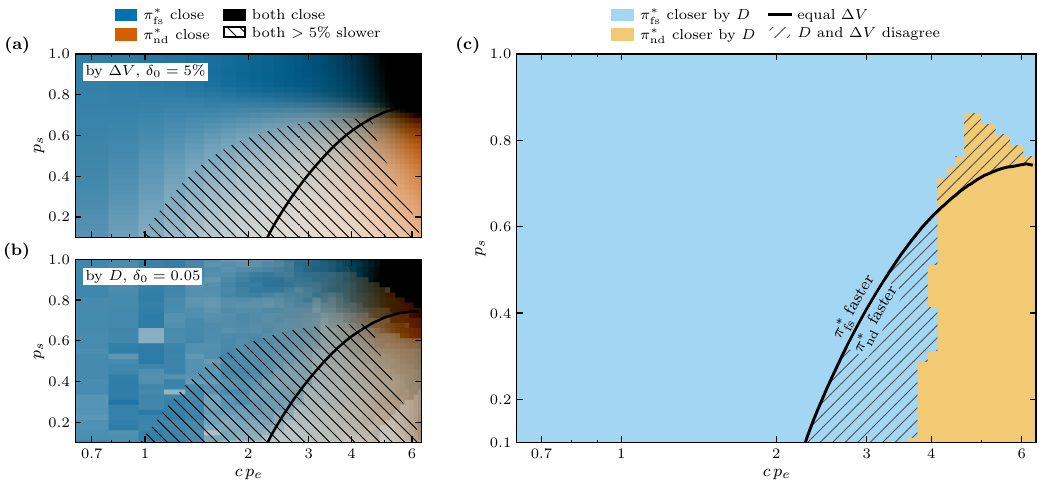}
\caption{Closeness of the restricted optima to $\pi^*$ in the $(c\,p_e,p_s)$ plane. \textbf{(a), (b)} Each cell mixes blue for $\pi^*_\mathrm{fs}$ and vermilion for $\pi^*_\mathrm{nd}$, each weighted by its closeness $1/(1 + \delta/\delta_0)$ to $\pi^*$, with $\delta$ the value gap $\Delta V = (V_\pi - \Vstar)/\Vstar$ in (a) and the disagreement $D$ in (b). Black cells have both restricted optima close to $\pi^*$, as in the sketch of Fig.~\ref{fig:overview}(c), and back-hatched cells have both more than $5\%$ slower than $\pi^*$. \textbf{(c)} Policy disagreements. Blue cells have smaller disagreement $D$ for the forced-swap optimum $\pi^*_\mathrm{fs}$, and vermilion cells have smaller $D$ for the never-discard optimum $\pi^*_\mathrm{nd}$, as defined in Eq.~\eqref{eq:disagreement}. The black line marks equal value gaps $\Delta V$ where both policies are just as fast. In hatched cells, the restricted optimum with smaller $D$ is slower. The comparison holds only at $N=6$ and $c=7$. The policy ordering can change at other $N$ or $c$ even at the same $c\,p_e$.}
\label{fig:hardware-map}
\label{fig:pd.plane}
\end{figure}

A small disagreement does not imply a small slowdown. At $N = 6$, $c = 5$, $p_e = 0.9$ and $p_s = 0.5$ the forced-swap optimum disagrees with $\pi^*$ on only $\res[3]{policy_distances.grid5_cells.6_0.9_0.5.fs.D}$ of its decisions, yet it is $\res[0]{policy_distances.grid5_cells.6_0.9_0.5.fs.dV_pct}\%$ slower. This is consistent with a few forced swaps that change which states the chain visits. Thus, two policies might agree on most, but not all, decisions and still differ in their expected delivery times. Conversely, two policies might achieve similar delivery times but act very differently (as is the case in the regime where $\Vnd\approx\Vfs$). For this reason, value similarity should not be confused with policy similarity. Figure~\ref{fig:pd.plane} gives an example at $N = 6$ and $c = 7$. With unreliable swaps and intermediate $p_e$, the forced-swap optimum has smaller $D$, while the never-discard optimum delivers faster.
~
~

\end{document}